\documentclass{article}
\usepackage[a4paper,centering,vscale=0.8,hscale=0.75]{geometry}

\usepackage{amsfonts,%
  mathrsfs,%
  mathtools,%
  amsthm,%
  amssymb}

\DeclareMathAlphabet{\mathup}{OT1}{\familydefault}{m}{n}

\newtheorem{prop}{Proposition}[section]
\newtheorem{thm}[prop]{Theorem}
\newtheorem{lemma}[prop]{Lemma}
\newtheorem{coroll}[prop]{Corollary}
\newtheorem{defi}[prop]{Definition}
\theoremstyle{remark}
\newtheorem{rmk}[prop]{Remark}
\newtheorem{rmks}[prop]{Remarks}

\newcommand{\uc}{\mathup{c}}

\newcommand{\cC}{\mathscr{C}}
\newcommand{\cF}{\mathscr{F}}
\newcommand{\cK}{\mathscr{K}}

\newcommand{\cM}{\mathscr{M}}
\newcommand{\bN}{\mathbb{N}}
\newcommand{\bP}{\mathbb{P}}
\renewcommand{\P}{\operatorname{\mathbb{P}}}
\newcommand{\erre}{\mathbb{R}}

\newcommand{\uH}{\mathup{H}}

\newcommand{\ind}[1]{1_{#1}}
\newcommand{\indp}[1]{1_{\{#1\}}}
\newcommand{\lip}{\textnormal{Lip}}
\newcommand{\loc}{\textnormal{loc}}
\DeclareMathOperator{\proj}{pr}

\DeclarePairedDelimiter\abs{\lvert}{\rvert}
\DeclarePairedDelimiter\basenorm{\lVert}{\rVert}
\makeatletter
\newcommand{\@normstar}[1]{{\basenorm*{#1}}}
\newcommand{\@normnostar}[2][]{{\basenorm[#1]{#2}}}
\newcommand{\norm}{\@ifstar\@normstar\@normnostar}
\makeatother

\DeclarePairedDelimiterX\ip[2]{\langle}{\rangle}{#1,#2}

\mathtoolsset{centercolon}

\makeatletter
\renewenvironment{enumerate}{%
  \ifnum \@enumdepth >3 \@toodeep\else
      \advance\@enumdepth \@ne
      \edef\@enumctr{enum\romannumeral\the\@enumdepth}\list
      {\csname label\@enumctr\endcsname}{\usecounter
        {\@enumctr}\def\makelabel##1{\hss\llap{\upshape##1}}}\fi
}{%
  \endlist
}

\renewenvironment{itemize}{%
  \ifnum\@itemdepth>3 \@toodeep
  \else \advance\@itemdepth\@ne
    \edef\@itemitem{labelitem\romannumeral\the\@itemdepth}%
    \list{\csname\@itemitem\endcsname}%
      {\def\makelabel##1{\hss\llap{\upshape##1}}}%
  \fi
}{%
  \endlist
}

\makeatother

\makeatletter
\def\@maketitle{%
  \newpage
  \begin{center}%
  \let \footnote \thanks
    {\LARGE \bf \@title \par}%
    \vskip 1.5em%
    {\large
      \lineskip .5em%
      \begin{tabular}[t]{c}%
        \@author
      \end{tabular}\par}%
    \vskip 1em%
    {\@date}%
  \end{center}%
  \par
  \vskip 1em}
\makeatother

\usepackage[colorlinks=true]{hyperref}

\title{On some approximations of measures \\ and of option prices}
\author{Carlo Marinelli}
\date{\normalsize 12 December 2026}

\begin{document}
\maketitle

\begin{abstract}
  With the aim of developing estimation procedures for the law of an
  asset price based on a finite set of prices of European options on
  the asset, we discuss approximations of measures, approximations of
  functionals of such measures, as well as corresponding convergence
  properties. An approximation scheme for densities of measures on the
  real line based on squared linear combinations of Hermite functions
  is considered in some detail.
\end{abstract}

\section{Introduction}
Let \(S\) denote the price process of a risky asset defined on a
filtered probability space \((\Omega,\cF,(\cF)_{t\in[0,T]},\bP)\),
where \(\bP\) is risk-neutral, in the sense that \(S\), assuming for
simplicity that interest rates are zero, is a martingale with respect
to \(\bP\).  Consider the problem of recovering the law of \(S_t\),
with \(t>0\) a fixed time, given prices of options written on the
asset. It is well known, at least since the appearance of
\cite{BreeLitz}, that if prices at time zero of European put (or call)
options expiring at time \(t\) are known for all strikes, then the
problem admits a solution. More precisely, if \(\pi(k)\) denotes the
price at time zero of the put option with strike \(k\) and maturity
\(t\), then the distribution function of \(S_t\) is the right
derivative of \(\pi\) (cf.\ \cite{cm:repr}).
The relevance of the above-mentioned problem for practical purposes is
clear: if the law of \(S_t\) is known, or can be approximated
reasonably well, then the price of every European option expiring at
time \(t\) can be determined or approximated (with respect to the
measure \(\P\)). In fact, if prices at time zero are computed as
expectations with respect to \(\bP\), then the price of a European
option expiring at time \(t\) with measurable, bounded or positive
payoff function \(g\) is given by \(\P g(S_t) = \mu(g) = \int g\,dF\),
where \(\mu\) and \(F\) stand for the law and the distribution
function of \(S_t\), respectively (see \S\ref{ssec:not} for our
notational conventions).
In practice, the values of the function \(k \mapsto \pi(k)\) are known
only on a finite number of points, on the basis of which it is in
general impossible to determine \(F\). In order to
estimate\footnote{Estimation is not meant in the classical statistical
  sense, as we do not observe samples of a random variable but,
  rather, we observe the value of several functionals acting on a
  random variable. For this reason in the financial literature the
  term calibration is often preferred.} \(F\) there are at least two
possible strategies that one could follow: the first is interpolating
in some way the values of \(\pi\) that are known to obtain a
differentiable function, the derivative of which is then a candidate
estimate of \(F\). The second is approximating \(F\) in such a way
that the pricing functional it uniquely determines is sufficiently
close to \(\pi\) at the points where it is known.
Here we consider the second approach, referring for the first one to,
e.g., \cite{AL, cm:JEF17} and their bibliography. In \cite{cm:Herm}
(see also \cite{cm:repr}) approximations of distribution functions of
logarithmic prices by integrals of linear combinations of Hermite
functions were studied, with particular emphasis on empirical issues. 
While possible numerical and empirical improvements of this approach
will be considered elsewhere, some aspects of more theoretical
character about the relation between approximations to laws of
underlyings and corresponding approximations to option prices are
discussed here.

A special case of study, motivated by empirical problems, is the
approximation of the density of a random variable (or, more generally,
of a finite positive measure) by the square of linear finite
combinations of Hermite functions. This approach is justified by the
simple observation that if a function belongs to \(L^1(\erre)\) and is
positive, then its square root belongs to \(L^2(\erre)\) and can be
expanded in a series of Hermite functions.
Apart from being useful tools for estimation purposes, such
approximations of the density provide closed-form approximate
expressions for the price of a large class of options, for instance
with digital or power payoff function, hence they can be useful in view
of their computational speed.

The kind of approximations of \(\mu\) discussed so far are a special
case of the situation where \((\mu_n)\) is a sequence of absolutely
continuous measures the densities of which converge in \(L^1(\erre)\)
to the density of \(\mu\). These conditions imply that \(\mu_n(g)\)
tends to \(\mu(g)\) as \(n \to \infty\) for every bounded Borel
measurable \(g\), i.e.\ that the approximated prices of the option
with payoff function \(g\) converge to the true price as the
approximations of the density get finer and finer (in sense of the
distance induced by the \(L^1(\erre)\) norm). On the other hand, in
order for \(\mu_n(g)\) to converge to \(\mu(g)\), at least for certain
classes of functions \(g\), much less than convergence in \(L^1\) of
the densities is needed. For this reason we discuss in
\S\ref{ssec:cvgm} some aspects of vague and narrow convergence of
measures, actually in a more general setting than needed for the
financial applications outlined above, but that could have some
interest in its own right.

As already mentioned, we are mainly interested in the case where the
approximating measures \((\mu_n)\) are not known a priori, but are
constructed, grosso modo, minimizing the distance between a finite set
of observed ``true'' prices and model prices. In slightly more general
terms, if the values \((\mu(g_{n,i}))_{i \in I_n}\) are known at stage
\(n\), one selects a measure \(\mu_n\) among a set of measure \(M_n\)
such that \((\mu(g_{n,i}))_{i \in I_n}\) and
\((\mu_n(g_{n,i}))_{i \in I_n}\) are as close as possible according to
some performance metric. For instance, the functions \(g_{n,i}\) could
be put payoffs, \(M_n\) a set of probability measures with densities
equal to the square of a linear combination of Hermite functions of
order up to \(n\), and the performance metric the absolute or the
relative distance between observed prices and model prices.  In
\S\ref{sec:reco} we show that, under suitable assumptions, such
approximations \(\mu_n\) converge pointwise to the (a priori unknown)
measure \(\mu\) on sufficiently rich sets of functions.

The remaining text is organized as follows. In \S\ref{sec:prel} we
first recall some preliminaries and auxiliary results, such as basic
facts and definitions pertaining to Hermite polynomials and functions,
the computation of some definite Gaussian integrals using a version of
the integration-by-parts formula in the \(L^2\) space with respect to
the standard Gaussian measure, and some facts on approximations in
Hilbert spaces. The relatively long \S\ref{ssec:w*BV} and, especially,
\S\ref{ssec:cvgm}, are devoted to some convergence issues for
functions of bounded variation and to some properties of convergence
of measures, respectively. The discussion in
\S\S\ref{ssec:w*BV}-\ref{ssec:cvgm} is framed in a more general
context than needed for the applications treated in the following
sections, but it seems natural to do so as the problem of
reconstructing a measure from observations of its action on a set of
test functions goes beyond the simple setting of option prices on a
single underlying.
The relation between the convergence of put option prices and laws of
the underlying, in appropriate sense, is discussed in \S\ref{sec:aop},
while \S\ref{sec:reco} is devoted to the convergence of sequences of
approximations of the underlying measure constructed by means of
minimization problems on sets of test functions. Finally, the special
case where approximations of the law of the underlying are constructed
in terms of squared linear combinations of Hermite functions is
treated in \S\ref{sec:Herma}.


\section{Preliminaries and auxiliary results}
\label{sec:prel}
\subsection{Notation and conventions}
\label{ssec:not}
Let us set \(\erre_+ := [0,+\infty\mathclose[\),
\(\erre_+^\times := \erre_+ \setminus \{0\}\), and
\(\overline{\erre}_+ := [0,+\infty]\).
We shall write \(a \lesssim b\) to mean that there exists
\(N \in \erre_+^\times\) such that \(a \leq Nb\).
The inverse of a relation or a function \(f\) is denoted by
\(f^\leftarrow\).
If \(f\) is a continuous function, \(\norm{f}\) denotes its (possibly
infinite) supremum norm, unless otherwise stated or clear from the
context.
Only measures on locally compact spaces (always assumed to be
separated) will be considered, and every measure is assumed to be
Radon and possibly signed.
If \(\mu\) is a measure and \(f\) a measurable function, both defined
on the same space, we shall denote the integral of \(f\) with respect
to \(\mu\), if it exists, by \(\mu(f)\).
The usual Lebesgue spaces \(L^p(\mu)\), \(p \in [0,\infty]\), will be
denoted simply by \(L^p\) if \(\mu\) is the Lebesgue measure on
\(\erre\). The essential support of a function in \(L^1_\loc\) will
simply be called its support.
The standard Gaussian measure on \(\erre\) is denoted by \(\gamma\).
Projection operators will be denoted by \(\proj\), with a subscript to
explicit the target.

\subsection{Projections and approximations}
Let \(H\) be a separable Hilbert space and \(K\) a closed subspace
of \(H\). Let \(S_1\) denote the unit sphere of \(H\), defined as the
set of vectors of \(H\) with norm equal to one, and recall that the
projection on \(S_1\)
\begin{align*}
  \proj_{S_1}\colon H \setminus \{0\}
  &\longrightarrow H\\
  x &\longmapsto \frac{x}{\norm{x}}
\end{align*}
is continuous.
The set \(K \cap S_1\) is closed in \(H\) but it is neither convex nor
compact, so it is not evident that for every \(x \in H\) there exists
\(a \in K \cap S_1\) such that the distance between \(x\) and
\(K \cap S_1\) is equal to \(\norm{a-x}\). One can also not expect the
uniqueness of such a point \(a\), if it exists. For example, if
\(H=\erre^2\) and \(K\) is the vector space generated by the vector
\((1,1)\), the distance of \((-1,1)\) from \(K \cap S_1\) is attained
by both points \((1,1)\) and \((-1,-1)\).
\begin{prop}
  \label{prop:prK}
  If \(x \in H\) is such that \(\proj_K \neq 0\), then the
  point \(\hat{x}_K\) defined by
  \[
    x_K := \proj_K x, \qquad
    \hat{x}_K := \proj_{S_1} x_K
    = \frac{x_K}{\norm{x_K}}
  \]
  is the unique point of \(K \cap S_1\) attaining the distance of
  \(x\) to \(K \cap S_1\).
\end{prop}
\begin{proof}
  Denoting direct sum in \(H\) by \(\oplus\), one has
  \(x-\hat{x}_K = (x - x_K) \oplus (x_K - \hat{x}_K)\), as the vectors
  \(x-x_K\) and \(x_K - \hat{x}_K\) are orthogonal because
  \(x-x_K \in K^\perp\) and \(x_K - \hat{x}_K \in K\), hence
  \[
    \norm{x - \hat{x}_K}^2 = \norm{x - x_K}^2
    + \norm{x_K - \hat{x}_K}^2.
  \]
  If \(y \in K \cap S_1\) then, analogously,
  \(y - x = (y - x_K) \oplus (x_K - x)\), hence
  \[
    \norm{y-x}^2 = \norm{y - x_K}^2 + \norm{x_K - x}^2,
  \]
  where \(\norm{y - x_K} \geq \norm{\hat{x}_K - x_K}\) (by
  characterization of projection on the unit sphere). This implies
  \[
    \norm{y-x}^2 \geq \norm{\hat{x}_K - x_K}^2 + \norm{x_K - x}^2
    = \norm{\hat{x}_K - x}^2
  \]
  for every \(y \in K \cap S_1\), which shows that
  \(d(x,K \cap S_1) = \norm{x - \hat{x}_K}\). In order to prove
  uniqueness, let \(y \in K \cap S_1\) be such that
  \(\norm{y-x} = \norm{\hat{x}_K-x}\). Writing as before
  \(y-x = (y-x_K) \oplus (x_k-x)\),
  \begin{align*}
    \norm{y-x}^2
    &= \norm{y - x_K}^2 + \norm{x_K - x}^2\\
    &\geq \norm{\hat{x}_K - x_K}^2 + \norm{x_K - x}^2
      = \norm{\hat{x}_K - x}^2,
  \end{align*}
  hence \(\norm{y - x_K} = \norm{\hat{x}_K - x_K}\), which implies
  \(y = \hat{x}_K\) by uniqueness of the projection of \(x_K \neq 0\)
  on \(S_1\).
\end{proof}

Let \(H\) be a separable Hilbert space with Hilbert basis \((h_k)\).
Denoting the vector space generated by the elements
\(h_0,h_1,\ldots,h_n\), \(n \in \bN\), by \(\uH_n\), Proposition
\ref{prop:prK} applies to the case where \(K = \uH_n\), which is
finite-dimensional, hence closed.
In this special case, the proof of Proposition \ref{prop:prK} can be
obtained by direct computations as follows. Let \(f \in H\) be such
that \(\proj_{\uH_n} f \neq 0\) (note that for every
\(f \neq 0\) there exists \(n_0 \in \bN\) such that
\(\proj_{\uH_n} f \neq 0\) for every \(n \geq
n_0\)). Writing
\[
  f = \sum_{k=0}^\infty a_k h_k, \qquad a_k := \ip{f}{h_k},
\]
the projection of \(f\) on \(\uH_n\) is
\[
  f_n := \sum_{k=0}^n a_k h_k,
\]
and the projection of \(f_n \neq 0\) on \(S_1\) is
\begin{equation}
  \label{eq:phin}
  \phi_n := \frac{f_n}{\norm{f_n}} = \sum_{k=0}^n
  \frac{a_k}{\norm{(a_k)}_{\ell^2_n}} h_k.
\end{equation}
Let us show, without appealing to Proposition \ref{prop:prK}, that
\(\phi_n\) is the point of \(\mathup{H}_n \cap S_1\) with minimum
distance from \(f\). In fact, every \(g \in \mathup{H}_n \cap S_1\)
can be written as
\[
  g = \sum_{k=0}^n b_k h_k
\]
with \(\norm{(b_k)}_{\ell^2_n} = 1\).  Then
\[
  \norm{f-g}^2 = \sum_{k=0}^n (a_k-b_k)^2 + \sum_{k=n+1}^\infty a_k^2,
\]
where the right-hand side attains its minimum if and only if \((b_k)\)
is the projection of \((a_k)\) on the unit sphere of \(\ell^2_n\),
i.e.\ if and only if \((b_k) = (a_k)/\norm{(a_k)}_{\ell^2_n}\), or,
equivalently, if and only if \(g = \phi_n\).

\subsection{Some elementary continuity statements}
Note that if \(f \in L^1\) and \(p \in \erre_+^\times\), then
\(\abs{f}^{1/p} \in L^p\) and
\(\norm{\abs{f}^{1/p}}^p_{L^p} = \norm{f}_{L^1}\).
\begin{lemma}
  \label{lm:21}
  Let \(p \in \erre_+^\times\). The map
  \((f,g) \mapsto fg\colon L^{2p} \times L^{2p} \to L^p\) is
  continuous.
\end{lemma}
\begin{proof}
  Let \(f \in L^{2p}\) and \((f_n) \subset L^{2p}\) be a sequence
  that converges to \(f\) in \(L^{2p}\). The identity
  \(f_n^2 - f^2 = (f_n - f) (f_n + f)\) and the
  Cauchy-Schwarz inequality imply
  \[
    \norm{f_n^2 - f^2}_{L^p} \leq \norm{f_n - f}_{L^{2p}}
    \norm{f_n + f}_{L^{2p}},
  \]
  where, by assumption, the first term on the right-hand side tends to
  zero as \(n \to \infty\) and the second term is bounded.
  If \(g\) and \((g_n)\) satisfy the same hypotheses as \(f\) and
  \((f_n)\), respectively, the polarization formula
  \[
    f_ng_n = \frac14 \bigl( (f_n+g_n)^2 - (f_n-g_n)^2 \bigr)
    \qquad \forall n \in \bN
  \]
  readily implies that \((f_n g_n)\) converges to
  \(((f+g)^2-(f-g)^2)/4 = fg\) in \(L^p\).
\end{proof}

By Lemma \ref{lm:21}, if \(f \in L^1_+\) and \((\phi_n) \subset L^2\)
converges to \(\sqrt{f}\) in \(L^2\), then \((\phi_n^2)\) converges to
\(f\) in \(L^1\).

\begin{lemma}
  \label{lm:csr}
  Let \(p \in \erre_+^\times\) The map
  \(f \mapsto \sqrt{f}\colon L^p_+ \to L^{2p}_+\) is continuous.
\end{lemma}
\begin{proof}
  Let \((f_n) \subset L^p_+\) converge to \(f\) in \(L^p\). Since
  \(L^p_+\) is closed in \(L^p\), one has \(f \in L^p_+\). The
  elementary inequality
  \(\abs{\sqrt{a}-\sqrt{b}} \leq \sqrt{\abs{a-b}}\) for every
  \(a,b \in \erre_+\) implies
  \[
    \norm[\big]{\sqrt{f_n} - \sqrt{f}}_{L^{2p}}
    \leq \norm[\big]{\sqrt{\abs{f_n - f}}}_{L^{2p}}
    = \norm[\big]{f_n - f}^{1/2}_{L^p},
  \]
  where the last term tends to zero as \(n \to \infty\) by assumption.
\end{proof}

\begin{lemma}
  Let \(f\) belong to the unit sphere of \(L^2\) and \((\phi_n)\) be
  defined as in \eqref{eq:phin}. Then \((\phi_n)\) converges to \(f\)
  in \(L^2\).
\end{lemma}
\begin{proof}
  Writing
  \[
    \norm{f - \phi_n}^2_{L^2} = \sum_{k=0}^n \biggl( a_k
    - \frac{a_k}{\norm{(a_k)}_{\ell^2_n}} \biggr)^2
    + \sum_{k=n+1}^\infty a_k^2,
  \]
  the second term on the right-hand side tends to zero as
  \(n \to \infty\) because \((a_k) \in \ell^2\), and elementary
  calculations show that the first term on the right-hand side is
  equal to \((\norm{(a_k)}_{\ell^2_n} - 1)^2\), that also tends to
  zero as \(n \to \infty\) because \(\norm{(a_k)}_{\ell^2} = 1\).
\end{proof}
\begin{rmk}
  The proof of the lemma is a quantitative version of an obvious more
  general statement: since
  \(\proj_{S_1}\colon H \setminus \{0\} \to H\) is continuous, if
  \(f \neq 0\) and \((f_n)\) converges to \(f\) in \(H\), then
  \((\proj_{S_1} f_n)\) converges to \(\proj_{S_1} f\) in \(H\).
\end{rmk}

\subsection{Hermite polynomials and functions}
\label{ssec:Herm}
Let us recall a few facts on Hermite polynomials and functions on
\(\erre\), for which we refer to, e.g., \cite{Mall} and
\cite[{\S}18]{DLMF}.
Let \(D\) denote the usual operator of differentiation on
\(\cC^1(\erre)\). Its transpose on \(L^2(\gamma)\) is easily seen to
be \(D^\ast := -D + x\), where \(x\) stands, with a slight abuse of
notation, for the linear operator on \(\cC(\erre)\) defined by
\(f \mapsto [x \mapsto xf(x)]\).
For every \(n \in \bN\), the Hermite polynomial \(H_n\) is defined by
\(H_n := D^{\ast n} 1\), hence its degree is equal to \(n\), and
elementary calculations show that the first few of them are
\[
  H_0(x) = 1, \qquad %
  H_1(x) = x, \qquad %
  H_2(x) = x^2-1, \qquad %
  H_3 = x^3-3x.
\]
For every \(n \in \bN\) and \(f,g \in \cC^n(\erre)\) with polynomial
growth, one has the integration-by-parts formula
\(\ip{D^n f}{g}_{L^2(\gamma)} = \ip{f}{D^{\ast n} g}_{L^2(\gamma)}\).
In particular, if \(g=1\), 
\[
  \int D^nf\,d\gamma = \ip{D^n f}{1}_{L^2(\gamma)}
  = \ip{f}{D^{\ast n}1}_{L^2(\gamma)} = \int f H_n\,d\gamma.
\]
Moreover, it is immediate that, for every \(n \neq m\), \(H_n\) and
\(H_m\) are orthogonal in \(L^2(\gamma)\): if \(n>m\), \(H_m\) has
degree \(m\) and its \(n\)th derivative is zero, hence
\[
  \ip{H_n}{H_m}_{L^2(\gamma)} = \ip{D^{\ast n}1}{H_m}_{L^2(\gamma)}
  = \ip{1}{D^n H_m}_{L^2(\gamma)} = 0.
\]
\begin{lemma}
  For every integer \(n \geq 1\) one has \(H'_n =
  nH_{n-1}\). Therefore, for every \(m \in \bN\) with \(m \leq n\),
  \begin{equation}
    \label{eq:Hder}
    H_n^{(m)} = \frac{n!}{(n-m)!} H_{n-m}.
  \end{equation}
\end{lemma}
\begin{proof}
  It is clear that the claim is true for \(n=1\). Proceeding by
  induction, assuming that \(H'_n = nH_{n-1}\), let us show that
  \(H'_{n+1} = (n+1)H_n\). By definition,
  \(H_{n+1} = D^\ast H_n = -H'_n + x H_n\), hence
  \[
    H'_{n+1} = -H''_{n} + xH'_n + H_n %
    = D^\ast H'_n + H_n %
    = nD^\ast H_{n-1} + H_n = (n+1) H_n,
  \]
  thus the induction argument is complete. The proof of
  \eqref{eq:Hder} follows by iteration.
\end{proof}

The Hermite functions \((h_n)_{n \in \bN}\), defined by
\[
  h_n(x) := \big(\sqrt{2\pi}n!\big)^{-1/2} H_n(x) e^{-x^2/4},
\]
form a complete orthonormal basis of \(L^2\). In particular, if
\(f \in L^2\) and \(a_n := \ip{f}{h_n}\) for every
\(n \in \bN\), then \((a_n) \in \ell^2\), 
\[
  f = \sum_{n=0}^\infty a_n h_n
\]
as an identity in \(L^2\), and \(\norm{f}_{L^2} = \norm{(a_n)}_{\ell^2}\).

\subsection{Some Gaussian integrals}
\label{ssec:Gint}
An integration-by-parts formula with respect to the Gaussian measure
holds for functions belonging to \(\cC^n([a,b])\), with \([a,b]\) a
compact interval of \(\erre\), as well as for intervals of the type
\(\mathopen]-\infty,b\mathclose]\) or
\(\mathopen[a,+\infty\mathclose[\), if the functions together with all
their derivatives have polynomial growth at infinity. In these cases,
however, boundary terms appear: denoting the density of the standard
Gaussian measure \(\gamma\) by \(\varphi\), one has
\[
  \int_a^b Df g\,d\gamma = \int_a^b f D^\ast g\,d\gamma
  + f(b)g(b)\varphi(b) - f(a)g(a)\varphi(a),
\]
where \(f(\infty)g(\infty)\varphi(\infty) := 0\).
It is then easily seen, by iteration, that
\[
  \int_a^b fH_n\,d\gamma = \int_a^b f^{(n)}\,d\gamma
  + \sum_{k=0}^{n-1} \bigl( f^{(n-1-k)}(a) H_k(a) \varphi(a)
  - f^{(n-1-k)}(b) H_k(b) \varphi(b) \bigr).
\]
We shall use this identity to compute integrals of the type
\[
  \int_{-\infty}^\zeta H_j H_k \,d\gamma
\]
for every \(j,k \in \bN\) and \(\zeta \in \erre\).
Let us distinguish two cases: if \(j=k\), then \(D^kH_k = k!\), hence
\[
  \int_{-\infty}^\zeta H_k^2 \,d\gamma
  = \int_{-\infty}^\zeta H_k {D^\ast}^k 1 \,d\gamma
  = \int_{-\infty}^\zeta D^k H_k \,d\gamma + B(\zeta)
  = k! \Phi(\zeta) + B(\zeta),
\]
where, by \eqref{eq:Hder},
\[
  B(\zeta) %
  = - \sum_{j=0}^{k-1} H_k^{(k-1-j)}(\zeta) H_j(\zeta) \varphi(\zeta)
  = - \sum_{j=0}^{k-1} \frac{k!}{(k-1-j)!} H_{j+1}(\zeta) H_j(\zeta)
  \varphi(\zeta).
\]
If \(j < k\), then \(D^k H_j = 0\), hence
\begin{align*}
  \int_{-\infty}^\zeta H_jH_k \,d\gamma
  &= \int_{-\infty}^\zeta H_j {D^\ast}^k 1 \,d\gamma
  = \int_{-\infty}^\zeta D^kH_j \,d\gamma + B(\zeta)\\
  &= B(\zeta) = - \sum_{\ell=0}^{k-1}
    H_j^{(k-1-\ell)}(\zeta) H_\ell(\zeta) \varphi(\zeta)\\
  &= - \sum_{\ell=0}^{k-1} \frac{j!}{(j-k+\ell+1)!}
    H_{j-k+\ell+1}(\zeta) H_\ell(\zeta) \varphi(\zeta)\\
  &= - \sum_{i=0}^j \frac{j!}{(j-i)!} H_{j-i}(\zeta) H_{k-1-i}(\zeta)
       \varphi(\zeta).
\end{align*}
Using the same notation, integrals of the type
\[
  \int_{-\infty}^\zeta e^{ax} H_j(x) H_k(x)\,d\gamma(x), \qquad a \in \erre,
\]
can be written as
\[
  \int_{-\infty}^\zeta D^k\bigl( e^{ax} H_j(x) \bigr) \,d\gamma(x) + B_1(\zeta),
\]
where
\[
  B_1(\zeta) = -\sum_{\ell=0}^{k-1} D^{k-1-\ell}
    \bigl( e^{a \cdot} H_j \bigr)(\zeta)
    H_\ell(\zeta) \varphi(\zeta)
\]
and, recalling that \(H^{(i)}_j = 0\) if \(i>j\),
\[
  D^k\bigl( e^{ax} H_j(x) \bigr) = \sum_{i=0}^k \binom{k}{i} a^{k-i}
  e^{ax} H_j^{(i)}(x) %
  = \sum_{i=0}^j \binom{k}{i} \frac{j!}{(j-i)!} a^{k-i} e^{ax} H_{j-i}(x).
\]
Therefore
\[
  \int_{-\infty}^\zeta e^{ax} H_j(x) H_k(x)\,d\gamma(x)
  = B_1(\zeta) + \sum_{i=0}^j \binom{k}{i} \frac{j!}{(j-i)!} a^{k-i}
  \int_{-\infty}^\zeta e^{ax} H_{j-i}(x)\,d\gamma(x),
\]
where
\[
  \int_{-\infty}^\zeta e^{ax} H_{j-i}(x)\,d\gamma(x)
  = a^{j-i} \int_{-\infty}^\zeta e^{ax} \,d\gamma(x) + B_2(\zeta),
\]
with
\[
  B_2(\zeta) = - \sum_{\ell=0}^{j-i-1} a^{j-i-1-\ell} e^{a\zeta}
  H_\ell(\zeta) \varphi(\zeta)
\]
and, by basic calculus, denoting the distribution function of the
standard Gaussian measure \(\gamma\) by \(\Phi\),
\[
  \int_{-\infty}^\zeta e^{ax} \,d\gamma(x) = e^{a^2/2} \Phi(\zeta-a).
\]

\subsection{Convergence in \(\sigma(L^\infty,L^1)\) and BV functions}
\label{ssec:w*BV}
The elementary claims collected in the next lemma are included for
convenience of reference.
\begin{lemma}
  \label{lm:triv}
  Let \((f_n\colon \erre \to \erre)\) be a sequence of measurable
  functions.
  \begin{itemize}
  \item[(a)] If \(f_n \to f\) a.e.\ and \((f_n)\) is bounded in
    \(L^\infty\), then \(f_n \to f\) in the \(\sigma(L^\infty,L^1)\)
    topology.
  \item[(b)] If \((f_n)\) is bounded in \(L^\infty\) and for every
    subsequence \((n') \subseteq (n)\) there exists a subsequence
    \((n'') \subseteq (n')\) such that \((f_{n''})\) converges a.e.\
    to \(f\), then \((f_n)\) converges to \(f\) in the
    \(\sigma(L^\infty,L^1)\) topology.
  \item[(c)] If \((f_n)\) has uniformly bounded variation and is
    uniformly bounded at one point, then \((f_n)\) is bounded in
    \(L^\infty\), in particular it is relatively compact in the
    \(\sigma(L^\infty,L^1)\) topology.
  \end{itemize}
\end{lemma}
\begin{proof}
  Part (a) is an immediate consequence of the dominated convergence
  theorem. Part (b) follows by (a) and a well-known convergence
  criterion for sequences in any separated topological space. To
  establish part (c), assume that \(x_0 \in \erre\) is such that
  \((f_n(x_0))\) is bounded. Denoting an upper bound for the variation
  of \((f_n)\) by \(N\), one has, for every \(x \in \erre\),
  \[
    \abs{f_n(x)} \leq \abs{f_n(x_0)} + \abs{f_n(x)-f_n(x_0)}
    \leq \abs{f_n(x_0)} + N,
  \]
  which proves the claim.
\end{proof}

One has the following simple characterization of convergent sequences
in the \(\sigma(L^\infty,L^1)\) topology.
\begin{lemma}
  \label{lm:Fnw*}
  A sequence \((F_n) \subseteq L^\infty\) is convergent in the
  \(\sigma(L^\infty,L^1)\) topology if and only if \((F_n)\) is
  bounded in \(L^\infty\) and the limit
  \[
    \lim_{n \to \infty} \int_a^b F_n(x)\,dx
  \]
  exists for every \(a,b \in \erre\).
\end{lemma}
\begin{proof}
  Necessity is evident. As for sufficiency, let \(S\) be the vector
  space of functions \(s\) of the type
  \(s = \sum_{i=1}^m \alpha_i \ind{\mathopen]a_i,b_i\mathclose]}\)
  with \(\alpha_i,a_i,b_i \in \erre\), \(a_i<b_i\) for every
  \(i=1,\ldots,m\). An application of the monotone class theorem shows
  that the vector space \(S\) formed by such functions is dense in
  \(L^1\). The claim then follows by the uniform boundedness
  principle, identifying \((F_n)\) with a sequence of continuous
  linear maps from \(L^1\) to \(\erre\).
\end{proof}

\begin{rmk}
  Without invoking the uniform boundedness principle, one can show
  that if \((F_n)\) is bounded in \(L^\infty\) and there exists
  \(F \in L^\infty\) such that
  \(\lim_{n \to \infty} \int_a^b F_n(x)\,dx = \int_a^b F(x)\,dx\) for
  every \(a,b \in \erre\), then \((F_n)\) converges to \(F\) in the
  \(\sigma(L^\infty,L^1)\) topology. In fact, let
  \(N \in \erre_+^\times\) be such that the \(L^\infty\) norms of
  \(F\) and \(F_n\) are bounded by \(N\) uniformly with respect
  \(n \in \bN\), \(g \in L^1\), \(\varepsilon \in \erre_+^\times\),
  and \(s \in S\) be such that
  \(\norm{g-s}_{L^1} < \varepsilon/(3N)\). In the inequality
  \[
    \abs[\big]{\ip{F_n}{g} - \ip{F}{g}}
    \leq \abs[\big]{\ip{F_n}{g} - \ip{F_n}{s}} %
    + \abs[\big]{\ip{F_n}{s} - \ip{F}{s}} %
    + \abs[\big]{\ip{F}{s} - \ip{F}{g}}
  \]
  the first and third term on the right-hand side are then bounded by
  \(N\norm{g-s}_{L^1} < \varepsilon/3\) for every \(n \in
  \bN\). Moreover, there exists \(n_0 \in \bN\) such that the second
  term on the right-hand side is smaller than \(\varepsilon/3\) for
  every \(n > n_0\). Therefore
  \(\abs[\big]{\ip{F_n}{g} - \ip{F}{g}} < \varepsilon\) for every
  \(n > n_0\), hence, by the arbitrariness of \(g\), \((F_n)\)
  converges to \(F\) in the \(\sigma(L^\infty,L^1)\) topology.
\end{rmk}

Recall that a function \(f\colon \erre \to \erre\) of bounded
variation can be written as \(f=g-h\), with \(g\), \(h\) increasing
and such that the variations of \(g\) and \(h\) are bounded by the
variation of \(f\).

The following versions of Helly's selection theorem will be needed.
\begin{lemma}
  \label{lm:Helly}
  Let \((f_n\colon \erre \to \erre)\) be a sequence of functions.
  \begin{itemize}
  \item[(a)] If \((f_n)\) is uniformly bounded and \(f_n\) is
    increasing for every \(n \in \bN\), then there exist a bounded
    increasing function \(f\colon \erre \to \erre\) and a subsequence
    \((f_{n'})\) that converges pointwise to \(f\).
  \item[(b)] If \((f_n)\) is (locally) uniformly bounded and has
    (locally) uniformly bounded variation, then there exist a function
    \(f\colon \erre \to \erre\) with (locally) bounded variation and a
    subsequence \((f_{n'})\) that converges pointwise to \(f\).
  \end{itemize}
\end{lemma}
\begin{proof}
  Part (a) follows by the standard version of Helly's theorem (that
  concerns uniformly bounded sequences on a compact interval) and a
  diagonal extraction procedure. In turn, the version of (b) for
  uniformly bounded sequences with uniformly bounded variation is an
  immediate consequence of (a), and the local version of (b) follows
  by the global version and a further diagonal extraction procedure.
\end{proof}

An easy but useful observation is recorded next.
\begin{lemma}
  \label{lm:irc}
  If \(h\colon \erre \to \erre\) is an increasing function and \(g\)
  its right-continuous modification, then \(h(x) = g(x)\) for every
  continuity point \(x\) of \(g\).
\end{lemma}
\begin{proof}
  Let \(x_0 \in \erre\) be a continuity point of \(g\), so that
  \(g(x_0) = g(x_0-) = g(x_0+)\). One has \(h(x_0+)=g(x_0)\) by
  definition of right-continuous modification. The set
  \(E = \{x \in \erre :\, g(x)=h(x)\}\) is cocountable, in particular
  dense in \(\erre\). Therefore there exists a sequence
  \((x_n) \subset E\) that converges to \(x_0\) from the left, which
  implies
  \[
    h(x_0-) = \lim_{n \to \infty} h(x_n) = \lim_{n \to \infty} g(x_n)
    = g(x_0-) = g(x_0),
  \]
  hence \(h(x_0-) = h(x_0+)\). By monotonicity of \(h\) it follows
  that \(h(x_0-) \leq h(x_0) \leq h(x_0+)\), i.e.\
  \(h(x_0-) = h(x_0) = h(x_0+)\), hence \(h(x_0)=g(x_0)\).
\end{proof}

The next statements deal with sequences of increasing functions or of
functions with bounded variation that converge in the
\(\sigma(L^\infty,L^1)\) topology.

\begin{prop}
  \label{prop:Hmon}
  A sequence of increasing functions \((F_n\colon \erre \to \erre)\)
  converges to a function \(F\) in the \(\sigma(L^\infty,L^1)\)
  topology if and only if \((F_n)\) is bounded in \(L^\infty\) and
  there exists a bounded right-continuous Lebesgue version \(G\) of
  \(F\) such that \((F_n)\) converges to \(G\) at every continuity
  point of \(G\).
\end{prop}
\begin{proof}
  Sufficiency is immediate by Lemma \ref{lm:triv}(a).
  To establish necessity, note that the convergence of \((F_n)\) in
  the \(\sigma(L^\infty,L^1)\) topology immediately implies that
  \((F_n)\) is bounded in \(L^\infty\). Moreover, by Lemma
  \ref{lm:Helly}(a), there exists an increasing function \(G_0\) and a
  subsequence \((F_{n'})\) that converges to \(G_0\)
  pointwise. Denoting the (increasing) right-continuous modification
  of \(G_0\) by \(G\), \((F_{n'})\) converges to \(G\) at all
  continuity points of \(G\) by Lemma \ref{lm:irc}. In particular,
  \((F_{n'})\) converges to \(G\) almost everywhere, hence in the
  \(\sigma(L^\infty,L^1)\) topology by Lemma \ref{lm:triv}(a).  Since
  \(F_{n'}\) converges to \(F\) in the same topology, it follows that
  \(F=G\) almost everywhere.
  Let us prove the stronger statement that \((F_n)\) converges to
  \(G\) at every continuity point of \(G\): assume, by contradiction,
  that there exists a continuity point \(x\) of \(G\) such that
  \(\lim_{n \to \infty} F_n(x) \neq G(x)\), i.e.\ that there exist a
  neighborhood \(U\) of \(G(x)\) and a subsequence \((F_{n'})\) of
  \((F_n)\) such that \((F_{n'}(x))\) is disjoint from \(U\). Applying
  Lemmas \ref{lm:Helly}(a) and Lemma \ref{lm:irc} to the sequence
  \((F_{n'})\), one obtains a further subsequence \((F_{n''})\) that
  converges to an increasing right-continuous function \(H\) at every
  point of continuity of \(H\). Appealing again to Lemma
  \ref{lm:triv}(a) it follows that \(H=F=G\) almost everywhere. But
  two right-continuous functions equal almost everywhere must be equal
  everywhere, hence \(\lim_{n'' \to \infty} F_{n''}(x) = G(x)\), which
  is absurd because \((F_{n''}(x)) \subseteq (F_{n'}(x))\) and
  \((F_{n'}(x))\) is disjoint from \(U\).
\end{proof}

A weaker statement holds for sequences of functions of bounded or
locally bounded variation.
\begin{lemma}
  \label{lm:bvw*}
  A sequence of functions \((F_n\colon \erre \to \erre)\) with
  uniformly bounded variation converges to a function \(F\) in the
  \(\sigma(L^\infty,L^1)\) topology if and only if there exists a
  bounded variation right-continuous Lebesgue version \(G\) of \(F\)
  such that every subsequence of \((F_n)\) admits a further
  subsequence converging to \(G\) pointwise on a cocountable subset of
  \(\erre\).
\end{lemma}
\begin{proof}
  In view of Lemma \ref{lm:triv}(b), to prove sufficiency it is enough
  to show that \((F_n)\) is bounded in \(L^\infty\). Assume, by
  contradiction, that \((F_n)\) is not bounded in \(L^\infty\), so
  that there exists a subsequence \((F_{n'})\) such that
  \(\norm{F_{n'}}_{L^\infty}\) monotonically increases to
  infinity. There also exists a further subsequence \((F_{n''})\) and
  \(x_0 \in \erre\) such that \((F_{n''}(x_0))\) converges to
  \(G(x_0)\), in particular \((F_{n''}(x_0))\) is bounded. Since
  \((F_{n''})\) has uniformly bounded variation, Lemma
  \ref{lm:triv}(c) implies that \((F_{n''})\) is bounded in
  \(L^\infty\), which is absurd, as every subsequence of a sequence
  that monotonically increases to infinity cannot be bounded.
  
  To establish necessity, if \((F_{n'})\) is a subsequence of
  \((F_n)\), by Lemma \ref{lm:Helly}(b) there exists a further
  subsequence \((F_{n''})\) that converges pointwise to a function of
  bounded variation \(G_0\). The right-continuous version \(G\) of
  \(G_0\) differs from \(G_0\) only on a countable set, hence
  \((F_{n''})\) converges to \(G\) on a cocountable set, in particular
  almost everywhere. Lemma \ref{lm:triv}(b) implies that \((F_n)\)
  converges to \(G\) in the \(\sigma(L^\infty,L^1)\) topology, hence
  \(F=G\) almost everywhere.
\end{proof}
\begin{rmk}
  In the more general situation of Lemma \ref{lm:bvw*}, as compared to
  Proposition \ref{prop:Hmon}, it is in general not true that
  \((F_n)\) converges to \(G\) at every continuity point of \(G\). The
  reason is that Lemma \ref{lm:irc} does not apply to functions of
  bounded variation instead of increasing functions. For instance, if
  \(g\) is a Lipschitz continuous function with compact support and
  \(h\) is a function equal to \(g\) everywhere except for a point
  \(x_0\), then \(h\) is a function of bounded variation and its
  right-continuous modification is \(g\), but \(x_0\) is a point of
  continuity of \(g\) and \(h(x_0) \neq g(x_0)\).
\end{rmk}

Before stating the next proposition, we need a few preparations.  Let
\(L^1_\uc := L^1_\uc(\erre^n)\), \(n \in \bN\), be the locally convex
topological vector space of integrable functions with compact support,
endowed with the colimit topology, that is, with the locally convex
(strictly) inductive topology.
The vector space \(L^\infty_\loc := L^\infty_\loc(\erre^n)\), endowed
with the topology of convergence in essential supremum on compact
sets, is a locally convex topological vector space that can be
identified with the dual of \(L^1_\uc\).
To substantiate this claim, let us first recall that, by general
properties of the colimit topology, a linear map
\(u\colon L^1_\uc \to \erre\) is continuous if and only if, for every
compact \(K \subset \erre^n\), the restriction of \(u\) to \(L^1(K)\) is
continuous on \(L^1(K)\).  If \(g \in L^\infty_\loc\), the linear map
\(f \mapsto \ip{g}{f} := \int gf\) is clearly well defined, and it is
continuous on \(L^1_\uc\): for every compact \(K \subset \erre^n\), it
is immediate that
\[
  \sup_{\norm{\varphi}_{L^1(K)} \leq 1} \abs[\big]{\ip{g}{\varphi}}
  \leq \norm{g}_{L^\infty(K)} < \infty.
\]
The map
\begin{align*}
  \Gamma\colon L^\infty_\loc &\longrightarrow (L^1_\uc)'\\
  g &\longmapsto \bigl[ f \mapsto \ip{g}{f} \bigr]
\end{align*}
is thus well defined, and clearly injective: if \(\Gamma g = 0\),
i.e.\ \(\ip{g}{f}=0\) for every \(f \in L^1_\uc\), then \(g=0\) almost
everywhere. Let us show that \(\Gamma\) is also surjective: as already
observed, if \(u \in (L^1_\uc)'\) then \(u\vert_{L^1(K)}\) is
continuous on \(L^1(K)\) for every compact \(K \subset \erre\), hence
there exists \(g_K \in L^\infty(K)\) such that
\(u\vert_{L^1(K)} = f \mapsto \int_K gf\). If \(K_1\) and \(K_2\) are
compact sets with nonempty intersection, then it is easily seen that
\(g_{K_1} = g_{K_2}\) a.e.\ on \(K_1 \cap K_2\). In fact, for every
\(f \in L^1(K_1 \cap K_2)\),
\(u\vert_{L^1(K_1)}f = u\vert_{L^1(K_2)}f\), i.e.\
\(\int_{K_1 \cap K_2} (g_{K_1} - g_{K_2})f = 0\). Therefore the
function \(g\) equal to \(g_K\) on every compact \(K\) is well
defined, belongs to \(L^\infty_\loc\), and is such that
\(uf = \ip{g}{f}\) for every \(f \in L^1_\uc\), thus showing that
\(\Gamma\) is surjective.
According to general conventions, the topology on \(L^\infty_\loc\) of
pointwise convergence on \(L^1_\uc\) is called the
\(\sigma(L^\infty_\loc,L^1_\uc)\) topology. Here and in the following
we omit the indication of the underlying space \(\erre^n\) if it is
clear from the context (it will mostly be just \(\erre\)).
\begin{rmk}
  Since \(L^\infty_\loc\) is isomorphic to a (projective) limit of
  Banach spaces, its identification with the dual of \(L^1_\uc\),
  which is isomorphic to a colimit (inductive limit) of Banach spaces,
  can be seen as an instance of a general fact on Hom functors and
  limits and colimits in any category, namely that, with obvious
  meaning of the notation,
  \(
    \operatorname{Hom}\bigl( \varinjlim A_i,B \bigr) \simeq
    \varprojlim \operatorname{Hom}(A_i,B)
  \).
\end{rmk}

\begin{prop}
  \label{prop:bvw*l}
  A sequence of functions \((F_n\colon \erre \to \erre)\) with locally
  uniformly bounded variation converges to \(F\) in the
  \(\sigma(L^\infty_\loc,L^1_\uc)\) topology if and only if there
  exists a right-continuous function \(G\) with locally bounded
  variation that coincides with \(F\) almost everywhere and every
  subsequence of \((F_n)\) admits a further subsequence that converges
  to \(G\) pointwise on a cocountable subset of \(\erre\).
\end{prop}
\begin{proof}
  To prove sufficiency, let \(K\) be a compact subset of \(\erre\).
  Then the restriction of \((F_n)\) to \(K\) has uniformly bounded
  variation and every subsequence admits a further subsequence
  converging pointwise to the restriction of \(G\) to \(K\) on a
  cocountable set, hence Lemma \ref{lm:bvw*} implies that the
  restriction of \((F_n)\) to \(K\) tends to the restriction of \(G\)
  to \(K\) in the \(\sigma(L^\infty,L^1)\) topology and \(F=G\) a.e.\
  on \(K\), thus also a.e.\ on \(\erre\) by the arbitrariness of
  \(K\).
  
  Necessity can be established by Lemma \ref{lm:bvw*} and a diagonal
  extraction argument: let \((K_j)\) be a (countable) cover of
  \(\erre\) composed of compact intervals with pairwise disjoint
  interiors, and \((F_{n'})\) a subsequence of \((F_n)\).  For
  \(j=1\), the restrictions of \((F_n)\) to \(K_1\) converges to the
  restriction of \(F\) to \(K_1\) in the \(\sigma(L^\infty,L^1)\)
  topology, hence, by Lemma \ref{lm:bvw*}, there exists a function of
  bounded variation \(G_1\), that can be taken with support contained
  in \(K_1\) without loss of generality, with \(G_1=F\) a.e.\ on
  \(K_1\), and a subsequence \((F_{n''_1})\) that converges to \(G_1\)
  of a cocountable subset of \(K_1\). Proceeding inductively, if
  \((F_{n''_j})\) is a subsequence of \((F_{n'})\) that converges on a
  cocountable subset of \(K_j\) to a function of bounded variation
  \(G_j\), with support contained in \(K_j\) and equal to \(F\) a.e.\
  in \(K_j\), one can extract from the sequence \((n''_j)\) a
  subsequence \(n''_{j+1}\) such that \((F_{n''_{j+1}})\) converges on
  a cocountable subset of \(K_{j+1}\) to a function of bounded
  variation \(G_{j+1}\), with support contained in \(K_{j+1}\) and
  equal to \(F\) a.e.\ on \(K_{j+1}\). Let \(G'\) be the function
  equal to \(G_j\) on the interior of \(K_j\) and to zero on the
  boundary of \(K_j\) for every \(j \in \bN\), and \(G\) be the
  right-continuous modification of \(G'\). For convenience of
  notation, let us denote, for every \(j \in \bN\), the sequence
  \((n''_j)\) by \(m \mapsto n''_{j,m}\). Then the sequence
  \((n''):=m \mapsto n''_{m,m}\) is a subsequence of \((n')\) and
  \((F_{n''})\) converges to \(G\) on a cocountable subset of
  \(\erre\). Moreover, \(G=F\) a.e.\ on \(\erre\).
\end{proof}

\subsection{Convergence of measures}
\label{ssec:cvgm}
\subsubsection{Definitions and general facts}
\label{sssec:cmdgf}
Let \(X\) be a locally compact space and \(\cM(X)\) the space of
(signed, Radon) measures on \(X\), i.e.\ the dual space of the locally
convex space \(\cK(X)\) of continuous function of compact support on
\(X\) endowed with the colimit (inductive limit) topology. The
subspace of \(\cM(X)\) of bounded measures is denoted by
\(\cM^1(X)\). As both spaces are lattices, the cones of positive
measures and of bounded positive measures are naturally denoted by
\(\cM_+(X)\) and \(\cM^1_+(X)\), respectively. Unless otherwise
stated, the space \(\cM(X)\) is endowed with the vague topology, and
its subspaces by the induced topology, which we shall also call vague
topology. Recall that the vague topology is the topology of pointwise
convergence on \(\cK(X)\). In particular, a sequence
\((\mu_n) \subseteq \cM(X)\) converges vaguely to \(\mu\) if and only
if \(\lim_{n \to \infty} \mu_n(f) = \mu(f)\) for every
\(f \in \cK(X)\).
We shall use a few times the fact that a family of measures is vaguely
bounded if and only if it is equicontinuous (see, e.g., \cite[INT,
III, p.~60, prop.~15]{Bbk}).

On \(\cM^1(X)\) one defines the narrow
topology as the topology of pointwise convergence on the space
\(\cC^b(X)\) of bounded continuous functions on \(X\), which is
clearly larger (i.e.\ finer) than the vague topology. In particular, a
sequence \((\mu_n) \subseteq \cM^1(X)\) converges narrowly to \(\mu\)
if and only if \(\lim_{n \to \infty} \mu_n(f) = \mu(f)\) for every
\(f \in \cC^b(X)\).

Let us recall a version of the Urysohn lemma for locally compact
spaces that will be used in some proofs.  Its proof can be found, for
instance, in \cite[INT, III, p.~43, lemma~1]{Bbk} or
\cite{PM:UrysohnLC}.
\begin{prop}
  \label{prop:UryLC}
  If \(K\) and \(U\) are a compact and an open subset of \(X\),
  respectively, with \(K \subset U\), then there exists
  \(f \in \cK(X)\) taking values in \([0,1]\), with support contained
  in \(U\), such that \(f=1\) on \(K\).
\end{prop}

We shall often use some basic results that we collect in the next
statement for ease of reference.
\begin{prop}
  \label{prop:gefa}
  The following claims are true:
  \begin{itemize}
  \item[(a)] If \(f\colon X \to \overline{\erre}_+\) is lower
    semicontinuous, then the map
    \begin{align*}
      \cM(X) &\longrightarrow \overline{\erre}_+\\
      \mu &\longmapsto \abs{\mu}(f)
    \end{align*}
    is lower semicontinuous.
  \item[(b)] If \(f\colon X \to \erre\) is bounded, upper
    semicontinuous, and with compact support, then the map
    \begin{align*}
      \cM_+(X) &\longrightarrow \erre\\
      \mu &\longmapsto \mu(f)
    \end{align*}
    is upper semicontinuous.
  \item[(c)] If \((\mu_n) \subseteq \cM^1_+(X)\) converges to \(\mu\)
    vaguely, \(\lim_{n \to \infty} \norm{\mu_n} = \norm{\mu}\),
    \(f\colon X \to \erre\) is a bounded function that is integrable
    with respect to \(\mu\) and \(\mu_n\) for every \(n \in \bN\), and
    the set of points of discontinuity of \(f\) is \(\mu\)-negligible,
    then \(\lim_{n \to \infty} \mu_n(f) = \mu(f)\).
  \end{itemize}
\end{prop}
Here (a) is a small extension of \cite[INT, IV, p.~109, prop.~4]{Bbk}:
for any \(\mu \in \cM(X)\),
\[
  \abs{\mu}(f) = \sup_{\substack{g \in \cK(X) \\ \abs{g} \leq f}}
  \abs{\mu(g)}
\]
where \(\mu \mapsto \mu(g)\) is vaguely continuous (by definition),
thus also \(\mu \mapsto \abs{\mu(g)}\) is vaguely continuous, hence
\(\mu \mapsto \abs{\mu}(f)\) is vaguely lower semicontinuous being the
upper envelope of a collection of vaguely continuous functions.
Furthermore, (b) is \cite[INT, IV, p.~146, cor.~3]{Bbk}, and (c) is a
special case of \cite[INT, IV, p.~201, prop.~22]{Bbk}. If
\((\mu_n) \subseteq \cM(X)\) converges to \(\mu\) vaguely, then (a)
implies that, for every lower semicontinuous
\(f\colon X \to \overline{\erre}_+\),
\(\abs{\mu}(f) \leq \liminf_{n \to \infty} \abs{\mu_n}(f)\); (b)
implies that, for every bounded, upper semicontinuous, compactly
supported \(f\colon X \to \erre\), if \((\mu_n) \subseteq \cM_+(X)\)
converges to \(\mu\) vaguely, then
\(\mu(f) \geq \limsup_{n \to \infty} \mu_n(f)\).
Moreover, (c) implies that a sequence \((\mu_n) \subseteq \cM^1_+(X)\)
converges to \(\mu\) narrowly if and only if \((\mu_n)\) converges to
\(\mu\) vaguely and \(\lim_{n \to \infty} \mu_n(X) = \mu(X)\). An
extension of one implication of this claim to finite (possibly signed)
measures can be deduced from (a) as shown in Corollary
\ref{cor:vatina} below.

\smallskip

The following ``three epsilon'' argument will be used several times.
\begin{lemma}
  \label{lm:3eps}
  Let \(S\) be a set of functions on \(X\) satisfying the following
  condition: for every \(f \in \cK(X)\) there exists a compact set
  \(K \subseteq X\) containing the support of \(f\) such that for
  every \(\varepsilon \in \erre_+^\times\) there exists a function
  \(s \in S\) with support contained in \(K\) and
  \(\norm{f-s} < \varepsilon\).
  If \((\mu_n) \subseteq \cM(X)\) is vaguely bounded and converges to
  \(\mu \in \cM(X)\) pointwise on \(S\), then \((\mu_n)\) converges to
  \(\mu\) vaguely.
\end{lemma}
\begin{proof}
  Let \(f \in \cK(X)\) and \(\varepsilon \in \erre_+^\times\). We are
  going to show that there exists \(n_0 \in \bN\), depending only on
  \(f\) and \(\varepsilon\), such that
  \(\abs{\mu_n(f) - \mu(f)} < \varepsilon\) for every \(n > n_0\).
  By hypothesis there exists a compact set \(K\) such that, setting
  \(N := \sup_{n \in \bN} \abs{\mu_n}(K) + \abs{\mu}(K)\), there
  exists \(s \in S\) with support contained in \(K\) satisfying
  \(\norm{f-s} < \varepsilon/(2N)\). Then one has, for every
  \(n \in \bN\),
  \begin{align*}
    \abs{\mu_n(f) - \mu(f)}
    &\leq \abs{\mu_n(f) - \mu_n(s)}
      + \abs{\mu_n(s) - \mu(s)} + \abs{\mu(s) - \mu(f)}\\
    &\leq \abs{\mu_n}\bigl( \norm{f-s} \bigr)
      + \abs{\mu}\bigl( \norm{f-s} \bigr)
      + \abs{\mu_n(s) - \mu(s)}\\
    &\leq \abs{\mu_n}(K) \frac{\varepsilon}{2N}
      + \abs{\mu}(K) \frac{\varepsilon}{2N}
      + \abs{\mu_n(s) - \mu(s)}\\
    &\leq \frac{\varepsilon}{2} + \abs{\mu_n(s) - \mu(s)},
  \end{align*}
  and there exists \(n_0 \in \bN\), depending on \(s\) (i.e.\ on
  \(f\)) and \(\varepsilon\), such that, for every \(n>n_0\),
  \(\abs{\mu_n(s) - \mu(s)} < \varepsilon/2\), thus also
  \(\abs{\mu_n(f) - \mu(f)} \leq \varepsilon\). This shows that
  \(\lim_{n \to \infty} \mu_n(f) = \mu(f)\), hence that \((\mu_n)\)
  converges to \(\mu\) vaguely.
\end{proof}

Recall that a family \(M \subseteq \cM^1(X)\) is \emph{tight} if for
every \(\varepsilon \in \erre_+^\times\) there exists a compact set
\(K \subseteq X\) such that, for every \(\mu \in M\),
\(\abs{\mu}(X \setminus K) < \varepsilon\).
We shall say that a family of measures in \(\cM^1(X)\) satisfies
the \emph{Prokhorov condition} if it is tight and norm bounded
(cf.\ \cite[INT, IX, p.~63, def.~2]{Bbk}).
\begin{lemma}
  \label{lm:vbt}
  If a set \(M \subseteq \cM^1(X)\) is vaguely bounded and tight, then
  it is norm bounded.
\end{lemma}
\begin{proof}
  Let \(\varepsilon \in \erre_+^\times\) and \(K \subseteq X\) a
  compact set such that \(\abs{\mu}(X \setminus K) < \varepsilon\) for
  every \(\mu \in M\). As \(M\) is vaguely bounded, there exists
  \(N \in \erre_+^\times\), depending only on \(K\), such that
  \(\abs{\mu}(K) < N\) for every \(\mu \in M\). Therefore, for every
  \(\mu \in M\), \(\norm{\mu} = \abs{\mu}(X) < N + \varepsilon\).
\end{proof}

\begin{prop}
  \label{prop:vatina}
  If \((\mu_n) \subseteq \cM^1(X)\) converges vaguely to \(\mu\) and
  it is tight, then \(\mu \in \cM^1(X)\) and \((\mu_n)\) converges
  narrowly to \(\mu\).
\end{prop}
\begin{proof}
  The set \((\mu_n)\) is vaguely bounded and tight, hence it is norm
  bounded by Lemma \ref{lm:vbt}, and by lower semicontinuity of the
  norm with respect to the vague topology (see \cite[INT, IV, p.~61,
  cor.~4]{Bbk}),
  \(\norm{\mu} \leq \liminf_{n \to \infty} \norm{\mu_n} < \infty\).
  Let \(f \in \cC^b(X)\). By linearity, there is no loss of generality
  assuming that the supremum norm of \(f\) is bounded by one. Let
  \(K \subseteq X\) be a compact set such that
  \(\abs{\mu_n}(X \setminus K) < \varepsilon/4\) for every
  \(n \in \bN\). Since \(X \setminus K\) is open, hence its indicator
  function is lower semicontinuous, Proposition \ref{prop:gefa}(a)
  implies that
  \(\abs{\mu}(X \setminus K) \leq \liminf_{n \to \infty} \abs{\mu_n}(X
  \setminus K) < \varepsilon/4\). By Proposition \ref{prop:UryLC}
  there exists a function \(\chi \in \cK(X)\) taking values in
  \([0,1]\) and equal to one on \(K\). One has
  \[
    \abs[\big]{\mu_n(f) - \mu(f)} \leq \abs[\big]{\mu_n(f\chi) - \mu(f\chi)}
    + \abs[\big]{\mu_n(f(1-\chi)) - \mu(f(1-\chi))},
  \]
  where, by vague convergence, there exists \(n_0 \in \bN\) such that
  the first term on the right-hand side is bounded by
  \(\varepsilon/2\) for every \(n > n_0\). Moreover, as the support of
  \(f(1-\chi)\) is contained in \(X \setminus K\),
  \begin{align*}
    \abs[\big]{\mu_n(f(1-\chi)) - \mu(f(1-\chi))}
    &\leq \abs{\mu_n}\bigl(\abs{f(1-\chi)}\bigr)
      + \abs{\mu}\bigl(\abs{f(1-\chi)}\bigr)\\
    &\leq \bigl( \abs{\mu_n}(X \setminus K)
      + \abs{\mu}(X \setminus K) \bigr)
    < \varepsilon/2
  \end{align*}
  for every \(n \in \bN\), hence
  \(\abs{\mu_n(f) - \mu(f)} < \varepsilon\) for every \(n>n_0\).
\end{proof}

\begin{coroll}
  \label{cor:vatina}
  If \((\mu_n) \subseteq \cM^1(X)\) converges to \(\mu\) vaguely and
  \(\lim_{n \to \infty} \norm{\mu_n} = \norm{\mu}\), then \((\mu_n)\)
  converges to \(\mu\) narrowly.
\end{coroll}
\begin{proof}
  By Proposition \ref{prop:vatina} it suffices to show that
  \((\mu_n)\) is tight. Let \(\varepsilon \in \erre_+^\times\). Since
  \(\norm{\mu} = \abs{\mu}(X)\) and there exists a compact set
  \(K \subseteq X\) such that
  \(\abs{\mu}(K) > \abs{\mu}(X) - \varepsilon\), and by Proposition
  \ref{prop:UryLC} there exists \(f \in \cK(X)\) with values in
  \([0,1]\) and equal to one on \(K\), one has
  \(\abs{\mu}(f) > \abs{\mu}(K) > \norm{\mu} -
  \varepsilon\). Moreover,
  \(\abs{\mu_n}(X \setminus K) \leq \abs{\mu_n}(1-f) = \norm{\mu_n} -
  \abs{\mu_n}(f)\), hence
  \[
    \limsup_{n \to \infty} \abs{\mu_n}(X \setminus K) \leq
    \norm{\mu_n} - \liminf_{n \to \infty} \abs{\mu_n}(f),
  \]
  where, by Proposition \ref{prop:gefa}(a),
  \(\liminf_{n \to \infty} \abs{\mu_n}(f) \geq \abs{\mu}(f)\), thus
  \[
    \limsup_{n \to \infty} \abs{\mu_n}(X \setminus K) \leq \norm{\mu}
    - \abs{\mu}(f) < \varepsilon,
  \]
  which shows that \((\mu_n)\) is tight.
\end{proof}

\begin{rmks}
  \label{rmk:vatina}
  (a) Since the norm is lower semicontinuous with respect to the vague
  topology, the condition
  \(\lim_{n \to \infty} \norm{\mu_n} = \norm{\mu}\) in Corollary
  \ref{cor:vatina} is equivalent to
  \(\limsup_{n \to \infty} \norm{\mu_n} \leq \norm{\mu}\), or,
  equivalently,
  \(\limsup_{n \to \infty} \abs{\mu_n}(X) \leq \abs{\mu}(X)\).
  \smallskip\par\noindent
  (b) The reverse implication of Corollary \ref{cor:vatina} is not
  true, that is, the equivalence between narrow convergence and vague
  convergence plus convergence of the norms for sequences of positive
  measures (a direct consequence of Proposition \ref{prop:gefa}(c), as
  mentioned above) does not extend to signed measures. For example,
  the sequence of measures \((\mu_n) \subset \cM^1(\erre)\) defined by
  \(\mu_n := \varepsilon_{1/n} - \varepsilon_{-1/n}\) for every
  \(n \in \bN\) converges narrowly, in particular vaguely, to the zero
  measure, but \(\norm{\mu_n}=2\) for every \(n \in \bN\).
  \smallskip\par\noindent
  (c) The boundedness in norm of a sequence of measures alone, or even
  the convergence of their norms, does not imply its tightness, as the
  elementary example
  \((\mu_n) := (\varepsilon_n) \subset \cM^1_+(\erre)\) shows, which is
  clearly not tight even though \(\norm{\mu_n}=1\) for every
  \(n \in \bN\).
\end{rmks}

In the case of finite positive measures, the relations between vague
and narrow convergence discussed so far can be summarized as follows.
\begin{prop}
  Let \((\mu_n) \subset \cM^1_+(X)\) and \(\mu \in
  \cM^1_+(X)\). The following claims are equivalent:
  \begin{itemize}
  \item[(a)] \((\mu_n)\) converges narrowly to \(\mu\);
  \item[(b)] \((\mu_n)\) converges vaguely to \(\mu\) and
    \(\limsup_{n \to \infty} \mu_n(X) \leq \mu(X)\);
  \item[(c)] \((\mu_n)\) converges vaguely to \(\mu\) and \((\mu_n)\)
    is tight;
  \item[(d)] \((\mu_n)\) converges vaguely to \(\mu\) and \((\mu_n)\)
    satisfies the Prokhorov conditions.
  \end{itemize}
\end{prop}
\begin{proof}
  As in Remark \ref{rmk:vatina}(a), the statement in (b) is equivalent to
  saying that \((\mu_n)\) converges vaguely to \(\mu\) and
  \(\lim_{n \to \infty} \norm{\mu_n} = \norm{\mu}\), hence the
  equivalence of (a) and (b) is a special case of Proposition
  \ref{prop:gefa}(c).
  The equivalence of (c) and (d) is provided by Lemma \ref{lm:vbt}.
  Moreover, (c) implies (a) by Proposition \ref{prop:vatina}, and,
  finally, (a) implies (d) by Prokhorov's theorem (cf.\ \cite[INT, IX,
  p.~64, th.~2]{Bbk}).
\end{proof}

\subsubsection{Characterization of vague convergence for positive measures}
We are going to prove some characterizations of vague convergence for
positive measures on a locally compact space that are close to results
by Aleksandrov for narrow convergence (cf., e.g.,
\cite[Theorem~8.2.3]{Bog:MT}), and that sometimes are collectively
called portmanteau theorem (as in, e.g., \cite{Dud:RAP}). Even though
most likely the result can be extrapolated from the literature, there
does not seem to be a reference containing this formulation.
The setting is the same as in \S\ref{sssec:cmdgf}. The closure and the
boundary of a set \(E \subseteq X\) are denoted by \(\overline{E}\)
and \(\partial E\), respectively.

\begin{lemma}
  \label{lm:UryV}
  Let \(K\) and \(U\) be a compact and an open relatively compact
  subset of \(X\), respectively, such that \(K \subset U\).  Then
  there exists an open relatively compact subset \(V\) of \(X\) with
  \(\mu(\partial V) = 0\) such that
  \[
    K \subset V \subset \overline{V} \subset U.
  \]
\end{lemma}
\begin{proof}
  Thanks to Proposition \ref{prop:UryLC}, there exists a continuous
  function \(f\) with compact support \(K_1\) contained in \(U\) taking
  values in the interval \([0,1]\) such that \(f=1\) on \(K\). For
  every \(t \in \mathopen]0,1\mathclose[\), the set
  \(V_t := f^\leftarrow(\mathopen]t,1\mathclose])\) is open and
  satisfies \(K \subset V_t\) as well as
  \[
    V_t \subset \overline{V_t} \subseteq f^\leftarrow([t,1])
    \subseteq K_1,
  \]
  in particular \(V_t\) is relatively compact and contained in
  \(U\). Clearly
  \[
    \partial V_t = \overline{V_t} \setminus V_t
    \subseteq f^\leftarrow([t,1]) \setminus
    f^\leftarrow(\mathopen]t,1\mathclose])
    = f^\leftarrow(\{t\}).
  \]
  The family of sets
  \((f^\leftarrow(\{t\}))_{t \in \mathopen]0,1\mathclose[}\) is composed
  of Borel measurable pairwise disjoint sets contained in \(K_1\), and
  \(\mu(K_1)\) is finite because \(K_1\) is compact. Therefore the set
  of \(t \in \mathopen]0,1\mathclose[\) such that
  \(\mu(f^\leftarrow(\{t\}))\) is nonzero is at most countable, in
  particular there exists \(t \in \mathopen]0,1\mathclose[\) such that
  \(V:=V_t\) contains \(K\), is open with compact closure contained in
  \(U\), and \(\mu(\partial V)=0\) as claimed.
\end{proof}

\begin{thm}
  \label{thm:Ava}
  Let \((\mu_n) \subseteq \cM_+(X)\) and \(\mu \in \cM_+(X)\).  The
  following claims are equivalent:
  \begin{itemize}
    \setlength{\itemsep}{0pt}
    \setlength{\parskip}{4pt}
  \item[(a)] \((\mu_n)\) converges to \(\mu\) vaguely.
  \item[(b)] \(\mu(K) \geq \limsup_{n \to \infty} \mu_n(K)\) for every
    compact subset \(K\) of \(X\), and
    \(\mu(U) \leq \liminf_{n \to \infty} \mu_n(U)\) for every open
    relatively compact subset \(U\) of \(X\).
  \item[(c)] \(\lim_{n \to \infty} \mu_n(B) = \mu(B)\) for every
    relatively compact Borel measurable set \(B\) such that
    \(\mu(\partial B) = 0\).
  \item[(d)] \(\mu(f) \geq \limsup_{n \to \infty} \mu_n(f)\) for every
    upper semicontinuous positive function \(f\) with compact support,
    and \(\mu(f) \leq \liminf_{n \to \infty} \mu_n(f)\) for every
    lower semicontinuous positive function \(f\) with compact support.
  \end{itemize}
\end{thm}
\begin{proof}
  Proposition \ref{prop:gefa} yields that (a) implies (d), and it is
  clear that (d) implies (a), so (a) and (d) are equivalent.
  
  Recalling that indicator functions of open sets are lower
  semicontinuous and indicator functions of closed sets are upper
  semicontinuous, it is immediate that (d) implies (b).
  
  Let us show that (b) implies (c): if \(B\) is a relatively
  compact Borel measurable set such that \(\mu(\partial B)=0\),
  denote the closure and the interior of \(B\) by \(K\) and \(U\),
  respectively, so that \(U \subseteq B \subseteq K\) with \(U\) open
  and \(K\) compact. Since \(\partial B = K \setminus U\), one has
  \(\mu(U) = \mu(B) = \mu(K)\), thus also
  \[
    \mu(B) = \mu(U) \leq \liminf_{n \to \infty} \mu_n(U)
    \leq \liminf_{n \to \infty} \mu_n(B),
  \]
  as well as
  \[
    \limsup_{n \to \infty} \mu_n(B) \leq \limsup_{n \to \infty} \mu_n(K)
    \leq \mu(K) = \mu(B),
  \]
  that together imply \(\lim_{n \to \infty} \mu_n(B) = \mu(B)\).
  
  Let us show that (c) implies (b): if \(K\) is a compact subset of
  \(X\), for every \(\varepsilon \in \erre_+^\times\) there exists a
  relatively compact open set \(U \supset K\) such that
  \(\mu(U) < \mu(K) + \varepsilon\) (this kind of outer regularity
  property follows by \cite[INT, IV, p.~152, th.~4 and TG, I, p.~65,
  prop.~10]{Bbk}). By Lemma \ref{lm:UryV} there exists an open set \(V\)
  with compact closure such that \(\mu(\partial V)=0\) and
  \(K \subset V \subset \overline{V} \subset U\), which implies
  \(\mu_n(K) \leq \mu_n(V)\), thus also
  \[
    \limsup_{n \to \infty} \mu_n(K) \leq \limsup_{n \to \infty} \mu_n(V)
    = \lim_{n \to \infty} \mu_n(V) = \mu(V) \leq \mu(U)
    < \mu(K) + \varepsilon,
  \]
  as well as \(\limsup_{n \to \infty} \mu_n(K) \leq \mu(K)\) by
  the arbitrariness of \(\varepsilon\).
  Analogously, if \(U\) is an open subset of \(X\) with compact
  closure, for every \(\varepsilon \in \erre_+^\times\) there exists a
  compact set \(K \subset U\) such that
  \(\mu(K) > \mu(U) - \varepsilon\), and, by Lemma \ref{lm:UryV},
  there exists an open set \(V\) with \(\mu(\partial V)=0\) such that
  \(K \subset V \subseteq U\), so that
  \(\mu(V) \geq \mu(K) > \mu(U) - \varepsilon\). This implies,
  together with \(\mu_n(V) \leq \mu_n(U)\), that
  \[
    \mu(U) - \varepsilon < \mu(V) = \lim_{n \to \infty} \mu_n(V)
    = \liminf_{n \to \infty} \mu_n(V)
    \leq \liminf_{n \to \infty} \mu_n(U),
  \]
  thus also, by arbitrariness of \(\varepsilon\),
  \(\mu(U) \leq \liminf_{n \to \infty} \mu_n(U)\).

  Finally, let us show that (c) implies (a). Assume, without loss of
  generality, that \(f \in \cK_+(X)\), and denote the support of \(f\)
  by \(K\) and the maximum of \(f\) by \(m\).
  For every \(t \in I := \mathopen]0,1\mathclose[\), the set
  \(V_t := \{f>t\}\) is open and, being contained in \(K\), relatively
  compact. As in the proof of Lemma \ref{lm:UryV}, the closure of
  \(V_t\) is contained in \(\{f \geq t\}\), hence
  \(\partial V_t \subseteq \{f=t\} = f^\leftarrow(\{t\})\), and only
  at most countably many sets in the collection
  \((\partial V_t)_{t \in I}\) have nonzero \(\mu\) measure. Therefore
  \(\mu(\partial V_t)=0\) for almost every \(t \in [0,1]\), hence
  \(\lim_{n \to \infty} \mu_n(V_t) = \mu(V_t)\) for almost every
  \(t \in [0,1]\). Moreover, \(\mu_n(V_t) \leq \mu_n(K)\) for every
  \(n \in \bN\) and, as we have already shown that (c) implies (b),
  there exists \(n_0 \in \bN\) such that \(\mu_n(K) < \mu(K) + 1\) for
  every \(n>n_0\), hence \(\mu_n(V_t) < \mu(K) + 1\) for a.e.\
  \(t \in [0,1]\) for every \(n>n_0\). Recalling that, for any Radon
  measure \(\nu\) on \(X\), one has
  \[
    \nu(f) = \int_0^m \nu(\{f>t\}) \,dt = \int_0^m \nu(V_t) \,dt,
  \]
  it follows by the dominated convergence theorem that
  \[
    \lim_{n \to \infty} \mu_n(f)
    = \lim_{n \to \infty} \int_0^m \mu_n(V_t) \,dt
    = \int_0^m \mu(V_t) \,dt = \mu(f),
  \]
  thus finishing the proof.
\end{proof}

\begin{rmk}
  \label{rmk:noAs}
  The characterizations of vague convergence in Theorem \ref{thm:Ava}
  do not hold for signed measure. For instance, consider the sequence
  \((\mu_n) := (-\varepsilon_{1/n}) \subset \cM(\erre)\) that
  converges vaguely to \(\mu := -\varepsilon_0\). The indicator
  function \(f\) of the open set \(A := \mathopen]0,1\mathclose[\) is
  lower semicontinuous and
  \(\mu_n(f) = -\varepsilon_{1/n}(\mathopen]0,1\mathclose[) = -1\) for
  every \(n\), while
  \(\mu(f) = -\varepsilon_0(\mathopen]0,1\mathclose[) = 0\).
  As a further example, consider the sequence
  \((\mu_n) := (\varepsilon_{1/n} - \varepsilon_{-1/n}) \subset
  \cM(\erre)\) that converges vaguely to \(\mu=0\). The compact and
  Borel measurable set \(B = [0,1]\) clearly satisfies
  \(\mu(\partial B)=0\) and \(\mu(B)=0\). However, \(\mu_n(B) = 1\)
  for every \(n \in \bN\), hence
  \(\lim_{n\to \infty} \mu_n(B) = 1 \neq 0 = \mu(B)\).
\end{rmk}

\subsubsection{Vague convergence of measures on \(\erre\)}
\label{ssec:vcr}
If \(\nu \in \cM(\erre)\), we shall say that a right-continuous
function of locally bounded variation \(G\colon \erre \to \erre\) is a
\emph{primitive} of \(\nu\) if \(\nu\) is the Lebesgue-Stieltjes
measure defined by \(G\), i.e.\ if, for every \(x,y \in \erre\) with
\(x < y\), \(\nu(\mathopen]x,y\mathclose]) = G(y)-G(x)\). It is well
known that the set of all primitive of \(\nu\) is
\(\{G + c:\, c \in \erre\}\). The \emph{increments} of the function
\(G\) are defined as
\(\{\Delta G(x,y) := G(y) - G(x) :\, x,y \in \erre\}\). Clearly all
primitives of \(\nu\) have the same increments.

\begin{thm}
  \label{thm:vr}
  Let \(\mu \in \cM(\erre)\), \((\mu_n) \subset \cM(\erre)\),
  \(G\colon \erre \to \erre\) a primitive of \(\mu\), and
  \((G_n\colon \erre \to \erre)\) a sequence of functions such that
  \(G_n\) is a primitive of \(\mu_n\) for every \(n \in \bN\).  The
  sequence \((\mu_n)\) converges vaguely to \(\mu\) if and only if
  \((\mu_n)\) is vaguely bounded and every subsequence of \((G_n)\)
  admits a further subsequence the increments of which converge to
  those of \(G\) on a cocountable subset of \(\erre\).
\end{thm}
\begin{proof}
  To prove sufficiency, let \((G_{n'})\) be a subsequence of \((G_n)\)
  and \((G_{n''})\) a subsequence of \((G_{n'})\) such that
  \((\Delta G_{n''}(x,y))\) converges to \(\Delta G(x,y)\) for all
  \(x,y \in C\), with \(C \subseteq \erre\) a cocountable set, in
  particular dense in \(\erre\).
  Let us show that the set \(S\) of simple functions of the form
  \(s = \sum_{j=1}^m a_j \ind{\mathopen]x_j,y_j\mathclose]}\), where
  \((a_j) \subset \erre\) and \(x_j,y_j \in C\) for all \(j\),
  satisfies the hypotheses of Lemma \ref{lm:3eps}.  In fact,
  \(f \in \cK(\erre)\) is uniformly continuous, i.e.\ for every
  \(\varepsilon \in \erre_+^\times\) there exists
  \(\delta \in \erre_+^\times\) such that, for every \(x,y \in \erre\)
  with \(\abs{x-y}<\delta\), one has \(\abs{f(x)-f(y)}<\varepsilon\).
  Let \(a,b \in C\) be such that the support of \(f\) is contained in
  \(\mathopen]a,b\mathclose]\). As \(C\) is dense in \(\erre\), there
  exists a finite collection \(\{x_1,\ldots,x_m\} \subset C\) with
  \(x_i < x_{i+1}\), \(0 < x_{i+1}-x_i < \delta\) for all
  \(i = 1,\ldots,m-1\), in particular
  \(\abs{f(x) - f(x_i)} < \varepsilon\) for every
  \(x \in \mathopen]x_i,x_{i+1}\mathclose]\), so that
  \(s := \sum_{i=1}^{m-1} f(x_i)
  \ind{\mathopen]x_i,x_{i+1}\mathclose]}\) satisfies
  \(\norm{f-s} < \varepsilon\).  This shows that \(S\) satisfies the
  hypotheses of Lemma \ref{lm:3eps}.
  Moreover, the identity
  \[
    \mu_{n''}(s) = \sum_{j=1}^m a_j \bigl( G_{n''}(y_j) - G_{n''}(x_j)
    \bigr)
  \]
  immediately implies that \((\mu_{n''}(s))\) converges to \(\mu(s)\).
  Since \((\mu_{n''})\) is vaguely bounded, Lemma \ref{lm:3eps}
  implies that \((\mu_{n''})\) converges to \(\mu\) vaguely, thus also
  that every subsequence of \((\mu_n)\) admits a further subsequence
  that converges vaguely to \(\mu\). This in turn implies that
  \((\mu_n)\) itself converges vaguely to \(\mu\).

  Turning to the proof of necessity, the vague boundedness of
  \((\mu_n)\) is a consequence of its vague convergence to \(\mu\).
  Let \(H_n := G_n - G_n(0)\) for every \(n \in \bN\).  Note that
  \(H_n\) is a primitive of \(\mu_n\) for every \(n \in \bN\), and the
  vague boundedness of \((\mu_n)\) implies that \((G_n)\), thus also
  \((H_n)\), have locally uniformly bounded variation. Moreover,
  \((H_n)\) is locally uniformly bounded by an argument entirely
  analogous to the proof of Lemma \ref{lm:triv}(c): for any compact
  interval \(I \subset \erre\), denoting a compact interval of
  \(\erre\) containing \(I\) and zero by \(I_0\),
  \[
    \sup_{n \in \bN} \sup_{x \in I} \abs{H_n(x)}
    \leq \sup_{n \in \bN} \sup_{x \in I_0} \abs{G_n(x) - G_n(0)}
    \leq \sup_{n \in \bN} V(G_n;I_0) < \infty,
  \]
  where \(V(G_n;I_0)\) denotes the variation of \(G_n\) on the
  interval \(I_0\).  In particular, for any subsequence \((G_{n'})\)
  of \((G_n)\), \((H_{n'})\) is locally bounded and has locally
  uniformly bounded variation.  Lemma \ref{lm:Helly}(b) then yields
  the existence of a subsequence \((G_{n''}) \subseteq (G_{n'})\) and
  a function \(H_0\) of locally bounded variation such that
  \((H_{n''})\) converges to \(H_0\) pointwise. Denoting the
  right-continuous version of \(H_0\) by \(H\), \((H_{n''})\)
  converges to \(H\) pointwise on a cocountable set \(C\). Therefore,
  for every \(x,y \in C\),
  \[
    \lim_{n'' \to \infty} \Delta G_{n''}(x,y)
    = \lim_{n'' \to \infty} \bigl( H_{n''}(y) - H_{n''}(x) \bigr)
    = \Delta H(x,y),
  \]
  i.e.\ \((\Delta G_{n''})\) converges to \(\Delta H\) pointwise on \(C\).
  Recalling that all primitives of a measure have the same increments,
  it only remains to show that \(H\) is a primitive of \(\mu\). If
  \(\varphi \in \cK(\erre)\) is of class \(\cC^1\), the
  integration-by-parts formula and the dominated convergence theorem
  yield, recalling that \((H_n)\) is uniformly bounded on the support
  of \(\varphi\),
  \[
    \mu(\varphi) = \lim_{n \to \infty} \mu_n(\varphi)
    = \lim_{n \to \infty} \int \varphi\,dH_n
    = - \lim_{n \to \infty} \int \varphi' H_n
    = - \int \varphi' H = \int \varphi\,dH.
  \]
  Since \(\cK(\erre) \cap \cC^1(\erre)\) is dense in \(\cK(\erre)\),
  \(H\) is a primitive of \(\mu\), whence
  \((\Delta G_{n''}) = (\Delta H_{n''})\) converges to
  \(\Delta H = \Delta G\) pointwise on the cocountable set \(C\).
\end{proof}

\begin{rmk}
  Sufficiency could be proved by an argument based on the
  integration-by-parts formula entirely analogous to the proof of
  necessity. Namely, if \((n') \subseteq (n)\),
  \((n'') \subseteq (n')\), and
  \(\lim_{n'' \to \infty} \bigl( G_{n''}(x) - G_{n''}(y) \bigr) = G(x) -
  G(y)\) for all \(x,y\) in a \(\mu\)-conegligible set \(D\), choosing
  \(a \in D\), the sequence \((H_{n''}) := (G_{n''} - G_{n''}(a))\)
  converges pointwise to \(H := G - G(a)\) on \(D\), and clearly
  \((H_{n''})\) and \(H\) are primitives of \((\mu_{n''})\) and
  \(\mu\), respectively. Therefore, for every
  \(\varphi \in \cK(\erre)\) of class \(\cC^1\), integrating by parts,
  \[
    \mu_{n''}(\varphi) = \int \varphi\,dH_{n''} = - \int \varphi' H_{n''},
  \]
  hence, as the vague boundedness of \((\mu_n)\) implies the local
  uniform boundedness of \((H_{n''})\), by the dominated convergence
  theorem and another integration by parts,
  \[
    \lim_{n'' \to \infty} \mu_{n''}(\varphi) = - \int \varphi' H
    = \int \varphi\,dH = \mu(\varphi).
  \]
  By the arbitrariness of \((n')\) and \((n'')\), this implies that
  the whole sequence \((\mu_n)\) converges to \(\mu\) pointwise on
  \(\cK(\erre) \cap \cC^1(\erre)\). Since this set is dense in
  \(\cK(\erre)\), it follows by Lemma \ref{lm:3eps}, or by the
  equicontinuity of \((\mu_n)\), that \((\mu_n)\) converges to \(\mu\)
  vaguely.
\end{rmk}

\begin{coroll}
  \label{cor:w*va}
  Let \((F_n\colon \erre \to \erre)\) be a sequence of functions with
  locally uniformly bounded variation and
  \((\mu_n) \subset \cM(\erre)\) the corresponding sequence of their
  Lebesgue-Stieltjes measures. If there exists \(G \in L^\infty_\loc\)
  such that \((F_n)\) converges to \(G\) in the
  \(\sigma(L^\infty_\loc,L^1_\uc)\) topology, then there exists a
  right-continuous function with locally bounded variation \(F\) equal
  to \(G\) a.e.\ such that, denoting the Lebesgue-Stieltjes measure
  associated to \(F\) by \(\mu\), \((\mu_n)\) converges to \(\mu\)
  vaguely.
\end{coroll}
\begin{proof}
  Since \((F_n)\) has locally uniformly bounded variation, \((\mu_n)\)
  is vaguely bounded. By Proposition \ref{prop:bvw*l} there exists a
  function \(F\) with locally bounded variation such that every
  subsequence \((F_{n'})\) admits a further subsequence \((F_{n''})\)
  that converges to \(F\) pointwise on a cocountable set
  \(C\). Therefore \((\Delta F_{n''})\) converges to \(\Delta F\)
  pointwise on \(C\), hence \((\mu_n)\) converges to \(\mu\) vaguely
  by Theorem \ref{thm:vr}.
\end{proof}

\begin{coroll}
  \label{cor:vlw*incr}
  A sequence \((\mu_n) \subset \cM(\erre)\) converges to \(\mu\)
  vaguely if and only if \((\mu_n)\) is vaguely bounded and
  \((\Delta G_n)\) converges to \(\Delta G\) in the
  \(\sigma(L^\infty_\loc(\erre^2),L^1_\uc(\erre^2))\) topology.
\end{coroll}
\begin{proof}
  If \((\mu_n)\) converges vaguely to \(\mu\), then \((\mu_n)\) is
  vaguely bounded and, by Theorem \ref{thm:vr}, for every
  \((n') \subseteq (n)\) there exists \((n'') \subseteq (n')\) such
  that
  \[
    \lim_{n'' \to \infty} \Delta G_{n''}(x,y) = \Delta G(x,y)
  \]
  for every \(x\) and \(y\) in a cocountable subset \(C\) of
  \(\erre\). That is, setting \(N := \erre \setminus C\), convergence
  takes place for every
  \((x,y) \in \erre^2 \setminus \bigl( (N \times \erre) \cup (\erre
  \times N) \bigr)\), where both \(N \times \erre\) and
  \(\erre \times N\) have Lebesgue measure zero in \(\erre^2\), hence
  \((\Delta G_{n''})\) converges to \(\Delta G\) a.e.\ in \(\erre^2\).
  Since \((G_n)\) has locally uniformly bounded variation,
  \((\Delta G_n)\) is uniformly bounded on every compact set of
  \(\erre^2\), hence \((\Delta G_n)\) converges to \(\Delta G\) in the
  \(\sigma(L^\infty_\loc(\erre^2),L^1_\uc(\erre^2))\) topology by (the
  same argument used in the proof of) Lemma \ref{lm:triv}(b).

  Conversely, assume that \((\mu_n)\) is vaguely bounded and there is
  a function \(H \in L^\infty_\loc(\erre^2)\) such that
  \((\Delta G_n)\) converges to \(H\) in the
  \(\sigma(L^\infty_\loc(\erre^2),L^1_\uc(\erre^2))\) topology.  Then,
  for every \(\varphi,g \in L^1_\uc(\erre)\), every \(n \in \bN\), and
  every \(F_n = G_n \operatorname{mod} \erre\), Fubini's theorem
  yields
  \[
    \int_{\erre^2} \Delta G_n(x,y) \varphi(x) g(y) \,dx\,dy
    = \int_\erre g \int_\erre F_n\varphi
    - \int_\erre \varphi \int_\erre F_ng
    = \ip{g}{1} \ip{F_n}{\varphi}
      - \ip{\varphi}{1} \ip{F_n}{g}.
  \]
  Let \(g\) be such that \(\ip{g}{1} \neq 0\) and, for every
  \(n \in \bN\), choose \(F_n\) such that \(\ip{F_n}{g} = 0\), that is, let
  \[
    F_n := G_n - \frac{\ip{G_n}{g}}{\ip{g}{1}}.
  \]
  Since \((F_n)\) is a sequence of pointwise bounded continuous linear
  maps on \(L^1_\uc\) and \(L^1_\uc\), being a colimit of Banach
  spaces, is barrelled (see, e.g., \cite[EVT, III, p.~25,
  cor.~3]{Bbk}), it follows by the uniform boundedness principle (see,
  e.g., \cite[EVT, III, p.~16, prop.~4 and p.~26, cor.~2]{Bbk}) and
  the identification of \(L^\infty_\loc\) with the dual of \(L^1_\uc\)
  that there exists \(F \in L^\infty_\loc\) such that \((F_n)\)
  converges to \(F\) pointwise on \(L^1_\uc\), i.e.\ that \((F_n)\)
  converges to \(F\) in the \(\sigma(L^\infty_\loc,L^1_\uc)\)
  topology.  By Corollary \ref{cor:w*va}, \(F\) is equal almost
  everywhere to a right-continuous function with locally bounded
  variation, still denoted by \(F\), and, denoting its associated
  Lebesgue-Stieltjes measure by \(\nu\), \((\mu_n)\) converges vaguely
  to \(\nu\). Then \(\nu = \mu\), thus also \(\Delta G = \Delta F\).
\end{proof}

If \((\mu_n)\) is a sequence of measures on \(\erre\) and \((G_n)\) a
corresponding sequence of primitives, we shall say that \((G_n)\) is
\emph{normalized} if \(G_n(0)=0\). Note that if \((G_n)\) is an
arbitrary sequence of primitives, then \((H_n) := (G_n - G_n(0))\) is
normalized.
\begin{coroll}
  A sequence \((\mu_n) \subset \cM(\erre)\) converges vaguely if it is
  vaguely bounded and a normalized sequence of primitives \((H_n)\)
  converges in the \(\sigma(L^\infty_\loc,L^1_\uc)\) topology. In this
  case, the limit of \((H_n)\) in the \(\sigma(L^\infty_\loc,L^1_\uc)\)
  topology is equal almost everywhere to a function \(H\) of locally
  bounded variation that is a primitive of the vague limit of
  \((\mu_n)\).
\end{coroll}
\begin{proof}
  Let \((\mu_n)\) be vaguely bounded and \((H_n)\) a normalized
  sequence of primitives. Then, as in the proof of Theorem
  \ref{thm:vr}, \((H_n)\) has locally uniformly bounded variation and
  is locally uniformly bounded. By Corollary \ref{cor:w*va}, if
  \((H_n)\) converges to \(H_0\) in the
  \(\sigma(L^\infty_\loc,L^1_\uc)\) topology, there exists a function
  of locally bounded variation \(H\), equal to \(H_0\) almost
  everywhere, such that \((\mu_n)\) converges vaguely to the
  Lebesgue-Stieltjes measure determined by \(H\).
\end{proof}

\begin{rmk}
  It is \emph{not} true that the vague convergence of a sequence
  \((\mu_n) \subset \cM(\erre)\) implies the convergence in the
  \(\sigma(L^\infty_\loc,L^1_\uc)\) topology of an arbitrary sequence
  of normalized primitives. For example, if
  \(\mu_n := -\varepsilon_{-1/n} + \varepsilon_{1/n}\) for every
  \(n \in \bN\), then
  \(H_n := \ind{\mathopen]-\infty,-1/n\mathclose[} +
  \ind{\mathopen[1/n,+\infty\mathclose[}\) is a normalized primitive
  of \(\mu_n\) for every \(n \in \bN\), but \((\mu_n)\) tends to zero
  vaguely while \((H_n)\) tends to one almost everywhere, hence also
  in the \(\sigma(L^\infty,L^1)\) topology. Also adding an absolute
  continuity condition on the normalized primitives does not change
  the picture. In fact, the sequence \((H_n)\) defined by
  \(H_n \colon x \mapsto \abs{x}/n \wedge 1\) for every \(n \in \bN\)
  is uniformly bounded, has variation uniformly bounded (by two), and
  satisfies \(H_n(0)=0\) for every \(n \in \bN\). Therefore \((H_n)\)
  is a sequence of normalized primitives of \((\mu_n)\) defined by
  \(\mu_n := ( -n\ind{\mathopen[-1/n,0\mathclose[} +
  n\ind{\mathopen[0,1/n\mathclose[} ) \cdot \operatorname{Leb}\) for
  every \(n \in \bN\). If \(\varphi \in \cK(\erre)\),
  \[
    \mu_n(\varphi) = -n \int_{-1/n}^0 \varphi + n\int_0^{1/n} \varphi,
  \]
  from which it follows that
  \(\lim_{n \to \infty} \mu_n(\varphi) =
  -\varphi(0)+\varphi(0)=0\). On the other hand, \((H_n)\) tends to
  one almost everywhere, hence also in \(\sigma(L^\infty,L^1)\).
\end{rmk}

By a reasoning analogous to the one used to show that the dual of
\(L^1_\uc\) is \(L^\infty_\loc\), or by general results on duals of
subspaces of locally convex spaces (cf., e.g., \cite[EVT, IV,
p.~8]{Bbk}), it is readily seen that the dual of the (closed) subspace
\(L^1_{\uc,0}\) of \(L^1_\uc\) formed of functions with zero integral
can be identified with the quotient space \(L^\infty_\loc/\erre\).

\begin{coroll}
  \label{cor:valoco}
  If a sequence \((\mu_n) \subset \cM(\erre)\) converges vaguely, then
  every sequence of primitives \((G_n)\) converges in the
  \(\sigma(L^\infty_\loc/\erre,L^1_{\uc,0})\) topology. In this case,
  every element in the equivalence class of the limit of \((G_n)\) is
  equal almost everywhere to a function of locally bounded variation
  that is a primitive of the vague limit of \((\mu_n)\).
\end{coroll}
\begin{proof}
  Recall that the primitives of any \(\nu \in \cM(\erre)\) differ by a
  constant, hence they coincide in \(L^\infty_\loc/\erre\). Moreover,
  note that, by the fundamental theorem of calculus,
  \(\{\varphi':\, \varphi \in \cK(\erre) \cap \cC^1(\erre)\} = \cK_0
  := \{\varphi \in \cK(\erre):\, \ip{\varphi}{1} = 0\}\). Therefore,
  for every \(n \in \bN\), for every primitive \(G_n\) of \(\mu_n\),
  and for every \(\varphi \in \cK(\erre) \cap \cC^1(\erre)\), the
  integration-by-parts formula yields
  \(\mu_n(\varphi) = - \ip{G_n}{\varphi'}\). The vague convergence of
  \((\mu_n)\) hence implies that \((G_n) \subset L^\infty_\loc/\erre\)
  converges pointwise on \(\cK_0\). Let us show that \((G_n)\)
  converges pointwise on the larger space \(L^1_{\uc,0}\). Let
  \(f \in L^1_{\uc,0}\), denote its support by \(K\), and fix an
  \(\varepsilon \in \erre_+^\times\). There exists
  \(\varphi \in \cC^1\) with support contained in \(K\) such that
  \(\norm{f - \varphi}_{L^1(K)} < \varepsilon/2\), in particular
  \(\abs{\ip{\varphi}{1} - \ip{f}{1}} = \abs{\ip{\varphi}{1}}<
  \varepsilon/2\). Let \(\rho \in \cK(K)\) with
  \(\norm{\rho}_{L^1(K)}=1\) and introduce the function
  \(\psi \in \cK_0(K)\) defined by
  \(\psi := \varphi - \ip{\varphi}{1} \rho\). Then
  \[
    \norm{f - \psi}_{L^1(K)} \leq \norm{f - \varphi}_{L^1(K)}
    + \norm{\varphi - \psi}_{L^1(K)}%
    < \varepsilon/2 + \abs{\ip{\varphi}{1}} \norm{\rho}_{L^1(K)}%
    < \varepsilon.
  \]
  Since \((\mu_n)\) is vaguely bounded, \((G_n)\) has locally
  uniformly bounded variation, hence the normalized sequence
  \((H_n) := (G_n - G_n(0))\) is locally uniformly bounded, and
  clearly
  \[
    \ip{G_n}{f} = \ip{H_n}{f} = \ip{H_n}{\psi} + \ip{H_n}{f-\psi},
  \]
  where \(\lim_{n \to \infty} \ip{H_n}{\psi}\) is well defined because
  \(\psi \in \cK_0\), and, setting
  \(N := \sup_{n \in \bN} \norm{H_n}_{L^\infty(K)}\),
  \[
    \abs[\big]{\ip{H_n}{f-\psi}} \leq N \norm{f-\psi}_{L^1(K)} <
    N\varepsilon,
  \]
  hence \(\lim_{n \to \infty} \ip{G_n}{f}\) is also well defined. This
  also shows that \((G_n)\) is pointwise bounded on \(L^1_{\uc,0}\),
  which is a colimit (strict inductive limit) of Banach spaces, hence
  barrelled, therefore, in analogy to the proof of Corollary
  \ref{cor:vlw*incr}, there exists \(G \in L^\infty_\loc/\erre\) such
  that \(\lim_{n \to \infty} G_nf = Gf\) for every
  \(f \in L^1_{\uc,0}\). Therefore, denoting the vague limit of
  \((\mu_n)\) by \(\mu\) and a primitive of \(\mu\) by \(H\), one has,
  for every \(\varphi \in \cK(\erre) \cap \cC^1(\erre)\),
  \(\mu(\varphi) = - \ip{H}{\varphi'}\) as well as
  \(\mu(\varphi) = \lim_{n \to \varphi} \mu_n(\varphi) = -\lim_{n \to
    \infty} \ip{G_n}{\varphi'} = -\ip{G}{\varphi'}\), hence
  \(\ip{H-G}{\varphi'}=0\). By an approximation procedure already
  used, this implies \(\ip{H-G}{f}=0\) for every
  \(f \in L^1_{\uc,0}\), hence \(H=G\) in \(L^\infty_\loc/\erre\), in
  particular there exists a constant \(a \in \erre\) such that
  \(H = G+a\) almost everywhere.
\end{proof}
\begin{rmk}
  \label{rmk:vabobv}
  In order to show that \(G\) is equal a.e.\ to a primitive of \(\mu\),
  it is enough to show that \(G\) has locally bounded variation, for
  which one could equivalently argue as follows: since, for every
  \(\varphi \in \cK(\erre) \cap \cC^1(\erre)\),
  \(\lim_{n \to \infty} \mu_n(\varphi) = -\ip{G}{\varphi'}\) and
  \((\mu_n)\) is vaguely bounded, i.e.\
  \(\abs{\mu_n(\varphi)} \lesssim \norm{\varphi}\) with implicit
  constant depending on the support of \(\varphi\) but not on \(n\),
  one obtains \(\abs{\ip{G}{\varphi'}} \lesssim \norm{\varphi}\),
  which is tantamount to \(G\) having locally bounded variation.
\end{rmk}

\begin{prop}
  \label{prop:valoco}
  A sequence \((\mu_n) \subset \cM(\erre)\) converges vaguely if and
  only if \((\mu_n)\) is vaguely bounded and every sequence of
  primitives \((G_n)\) of \((\mu_n)\) converges in the
  \(\sigma(L^\infty_\loc/\erre,L^1_{\uc,0})\) topology. In this case,
  every element in the equivalence class of the limit of \((G_n)\) is
  equal almost everywhere to a function of locally bounded variation
  that is a primitive of the vague limit of \((\mu_n)\).
\end{prop}
\begin{proof}
  The necessity is proved in Corollary \ref{cor:valoco}.
  To prove sufficiency, let \(G\) be any element in the equivalence
  class of the limit of \((G_n)\) in the
  \(\sigma(L^\infty_\loc/\erre,L^1_{\uc,0})\) topology. Then for every
  \(\varphi \in \cK(\erre) \cap \cC^1(\erre)\) one has
  \(\varphi' \in L^1_{\uc,0}\), hence, thanks to the
  integration-by-parts formula,
  \[
    \lim_{n \to \infty} \mu_n(\varphi)%
    = - \lim_{n \to \infty} \ip{G_n}{\varphi'} = - \ip{G}{\varphi'}.
  \]
  The argument of Remark \ref{rmk:vabobv} shows that \(G\) has locally
  bounded variation, hence its right-continuous version is the
  primitive of a measure \(\mu \in \cM(\erre)\) for which
  \(-\ip{G}{\varphi'} = \mu(\varphi)\), therefore \((\mu_n)\)
  converges pointwise to \(\mu\) on \(\cK(\erre) \cap
  \cC^1(\erre)\). Since \(\cK(\erre) \cap \cC^1(\erre)\) is dense in
  \(\cK(\erre)\), this implies that \((\mu_n)\) converges vaguely to
  \(\mu\) by Lemma \ref{lm:3eps}, or by equicontinuity of \((\mu_n)\).
\end{proof}

\subsubsection{Vague convergence of positive measures on \(\erre\)}
The vague convergence of positive measures on \(\erre\) admits more
precise characterizations with respect to those of \S\ref{ssec:vcr}.

Given a measure \(\nu \in \cM_+(\erre)\), we shall denote any
primitive of \(\nu\) of \(G_\nu\). Recall that
\(G_\nu\colon \erre \to \erre\) is a right-continuous increasing
function and, for every \(a,b \in \erre\) with \(a < b\), 
\(\nu(\mathopen]a,b\mathclose]) = G_\nu(b) - G_\nu(a)\).

\begin{prop}
  \label{prop:vincr}
  A sequence \((\mu_n) \subset \cM_+(\erre)\) converges vaguely to
  \(\mu \in \cM_+(\erre)\) if and only if, for every pair of continuity
  points \(x,y \in \erre\) of \(G_\mu\), one has
  \[
    \lim_{n \to \infty} \bigl( G_{\mu_n}(y) - G_{\mu_n}(x) \bigr)
    = G_\mu(y) - G_\mu(x).
  \]
\end{prop}
\begin{proof}
  The necessity statement follows by the equivalence between (a) and
  (c) in Theorem \ref{thm:Ava}, taking \(B=\mathopen]x,y\mathclose]\)
  (where we have assumed, without loss of generality, that
  \(x \leq y\)).

  Conversely, in view of Theorem \ref{thm:vr}, to establish
  sufficiency it is enough to show that \((\mu_n)\) is vaguely
  bounded. If \(f \in \cK(\erre)\), choosing \(x,y\) as continuity
  points of \(G\) such that \(\mathopen]x,y\mathclose]\) contains the
  support of \(f\), one has
  \(\abs{\mu_n(f)} \leq \norm{f} (G_{\mu_n}(y) - G_{\mu_n}(x))\) for
  every \(n \in \bN\), where the right-hand side is convergent as
  \(n \to \infty\), hence bounded (as a sequence), which proves that
  \((\mu_n)\) is vaguely bounded and concludes the proof.
\end{proof}

\begin{rmk}
  One can prove that vague convergence implies convergence of
  increments of primitives at continuity points by more elementary
  means, without invoking Theorem \ref{thm:Ava}. In fact, let
  \(x,y \in \erre\), \(x < y\) be continuity points of \(G_\mu\), and
  \((g_k)\), \((h_k) \subset \cK_+(\erre)\) be sequences of functions
  with values in \([0,1]\) such that \((g_k)\) is monotonically
  increasing to \(\ind{\mathopen]x,y\mathclose[}\) and \((h_k)\) is
  monotonically decreasing to \(\ind{[x,y]}\). Then
  \[
    \mu_n(g_k) \leq \mu_n(\mathopen]x,y\mathclose]) \leq \mu_n(h_k)
    \qquad \forall n,k \in \bN,
  \]
  hence, taking the limit for \(n \to \infty\),
  \[
    \mu(g_k) \leq \liminf_{n \to \infty} \mu_n(\mathopen]x,y\mathclose])
    \leq \limsup_{n \to \infty} \mu_n(\mathopen]x,y\mathclose])
    \leq \mu(h_k) \qquad \forall k \in \bN.
  \]
  Taking the limit for \(k \to \infty\), the dominated convergence
  theorem yields
  \[
    \mu(\mathopen]x,y\mathclose[) \leq \liminf_{n \to \infty}
    \bigl( G_{\mu_n}(y) - G_{\mu_n}(x) \bigr)
    \leq \limsup_{n \to \infty} \bigl( G_{\mu_n}(y) - G_{\mu_n}(x) \bigr)
    \leq \mu([x,y]),
  \]
  where
  \(\mu(\mathopen]x,y\mathclose[) = \mu([x,y]) = G_\mu(y) -
  G_\mu(x)\), so that
  \(\lim_{n \to \infty} \bigl( G_{\mu_n}(y) - G_{\mu_n}(x) \bigr) =
  G_\mu(y) - G_\mu(x)\).
\end{rmk}

\medskip

If a sequence \((\mu_n) \in \cM_+(\erre)\) admits a sequence of
primitives \((G_n)\) subject to a normalization of the type
\(G_n(a) = 0\) for every \(n \in \bN\), with \(a \in \erre\), and
\(\mu \in \cM_+(\erre)\) has a primitive \(G\) normalized by
\(G(a)=0\), it follows immediately by Proposition \ref{prop:vincr}
that, if \(a\) is a point of continuity of \(G\), then \((\mu_n)\)
converges vaguely to \(\mu\) if and only if \((G_n)\) converges to
\(G\) pointwise on the set \(C\) of continuity points of \(G\).
The assumption that \(a\) is a continuity point of \(G\) is sharp. In
fact, let \(G := -\ind{\mathopen]-\infty,1\mathclose[}\), so that
\(1\) is the unique point of discontinuity of \(G\), and, for every
\(n \in \bN\), let \(G_n\) be the continuous function equal to zero on
\(\mathopen]-\infty,1\mathclose]\), equal to one on
\(\mathopen[1+1/n,+\infty\mathclose[\), and with affine graph between
the points \((1,0)\) and \((1+1/n,1)\). Then \((G_n)\) converges
pointwise to the function \(\ind{\mathopen]1,+\infty\mathclose[}\),
that coincides with \(G+1\) on \(\erre \setminus \{1\}\). In
particular \((\Delta G_n)\) converges to \(\Delta G\) pointwise on all
pairs of points in \(C\), hence the sequence of measures \((\mu_n)\)
generated by \((G_n)\) converges vaguely to the measure \(\mu\)
generated by \(G\), but \(0 = G(1) = G_n(1)\) for every \(n \in \bN\)
and \(\lim_{n \to \infty} G_n(x) \neq G(x)\) for every \(x \neq 1\).

The relation between vague convergence of positive measures on
\(\erre\) and the pointwise convergence of primitives is an easy
consequence of Proposition \ref{prop:vincr}.
\begin{coroll}
  Let \((\mu_n) \subset \cM_+(\erre)\), \(\mu \in \cM_+(\erre)\),
  \((G_n)\) a sequence of primitives of \((\mu_n)\), and \(G\) a
  primitive of \(\mu\). The following claims are equivalent:
  \begin{itemize}
  \item[(a)] \((G_n)\) converges to \(G\) at every continuity point of
    \(G\);
  \item[(b)] \((\mu_n)\) converges vaguely to \(\mu\) and there exists
    a continuity point \(x\) of \(G\) such that
    \(\lim_{n \to \infty} G_n(x) = G(x)\);
  \item[(c)] \((\mu_n)\) converges vaguely to \(\mu\) and \((G_n)\)
    converges to \(G\) at every continuity point of \(G\).
  \end{itemize}
\end{coroll}
\begin{proof}
  It is enough to show that (a) implies (c) and that (b) implies (c).
  If (a) is verified, then clearly
  \(\lim_{n \to \infty} \bigl(G_n(y) - G_n(x) \bigr) = G(y) - G(x)\)
  for all pairs \(x,y\) of continuity points of \(G\), hence
  \((\mu_n)\) converges vaguely to \(\mu\) by Proposition
  \ref{prop:vincr}, and (c) is proved.
  If (b) is assumed, then
  \(\lim_{n \to \infty} \bigl(G_n(y) - G_n(x) \bigr) = G(y) - G(x)\)
  for all pairs \(x,y\) of continuity points of \(G\) by Proposition
  \ref{prop:vincr}, hence \(\lim_{n \to \infty} G_n(y) = G(y)\) for
  every continuity point \(y\) of \(G\), i.e.\ (c) is proved.
\end{proof}

\begin{rmk}
  An alternative proof that (a) implies (c), without appealing to the
  characterization of vague convergence of positive measures in terms
  of convergence of increments of their primitives, goes as
  follows. First note that \((\mu_n)\) is vaguely bounded, by an
  argument similar to the one used in the proof of Proposition
  \ref{prop:vincr}: if \(f\) is a continuous function with compact
  support \(K\), there exist \(a,b \in \erre\) points of continuity of
  \(G\) such that \(K \subset \mathopen]a,b\mathclose]\). Since
  \(G_n(a) \to G(a)\) and \(G_n(b) \to G(b)\), there exists
  \(N \in \erre_+^\times\) such that \(\abs{G_n(a)} < N/2\) and
  \(\abs{G_n(b)} < N/2\), hence \(G_n(b) - G_n(a) < N\), for every
  \(n \in \bN\). Therefore
  \[
    \abs{\mu_n(f)} \leq \norm{f} \bigl( G_n(b) - G_n(a) \bigr) < N\norm{f}
    \qquad \forall n \in \bN,
  \]
  thus proving that \((\mu_n)\) is vaguely bounded.
  As a second step, let us show that \((\mu_n)\) converges to \(\mu\)
  pointwise on \(\cK(\erre) \cap \cC^1(\erre)\). If
  \(\varphi \in \cK(\erre) \cap \cC^1(\erre)\), there exist continuity
  points \(a,b\) of \(G\) such that the support of \(\varphi\) is
  contained in \(\mathopen]a,b\mathclose]\). By the same argument as
  before, there exists \(N \in \erre_+^\times\) such that
  \(\abs{G_n(a)} < N\) and \(\abs{G_n(b)} < N\), hence, by
  monotonicity, \(\abs{G_n(x)} < N\) for every \(x \in [a,b]\). The
  integration-by-parts formula and the dominated convergence theorem
  then yield
  \[
    \lim_{n \to \infty} \int \varphi \,dG_n
    = - \lim_{n \to \infty} \int_a^b \varphi' G_n
    = - \int_a^b \varphi' G = \int \varphi\,dG,
  \]
  that is \(\mu_n(\varphi) \to \mu(\varphi)\) for every
  \(\varphi \in \cK(\erre) \cap \cC^1(\erre)\).
  In order to deduce the vague convergence of \(\mu_n\) to \(\mu\), it
  suffices to recall that \(\cK(\erre) \cap \cC^1(\erre)\) is dense in
  \(\cK(\erre)\) and to apply Lemma \ref{lm:3eps}, or to appeal to the
  equicontinuity of \((\mu_n)\).
\end{rmk}

\begin{rmk}
  \label{rmk:e-e}
  Proposition \ref{prop:vincr} does not hold in \(\cM(\erre)\). As a
  counterexample to the necessary condition, consider the sequence
  \((\mu_n) := (\varepsilon_{1/n} - \varepsilon_{-1/n}) \subset
  \cM(\erre)\) converging vaguely to \(\mu=0\). The function \(F_n\)
  defined by
  \[
    F_n(x) = \varepsilon_{1/n}(\mathopen]-\infty,x\mathclose]) -
    \varepsilon_{-1/n}(\mathopen]-\infty,x\mathclose]) = \indp{x \geq
      1/n} - \indp{x \geq -1/n} %
    = -\ind{\mathopen[-1/n,1/n\mathclose[}
  \]
  for every \(x \in \erre\) is a primitive of \(\mu_n\) for every
  \(n \in \bN\). Every primitive \(F\) of \(\mu=0\) is obviously
  continuous on \(\erre\), but taking \(x=0\) and
  \(y \in \erre^\times\) one has \(F_n(y) - F_n(x) = 1\) for every
  \(n \in \bN\) sufficiently large, hence
  \(\lim_{n \to \infty} (F_n(y) - F_n(x)) = 1\) but
  \(F(y) - F(x) =0\).

  Also the sufficient condition in Proposition \ref{prop:vincr} does
  not apply to \(\cM(\erre)\). For every \(n \in \bN\) the function
  \(F^1_n = n\ind{\mathopen[-1/n,+\infty\mathclose[}\) is a primitive
  of the measure \(\mu^1_n := n\varepsilon_{-1/n}\), the function
  \(F^2_n := (n-1) \ind{\mathopen[1/n,+\infty\mathclose[}\) is a
  primitive of the measure \(\mu^2_n := (n-1)\varepsilon_{1/n}\), and
  \(F_n := F^1_n - F^2_n = n\ind{\mathopen[-1/n,1/n\mathclose[} +
  \ind{\mathopen[1/n,+\infty\mathclose[}\) is a primitive of
  \(\mu_n := \mu^1_n + \mu^2_n = n\varepsilon_{-1/n} -
  (n-1)\varepsilon_{1/n}\). The function
  \(F := \ind{\mathopen[0,+\infty\mathclose[}\) is clearly
  right-continuous, has bounded variation, and is continuous on
  \(\erre^\times\). Moreover, \((F_n)\) converges to \(F\) pointwise
  on \(\erre^\times\), hence
  \(\lim_{n \to \infty} (F_n(x)-F_n(y)) = F(x)-F(y)\) for every
  \(x,y \in \erre^\times\). However, \((\mu_n)\) is not vaguely
  bounded, hence it cannot converge vaguely. More directly, note that
  \(\mu_n = \varepsilon_{1/n} + n(\varepsilon_{-1/n} -
  \varepsilon_{1/n})\) for every \(n \in \bN\), where
  \((\varepsilon_{1/n})\) converges vaguely to \(\varepsilon_0\) and
  \((n(\varepsilon_{-1/n} - \varepsilon_{1/n}))\) converges to
  \(-2\varepsilon'_0\) in the sense of distributions, where
  \(\varepsilon'_0\), the distributional derivative of
  \(\varepsilon_0\), is not a measure.
\end{rmk}

\subsubsection{Vague and narrow convergence of finite measures on \(\erre\)}
If \(\nu \in \cM^1(\erre)\), its distribution function is the function
\(F_\nu\colon \erre \to \erre\) defined by
\(F_\nu(x) := \nu(\mathopen]-\infty,x\mathclose])\). The function
\(F_\nu\) belongs to \(L^\infty\) and
\(\norm{F_\nu}_{L^\infty} \leq \norm{\nu}\), as for every
\(x \in \erre\) 
\[
  \abs{F_\nu(x)} = \abs[\big]{\nu(\mathopen]-\infty,x\mathclose])}
  \leq \abs{\nu}(\erre) = \norm{\nu}
\]
(cf.\ \cite[INT, IV, p.~154, prop.~12]{Bbk}). This implies that if
\(G\) is a primitive of \(\nu\), then
\(\norm{G}_{L^\infty/\erre} \leq \norm{\nu}\). Alternatively, for
every \(\varphi \in \cK(\erre) \cap \cC^1(\erre)\), it follows by the
integration-by-parts formula that
\[
  \abs{\ip{G}{\varphi'}} = \abs{\mu(\varphi)} \lesssim \norm{\varphi}
  = \sup_{x \in \erre} \abs[\bigg]{\int \varphi'}
  \leq \norm{\varphi'}_{L^1}.
\]
Since \(\{\varphi':\, \varphi \in \cK(\erre) \cap \cC^1(\erre)\} = \cK_0\) and
\(\cK_0\) is dense in \(L^1_0\), \(G\) is a bounded linear operator on
\(L^1_0\), i.e.\ it belongs to \(L^\infty/\erre = (L^1_0)'\).

\medskip

Proposition \ref{prop:valoco} can be adapted in the expected way to
the setting of finite measures.
\begin{prop}
  \label{prop:naco}
  A sequence \((\mu_n) \subset \cM^1(\erre)\) that is bounded in norm
  converges vaguely if and only if every sequence of primitives
  \((G_n)\) of \((\mu_n)\) converges in the
  \(\sigma(L^\infty/\erre,L^1_0)\) topology. In this case, the vague
  limit \(\mu\) satisfies
  \[
    \norm{\mu} \leq \liminf_{n \to \infty} \norm{\mu_n},
  \]
  in particular it belongs to \(\cM^1(\erre)\). Moreover, every element in
  the equivalence class of the limit of \((G_n)\) is equal almost
  everywhere to a function of bounded variation that is a primitive of
  \(\mu\).
\end{prop}
\begin{proof}
  Sufficiency follows immediately by Corollary \ref{cor:valoco} as on
  \(L^\infty/\erre\) the \(\sigma(L^\infty/\erre,L^1_0)\) topology is
  larger (finer) than the (restriction to \(L^\infty/\erre\) of
  the) \(\sigma(L^\infty_\loc/\erre,L^1_{\uc,0})\) topology.
  As to necessity, denoting by \(\mu\) the vague limit of \((\mu_n)\)
  and by \(G\) a primitive of \(\mu\), the integration-by-parts
  formula yields, for every
  \(\varphi \in \cK(\erre) \cap \cC^1(\erre)\),
  \(\lim_{n \to \infty} \ip{G_n}{\varphi'} = \ip{G}{\varphi'}\). Let
  \(N \in \erre_+^\times\) be such that \(\norm{\mu_n} < N\) for every
  \(n \in \bN\). Since
  \(\norm{G_n}_{L^\infty/\erre} \leq \norm{\mu_n} < N\), one has, for
  every \(g \in L^1_0\) and every \(n \in \bN\),
  \(\abs{\ip{G_n}{g}} \leq N \norm{g}_{L^1}\), hence \((G_n)\) is
  pointwise bounded on \(L^1_0\). The uniform boundedness principle
  then implies that \((G_n)\) converges to \(G\) in the
  \(\sigma(L^\infty/\erre,L^1_0)\) topology. The inequality
  \(\abs{\ip{G}{\varphi'}} \lesssim \norm{\varphi}\) for every
  \(\varphi \in \cK(\erre) \cap \cC^1(\erre)\), with implicit constant
  independent of \(\varphi\), implies that \(G\) has bounded
  variation.
  The lower semicontinuity of the norm in the vague topology implies
  that \(\norm{\mu} \leq \liminf_{n \to \infty} \norm{\mu_n}\).
\end{proof}

\begin{rmk}
  \label{rmk:F10}
  The boundedness assumption on \((\mu_n)\) in Proposition
  \ref{prop:naco} is needed to ensure that the vague limit is a finite
  measure. In fact, \(\cM^1(\erre)\) is not vaguely closed in
  \(\cM(\erre)\): for instance, the sequence
  \((\mu_n) \subset \cM^1(\erre)\) defined by
  \(\mu_n := \sum_{k \in [-n,n]} \varepsilon_k\) for every
  \(n \in \bN\) converges vaguely to the measure
  \(\mu = \sum_{k \in \mathbb{Z}} \varepsilon_k\), that is not finite.
  Conversely, vague convergence of a sequence of measures implies its
  vague boundedness, but not its norm boundedness, even if the vague
  limit is finite. For instance, the sequence \((\mu_n)\) defined by
  \(\mu_n := \sum_{k \in [n,2n]} \varepsilon_k\) for every
  \(n \in \bN\) converges vaguely to zero although
  \(\norm{\mu_n} = n+1\).
\end{rmk}

\begin{lemma}
  \label{lm:naw*}
  If \((\mu_n) \subset \cM^1(\erre)\) converges to \(\mu\) narrowly, then
  \((F_{\mu_n})\) converges to \(F_\mu\) in the
  \(\sigma(L^\infty,L^1)\) topology.
\end{lemma}
\begin{proof} 
  Let us set, for simplicity of notation, \(F := F_\mu\) and
  \(F_n := F_{\mu_n}\) for every \(n \in \bN\). The sequence
  \((\mu_n)\) is relatively compact in the \(\sigma(\cM^1,\cC^b)\)
  topology, hence it is bounded in \(\cM^1(\erre)\), that is there
  exists \(N \in \erre_+^\times\) such that \(\norm{\mu_n} < N\) for
  every \(n \in \bN\). Therefore, for every \(n \in \bN\),
  \(\norm{F_n}_{L^\infty} \leq \norm{\mu_n} < N\), hence \((F_n)\) is
  bounded in \(L^\infty\).
  Let us show that every subsequence of \((F_n)\) contains a further
  subsequence that converges a.e.\ to \(F\): the boundedness of
  \((\mu_n)\) in \(\cM^1(\erre)\) also implies that \((F_n)\) has
  uniformly bounded variation, hence, by Lemma \ref{lm:Helly}(b),
  every subsequence \((F_{n'})\) admits a further subsequence
  \((F_{n''})\) that converges pointwise to a function of bounded
  variation \(G_0\). Therefore, denoting the right-continuous version
  of \(G_0\) by \(G\), \((F_{n''})\) converges to \(G\) on a
  cocountable set, in particular almost everywhere. For any
  \(\varphi \in \cK(\erre) \cap \cC^1(\erre)\), the
  integration-by-parts formula yields
  \[
    \mu_{n''}(\varphi) = \int \varphi\,dF_{n''} = \int \varphi' F_{n''},
  \]
  hence, by the dominated convergence theorem and by narrow
  convergence of \((\mu_n)\), \(\int \varphi\,dF = \int \varphi\,dG\),
  which implies that \(G\) is a primitive of \(\mu\), in particular
  \(F = G \operatorname{mod} \erre\). However, the
  integration-by-parts formula also yields, for every
  \(f \in \cC^b(\erre) \cap \cC^1(\erre)\) and every
  \(y,x \in \erre\), \(y < x\),
  \[
    f(x) F_{n''}(x) - f(y)F_{n''}(y) = \int_y^x f\,dF_{n''}
    + \int_y^x f'F_{n''},
  \]
  thus also, taking the limit for \(y \to -\infty\),
  \[
    \int_{-\infty}^x f\,dF_{n''} = - \int_{-\infty}^x f'F_{n''}
    + f(x)F_{n''}(x).
  \]
  Using again the integration-by-parts formula, the limit of the
  right-hand side as \(n'' \to \infty\) is equal for a.e.\
  \(x \in \erre\) to
  \[
    - \int_{-\infty}^x f'G + f(x)G(x) = \int_{-\infty}^x f\,dG
    = \int_{-\infty}^x f\,dF = - \int_{-\infty}^x f'F + f(x)F(x),
  \]
  which implies, taking \(f=1\), that \(F=G\) a.e., hence everywhere
  because both \(F\) and \(G\) are right continuous.
  It is thus proved that for every \((n') \subseteq (n)\) there exists
  \((n'') \subseteq (n')\) such that \((F_{n''})\) converges to \(F\)
  almost everywhere.  The conclusion thus follows by Lemma
  \ref{lm:triv}(b).
\end{proof}

\begin{rmk}
  There are at least two other ways to prove Lemma \ref{lm:naw*}. The
  first starts noting that, thanks to Proposition \ref{prop:naco}, as
  \((\mu_n)\) converges to \(\mu\) vaguely, \((F_n) := (F_{\mu_n})\)
  converges to \(F := F_\mu\) in the \(\sigma(L^\infty/\erre,L^1_0)\)
  topology. Let \(\rho \in \cK\) with \(\ip{\rho}{1} = 1\). For every
  \(f \in L^1\), setting \(f_0 := f - \ip{f}{1}\rho\), one has
  \(f_0 \in L^1_0\), hence
  \(\lim_{n \to \infty} \ip{F_n}{f_0} = \ip{F}{f_0}\). The function
  \(r\colon x \mapsto \int_x^\infty \rho\) is a primitive of
  \(-\rho\), it is continuously differentiable and bounded, and
  satisfies \(\lim_{x \to -\infty} r(x) = \ip{\rho}{1}\) as well as
  \(\lim_{x \to +\infty} r(x) = 0\). Recalling that
  \(\lim_{x \to -\infty} F(x)=0\), the integration-by-parts formula
  then yields \(\ip{F_n}{\rho} = \ip{F_n}{r'} = \mu_n(r)\) as well as
  \(\lim_{n \to \infty} \ip{F_n}{\rho} = \mu(r) = \ip{F}{\rho}\).
  This implies that \(\lim_{n \to \infty} \ip{F_n}{f} = \ip{F}{f}\),
  i.e.\ that \((F_n)\) converges to \(F\) in the
  \(\sigma(L^\infty,L^1)\) topology.

  A further alternative relies on the identity, for every
  \(f \in L^1\) and every \(n \in \bN\),
  \[
    \ip{F_n}{f} = \int \mu_n(\mathopen]-\infty,x\mathclose]) f(x)\,dx
    = \iint \ind{\mathopen]-\infty,x\mathclose]}(y) \,d\mu_n(y)
    \,f(x)\,dx,
  \]
  where
  \[
    \iint \abs[\big]{f(x) \ind{\mathopen]-\infty,x\mathclose]}(y)}
    \,d\abs{\mu_n}(y)\,dx \leq \norm{\mu_n} \norm{f}_{L^1} < \infty,
  \]
  hence, by Fubini's theorem,
  \[
    \ip{F_n}{f} = \int \biggl(\int_y^\infty f(x)\,dx\biggr) d\mu_n(y).
  \]
  Since the function \(y \mapsto \int_y^\infty f\) is bounded and
  continuous, narrow convergence of \((\mu_n)\) to \(\mu\) and
  Fubini's theorem again yield
  \[
    \lim_{n \to \infty} \ip{F_n}{f} %
    = \int \biggl(\int_y^\infty f(x)\,dx\biggr) d\mu(y) %
    = \int \mu(\mathopen]-\infty,x\mathclose]) f(x)\,dx %
    = \ip{F_n}{f},
  \]
  i.e.\ \((F_n)\) converges to \(F\) in the \(\sigma(L^\infty,L^1)\)
  topology.
\end{rmk}

\begin{rmk}
  If one replaces in Lemma \ref{lm:naw*} the assumption that
  \((\mu_n)\) converges to \(\mu\) narrowly with the weaker assumption
  that \((\mu_n)\) converges to \(\mu\) vaguely, it is no longer true
  that \((F_{\mu_n})\) converges to \(F_\mu\) in the
  \(\sigma(L^\infty,L^1)\) topology. In fact, it does not even imply
  that \((F_{\mu_n})\) is bounded in \(L^\infty\), even if \(\mu\) is
  finite, as the examples in Remark \ref{rmk:F10} show.
  Even assuming that \((\mu_n)\) converges vaguely to \(\mu\) and
  \((F_{\mu_n})\) is bounded in \(L^\infty\) is not enough to imply
  that that \((F_{\mu_n})\) converges to \(F_\mu\) in the
  \(\sigma(L^\infty,L^1)\) topology: if, for every \(n \in \bN\),
  \(\mu_n := \varepsilon_{-n}\), so that
  \(F_{\mu_n} = \ind{\mathopen[-n,+\infty\mathclose[}\), then
  \((\mu_n)\) converges vaguely to zero and \((F_{\mu_n})\) converges
  pointwise to \(F=1\), while \(F_\mu=0\). Note that, in this case,
  \((F_{\mu_n})\) converges to \(F_{\mu}+1\) pointwise, hence also in
  the \(\sigma(L^\infty,L^1)\) topology. It is natural to ask if the
  vague convergence of \((\mu_n)\) to \(\mu\) implies that there
  exists \(a \in \erre\) such that \((F_{\mu_n})\) converges to
  \(F_\mu+a\) in the \(\sigma(L^\infty,L^1)\) topology. This is in
  general not the case: the sequence defined by
  \(\mu_n = (-1)^n \varepsilon_{-n}\) for every \(n \in \bN\)
  converges to zero vaguely, but
  \(F_{\mu_n} = (-1)^n \ind{\mathopen[n,+\infty\mathclose[}\), hence
  \((F_{\mu_n})\) does not converge for any \(x \in \erre\), in
  particular \((F_{\mu_n})\) does not converge in the
  \(\sigma(L^\infty,L^1)\) topology.

  Conversely, if a sequence of measures
  \((\mu_n) \subset \cM^1(\erre)\) is such that \((F_{\mu_n})\) has
  uniformly bounded variation and converges in the
  \(\sigma(L^\infty,L^1)\) topology to a function \(G\), then it
  follows immediately from Proposition \ref{prop:naco} that
  \((\mu_n)\) converges vaguely to the Lebesgue-Stieltjes measure
  \(\mu \in \cM^1(\erre)\) defined by the right-continuous
  modification \( F\) of \(G\). However, one cannot conclude that
  \(F=F_\mu\), but only that \(F = F_\mu \operatorname{mod} \erre\),
  as the example \((\mu_n) := (\varepsilon_{-n})\) discussed above shows.

  Propositions \ref{prop:valoco} and \ref{prop:naco} avoid such
  problems thanks to their formulation in terms of convergence in
  \(L^\infty_\loc/\erre\) and \(L^\infty/\erre\), respectively.
\end{rmk}

\medskip

A collection \(H \subset L^\infty\) is said to satisfy the Prokhorov
condition if \(H\) has uniformly bounded variation and for every
\(\varepsilon \in \erre_+^\times\) there exists
\(a \in \erre_+^\times\) such that the restriction of every function
in \(H\) to the complement of \([-a,a]\) has variation not exceeding
\(\varepsilon\).
It is immediate that a family of measures in \(\cM^1(\erre)\)
satisfies the Prokhorov condition if and only if the set of their
distribution functions satisfies the Prokhorov condition.

\begin{lemma}
  \label{lm:w*na}
  If \((\mu_n) \subseteq \cM^1(\erre)\) is such that \((F_{\mu_n})\)
  converges to \(G\) in the \(\sigma(L^\infty,L^1)\) topology and
  satisfies the Prokhorov condition, then there exists
  \(\mu \in \cM^1(\erre)\) and a right-continuous function with bounded
  variation \(F\), equal to \(G\) almost everywhere, such that
  \(F = F_\mu\) and \((\mu_n)\) converges to \(\mu\) narrowly.
\end{lemma}
\begin{proof}
  By Proposition \ref{prop:naco}, \((\mu_n)\) converges to \(\mu\)
  vaguely. Since \((\mu_n)\) is tight, Proposition \ref{prop:vatina}
  implies that \((\mu_n)\) converges to \(\mu\) narrowly. Finally, by
  Lemma \ref{lm:naw*}, \((F_{\mu_n})\) converges to \(F_\mu\) in the
  \(\sigma(L^\infty,L^1)\) topology, hence \(G=F_\mu\) almost
  everywhere.
\end{proof}

\begin{prop}
  \label{prop:nw*Pro}  
  A sequence \((\mu_n) \subset \cM^1(\erre)\) converges narrowly if
  and only if \((F_{\mu_n})\) converges in the
  \(\sigma(L^\infty,L^1)\) topology and \((\mu_n)\), or equivalently
  \((F_{\mu_n})\), satisfies the Prokhorov condition.
\end{prop}
\begin{proof}
  Sufficiency is the statement of Lemma \ref{lm:w*na}.
  The narrow convergence of \((\mu_n)\) implies the convergence of
  \((F_{\mu_n})\) in the \(\sigma(L^\infty,L^1)\) topology by Lemma
  \ref{lm:naw*}, and also implies that \((\mu_n)\) satisfies the
  Prokhorov condition (see, e.g., \cite{Ddn:comp}).
\end{proof}

As a consequence, one obtains a characterization of narrow convergence
of finite measures on \(\erre\) (see, e.g.,
\cite[Theorem~8.1.8]{Bog:MT}).
\begin{coroll}
  \label{cor:chana}  
  If a sequence \((\mu_n) \subset \cM^1(\erre)\) converges narrowly to
  \(\mu \in \cM^1(\erre)\), then for every \((n') \subseteq (n)\)
  there exists \((n'') \subseteq (n')\) such that \((F_{\mu_{n''}})\)
  converges to \(F_\mu\) almost everywhere.
  Conversely, if a sequence \((\mu_n) \subset \cM^1(\erre)\) satisfies
  the Prokhorov condition and for every \((n') \subseteq (n)\) there
  exists \((n'') \subseteq (n')\) such that \((F_{\mu_{n''}})\)
  converges to \(F_\mu\) almost everywhere, then \((\mu_n)\) converges
  narrowly to \(\mu\).
\end{coroll}
\begin{proof}
  Let us set, for simplicity, \(F := F_\mu\) and \(F_n := F_{\mu_n}\)
  for every \(n \in \bN\).
  If \((\mu_n)\) converges narrowly to \(\mu\), then it is norm
  bounded by the uniform boundedness principle. In particular,
  \((F_n)\) has uniformly bounded variation, hence, as recalled at the
  beginning of this paragraph, it is bounded in
  \(L^\infty\). Moreover, by Lemma \ref{lm:naw*}, \((F_n)\) converges
  to \(F\) in the \(\sigma(L^\infty,L^1)\) topology. Therefore, by
  Lemma \ref{lm:bvw*}, for every \((n') \subseteq (n)\) there exists
  \((n'') \subseteq (n')\) such that \((F_{n''})\) converges to \(F\)
  almost everywhere.

  Let \((\mu_n) \subset \cM^1(\erre)\) satisfy the Prokhorov condition
  and assume that for every \((n') \subseteq (n)\) there exists
  \((n'') \subseteq (n')\) such that \((F_{n''})\) converges to \(F\)
  almost everywhere. By Lemma \ref{lm:bvw*}, \((F_n)\) converges to
  \(F\) in the \(\sigma(L^\infty,L^1)\) topology, which in turn
  implies, thanks to Lemma \ref{lm:w*na}, that \((\mu_n)\) converges
  to \(\mu\) narrowly.
\end{proof}
\begin{rmk}
  Since narrow convergence in \(\cM^1(\erre)\) implies tightness, a
  sequence \((\mu_n) \subset \cM^1(\erre)\) converges narrowly to
  \(\mu \in \cM^1(\erre)\) if and only if \((\mu_n)\) satisfies the
  Prokhorov condition and for every \((n') \subseteq (n)\) there
  exists \((n'') \subseteq (n')\) such that \((F_{\mu_{n''}})\)
  converges to \(F_\mu\) almost everywhere.
\end{rmk}

\subsubsection{Vague and narrow convergence of finite positive measures on \(\erre\)}
Given a sequence of increasing functions
\((f_n\colon \erre \to \erre)\), recall that its limes superior
\(f := \limsup_{n\to\infty} f_n\) is an increasing function, therefore
\(\lim_{x \to -\infty} f(x)\) exists and is equal to the infimum of
\(f\) on \(\erre\).

As before, the distribution function of
\(\nu \in \cM_1^+\) will be denoted by \(F_\nu\). Note that
\(F_\nu \in L^\infty_+\) and
\(\lim_{x \to -\infty} F_\nu(x) = \lim_{x \to -\infty}
\nu(\mathopen]-\infty,x\mathclose]) = 0\).

\begin{prop}
  \label{prop:vall}
  Let \((\mu_n)\) and \(\mu\) be a sequence of measures and a measure
  in \(\cM^1_+(\erre)\), respectively, and \(C \subseteq \erre\) be
  the set of points of continuity of \(F_\mu\). The sequence of
  distribution functions \((F_{\mu_n})\) converges to \(F_\mu\)
  pointwise on \(C\) if and only if \((\mu_n)\) converges vaguely to
  \(\mu\) and
  \[
    \lim_{x \to -\infty} \limsup_{n \to \infty} F_{\mu_n}(x) = \inf_x
    \limsup_{n \to \infty} F_{\mu_n}(x) = 0.
  \]
\end{prop}
\begin{proof}
  Let us set, for simplicity of notation, \(F := F_\mu\) and
  \(F_n := F_{\mu_n}\) for every \(n \in \bN\).
  To establish sufficiency, let us start from the obvious identity
  \begin{equation}
    \label{eq:Fnxy}
    F_n(y) = F_n(y) - F_n(x) + F_n(x)
  \end{equation}
  for every \(x,y \in \erre\), and pick \(y \in C\). Let
  \(\varepsilon \in \erre_+^\times\) arbitrary but fixed. Since
  \(\lim_{x \to -\infty} F(x) = \lim_{x \to -\infty}
  \mu(\mathopen]-\infty,x\mathclose]) = 0\), there exists \(x \in C\)
  such that \(F(x) < \varepsilon\) and
  \(\limsup_{n \to \infty} F_n(x) < \varepsilon\). Taking the limes
  superior on both sides of \eqref{eq:Fnxy} yields, thanks to Proposition
  \ref{prop:vincr},
  \[
    \limsup_{n \to \infty} F_n(y) %
    \leq \lim_{n \to \infty} \bigl( F_n(y) - F_n(x) \bigr) %
    + \limsup_{n \to \infty} F_n(x) %
    < F(y) - F(x) + \varepsilon \leq F(y) + \varepsilon.
  \]
  Analogously, taking the limes inferior on both sides of
  \eqref{eq:Fnxy} yields, recalling that the limes inferior is
  superadditive,
  \[
    \liminf_{n \to \infty} F_n(y) %
    \geq \lim_{n \to \infty} \bigl( F_n(y) - F_n(x) \bigr)
    + \liminf_{n \to \infty} F_n(x) %
    = F(y) - F(x) + \liminf_{n \to \infty} F_n(x).
  \]
  Since \(F_n(x) \geq 0\) for every \(n\), hence
  \(\liminf_{n \to \infty} F_n(x) \geq 0\), and \(F(x)<\varepsilon\),
  one has
  \(\liminf_{n \to \infty} F_n(y) \geq F(y) - F(x) > F(y) -
  \varepsilon\). That is,
  \[
    F(y) - \varepsilon \leq \liminf_{n \to \infty} F_n(y)
    \leq \limsup_{n \to \infty} F_n(y) \leq F(y) + \varepsilon.
  \]
  As \(\varepsilon\) was arbitrary, it follows that the limes inferior
  and the limes superior of \((F_n)\) at \(y\) coincide and are equal
  to \(F(y)\), that is, by arbitrariness of \(y\) in \(C\), \((F_n)\)
  converges to \(F\) pointwise on \(C\).

  To prove necessity, it is evident that
  \(\lim_{n \to \infty} \bigl( F_n(x)-F_n(y) \bigr) = F(x) - F(y)\)
  for every \(x,y \in C\), hence \((\mu_n)\) converges vaguely to
  \(\mu\) by Proposition \ref{prop:vincr}.
  Moreover, if \((x_k) \subset C\) is a sequence converging to
  \(-\infty\), then
  \[
    \lim_{x \to -\infty} \limsup_{n \to \infty} F_n(x) %
    = \lim_{k \to \infty} \lim_{n \to \infty} F_n(x_k) %
    = \lim_{k \to \infty} F(x_k) = 0,
  \]
  and the proof is concluded.
\end{proof}

\begin{rmk}
  Proposition \ref{prop:vall} does not hold in \(\cM^1(\erre)\). As in
  Remark \ref{rmk:e-e}, consider the sequence
  \((\mu_n) := (\varepsilon_{1/n} - \varepsilon_{-1/n}) \subset
  \cM^1(\erre)\) that converges vaguely to zero. For every
  \(n \in \bN\), the distribution of \(\mu_n\) is the function
  \(F_n\colon x \mapsto -\ind{\mathopen[-1/n,1/n\mathclose[}\). It is
  immediate that
  \(\lim_{x \to -\infty} \limsup_{n \to \infty} F_n(x) = 0\), but
  \((F_n)\) does not converge to zero pointwise on \(\erre\).
  Moreover, the second example in Remark \ref{rmk:e-e} exhibits a
  sequence of measures \((\mu_n) \subset \cM^1(\erre)\) such that
  \((F_{\mu_n})\) converges to the distribution function \(F_\mu\) of
  \(\mu \in \cM^1_+(\erre)\) pointwise on the set \(C\) of continuity
  points of \(F_\mu\), but \((\mu_n)\) does not converge vaguely to
  \(\mu\), even though
  \(\lim_{x \to -\infty} \limsup_{n \to \infty} F_n(x) = 0\).
\end{rmk}

\begin{prop}
  \label{prop:nals}
  A sequence \((\mu_n) \subset \cM^1_+(\erre)\) converges narrowly to
  \(\mu \in \cM^1_+\) if and only if \((F_{\mu_n})\) converges to
  \(F_\mu\) in the \(\sigma(L^\infty,L^1)\) topology and
  \(\limsup_{n \to \infty} \mu_n(\erre) \leq \mu(\erre)\).
\end{prop}
\begin{proof}
  The necessity part follows by Lemma \ref{lm:naw*} and
  \(\mu(\erre) = \mu(1) = \lim_{n \to \infty} \mu_n(1) = \lim_{n \to
    \infty} \mu_n(\erre)\).
  To prove sufficiency, note that \((F_{\mu_n})\) is bounded in
  \(L^\infty\), which implies that \((\mu_n)\) is bounded in
  norm. Proposition \ref{prop:naco} then yields the vague convergence
  of \((\mu_n)\) to \(\mu\), as well as 
  \(\mu(\erre) \leq \liminf_n \mu_n(\erre)\), so that
  \(\lim_{n \to \infty} \mu_n(\erre) = \mu(\erre)\). This in turn
  implies that \((\mu_n)\) converges narrowly to \(\mu\) by
  Proposition \ref{prop:gefa}(c).
\end{proof}

In analogy to Corollary \ref{cor:chana}, one also obtains the
following well-known characterization of narrow convergence in
\(\cM^1_+\). The proof is essentially the same, the only difference
being that Proposition \ref{prop:Hmon} can be invoked instead of Lemma
\ref{lm:bvw*}.

\begin{prop}
  If a sequence \((\mu_n) \subset \cM^1_+(\erre)\) converges narrowly
  to \(\mu \in \cM^1_+(\erre)\), then \((F_{\mu_n})\) converges to
  \(F_\mu\) pointwise on the set of continuity points of
  \(F_\mu\).
  Conversely, if a sequence \((\mu_n) \subset \cM^1_+(\erre)\)
  satisfies the Prokhorov condition and \((F_{\mu_n})\) converges to
  \(F_\mu\) almost everywhere, then \((\mu_n)\) converges narrowly to
  \(\mu\).
\end{prop}

\subsubsection{Convergence of densities and of distribution functions}
Some of the approximations of option prices to be discussed in the
next sections assume that the distribution of the underlying (at fixed
times) is absolutely continuous and its density is approximated in
certain ways. Moreover, the relation between the convergence of
densities and the convergence of distribution functions and their
integrals will be interesting for our further considerations. On the
other hand, the relation between convergence of functions in \(L^1\)
and their primitives can be looked at in its own right, independently
of their interpretation as densities and distribution functions of
finite measures.
If \(f \in L^1\), setting
\[
  If\colon x \longmapsto \ip[\big]{f}{\ind{\mathopen]-\infty,x\mathclose]}}
  = \int_{-\infty}^x f,
\]
one has
\[
\norm{If}_{L^\infty} = \sup_{x \in \erre} \abs[\bigg]{\int_{-\infty}^x f} %
    \leq \int \abs{f} = \norm{f}_{L^1},
\]
hence \(I\) is a contractive continuous linear map from \(L^1\) to
\(L^\infty\).

\begin{lemma}
  \label{lm:mfL}
  If \((f_n) \subset L^1\) converges to \(f\) in the
  \(\sigma(L^1,L^\infty)\) topology, then \((If_n)\) converges to
  \(If\) pointwise and in the \(\sigma(L^\infty,L^1)\) topology.
\end{lemma}
\begin{proof}
  Let \(x \in \erre\) and
  \(\varphi := \ind{\mathopen]-\infty,x\mathclose]}\). Then
  \(\lim_{n \to \infty} If_n(x) = \lim_{n \to \infty}
  \ip{f_n}{\varphi} = \ip{f}{\varphi} = If(x)\), i.e.\ \((If_n)\)
  converges to \(If\) pointwise.  The convergence of \((f_n)\) in the
  \(\sigma(L^1,L^\infty)\) topology implies that \((f_n)\) is bounded
  in \(L^1\), hence \((If_n)\) is bounded in \(L^\infty\).  By the
  dominated convergence theorem, \((If_n)\) converges to \(If\) in the
  \(\sigma(L^\infty,L^1)\) topology.
\end{proof}

Lemma \ref{lm:mfL} can be equivalently formulated saying that
\begin{equation}
  \label{eq:Iwc}
  I\colon (L^1,\sigma(L^1,L^\infty))
  \longrightarrow (L^\infty,\sigma(L^\infty,L^1))
\end{equation}
is sequentially continuous. A more general statement can be recovered
by general facts on continuous linear maps on normed spaces. In fact,
the continuity of \(I\colon L^1 \to L^\infty\) immediately implies
that
\[
  I\colon (L^1,\sigma(L^1,L^\infty))
  \longrightarrow (L^\infty,\sigma(L^\infty,(L^\infty)'))
\]
is continuous (see, e.g., \cite[EVT, IV, p.~7, cor.]{Bbk}). Since
\(\sigma(L^\infty,(L^\infty)')\) is larger (finer) than
\(\sigma(L^\infty,L^1)\), it readily follows that \(I\) in
\eqref{eq:Iwc} is continuous, not just sequentially continuous.
Analogously, it is clear that the image of \(I\) is contained in
\(\cC^b(\erre)\), and, more precisely, in
\(\cC^0(\erre) \oplus \erre\), where \(\cC^0(\erre)\) denotes the
space of continuous functions vanishing at infinity.  In fact, if
\(f \in L^1\) and \(F:=If\), then the limit
\[
  F(+\infty) := \lim_{x \to +\infty} F(x) = \int f
\]
exists, hence, setting \(F^0 := F - F(+\infty)\), one has the
decomposition \(F = F^0 + F(+\infty) \in \cC^0(\erre) \oplus
\erre\). The natural norm on \(\cC^0(\erre) \oplus \erre\) is
\(\norm{F}_{\cC^0(\erre) \oplus \erre} := \norm{F^0} +
\abs{F(+\infty)}\), for which one has
\(\norm{F} \leq \norm{F}_{\cC^0(\erre) \oplus \erre} \leq 3\norm{F}\),
i.e.\ the supremum norm and the norm of \(\cC^0(\erre) \oplus \erre\)
are equivalent (incidentally, the constant \(3\) is the best: a
continuous function taking values in \([-1,1]\), equal to one on
\(\mathopen]-\infty,-1\mathclose[\) and equal to minus one on
\(\mathopen]1,+\infty\mathclose[\), has supremum norm equal to one and
\(\cC^0(\erre) \oplus \erre\) norm equal to three). Therefore
\(I\colon L^1 \to \cC^0(\erre) \oplus \erre\) is continuous, hence,
recalling that the dual of \(\cC^0(\erre)\) is \(\cM^1(\erre)\), so is
\[
  I\colon (L^1,\sigma(L^1,L^\infty))
  \longrightarrow (\cC^0(\erre) \oplus \erre,%
  \sigma(\cC^0(\erre) \oplus \erre,\cM^1(\erre) \oplus \erre)).
\]
In particular, if \((f_n) \subset L^1\) converges to \(f\) in the
\(\sigma(L^1,L^\infty)\) topology, then \((\mu(F_n^0))\) converges to
\(\mu(F^0)\) for every \(\mu \in \cM^1\) and
\(\lim_{n \to \infty} F_n(+\infty) = F(+\infty)\). This obviously
implies, using Dirac measures, that \((F_n)\) converges to \(F\)
pointwise. The same holds for convergent filters or nets in \(L^1\),
not just for sequences.

A stronger regularizing property of \(I\) can actually be
established. To this purpose, let us recall the following definition
of equiintegrability (in the particular case of the Lebesgue measure on
\(\erre\)).
\begin{defi}
  A set \(H \subset L^1\) is \emph{equiintegrable} if the following
  conditions are satisfied:
  \begin{itemize}
  \item[(a)] for every \(\varepsilon \in \erre_+^\times\) there exists
    \(\delta \in \erre_+^\times\) such that for every measurable set
    \(A\) with \(\operatorname{Leb}(A)<\delta\) and every \(f \in H\)
    one has \(\ip{\abs{f}}{\ind{A}} < \varepsilon\);
  \item[(b)] for every \(\varepsilon \in \erre_+^\times\) there exists
    a compact set \(K \subset \erre\) such that, for every
    \(f \in H\),
    \(\ip{\abs{f}}{\ind{\erre \setminus K}} < \varepsilon\).
  \end{itemize}
\end{defi}
\noindent%
Note that condition (b) is equivalent to saying that, denoting the
Lebesgue measure on \(\erre\) by \(\operatorname{Leb}\), the
collection
\((f \cdot \operatorname{Leb})_{f \in H} \subset \cM^1(\erre)\) is
tight.

\begin{prop}
  \label{prop:Isb}
  If \((f_n) \subset L^1\) converges to \(f\) in the
  \(\sigma(L^1,L^\infty)\) topology, then
  \[
    \lim_{n \to \infty} \sup_{x \in \erre} \abs[\big]{If_n(x) - If(x)}
    = 0.
  \]
  That is, \(I\colon (L^1,\sigma(L^1,L^\infty)) \to \cC^b\) is
  sequentially continuous. In particular,
  \(I\colon (L^1,\sigma(L^1,L^\infty)) \to L^\infty\) and
  \(I\colon (L^1,\sigma(L^1,L^\infty)) \to \cC^0 \oplus \erre\) are
  sequentially continuous.
\end{prop}
\begin{proof}
  By linearity it is enough to show that if \((f_n)\) converges to
  zero in the \(\sigma(L^1,L^\infty)\) topology then
  \((F_n) := (If_n)\) converges to zero uniformly. Since \((f_n)\) is
  relatively sequentially compact in the \(\sigma(L^1,L^\infty)\)
  topology, the Dunford-Pettis theorem implies that \((f_n)\) is
  equiintegrable. Let \(\varepsilon \in \erre_+^\times\) be arbitrary
  but fixed. There exists \(N \in \erre_+^\times\) such that, setting
  \(K := [-N,N]\), one has
  \(\ip{\abs{f_n}}{\ind{\erre \setminus K}} < \varepsilon/2\) for every
  \(n \in \bN\).
  There also exists \(\delta \in \erre_+^\times\) such that
  \(\ip{\abs{f_n}}{\ind{A}} < \varepsilon\) for every \(n \in \bN\)
  and every measurable \(A \subset \erre\) with
  \(\operatorname{Leb}(A)<\delta\). Let \((U_i)\) be a finite cover
  of \(K\) composed of open intervals of length not exceeding
  \(\delta/2\), and let \((x_i)\) be a (finite) collection of points
  containing \(-N\) such that \(x_i \in U_i\) for every \(i\). Setting
  \(g_i := \ind{\mathopen]-\infty,x_i\mathclose]}\) for every \(i\) and
  \(g:=1\), by definition of convergence in the
  \(\sigma(L^1,L^\infty)\) topology there exists \(n_0 \in \bN\) such
  that, for every \(n > n_0\),
  \(\abs{F_n(x_i)} = \abs{\ip{f_n}{g_i}} < \varepsilon/2\) and
  \(\abs{\ip{f_n}{g}} = \abs{\ip{f_n}{1}} < \varepsilon/2\).
  Let \(x \in \erre\). If \(x < -N\) then
  \(A:=\mathopen]-\infty,x] \in \erre \setminus K\), hence
  \(\abs{F_n(x)} = \abs{\ip{f_n}{\ind{A}}} \leq
  \ip{\abs{f_n}}{\ind{A}} < \varepsilon/2\). Analogously, if \(x>N\)
  then \(A := \mathopen]x,+\infty\mathclose[ \in \erre \setminus K\) and
  \(\erre = \mathopen]-\infty,x\mathclose] \sqcup A\), hence
  \[
    \abs{F_n(x)} = \abs[\big]{\ip{f_n}{1} - \ip{f_n}{\ind{A}}} %
    \leq \abs{\ip{f_n}{1}} + \ip{\abs{f_n}}{\ind{A}} %
    < \varepsilon.
  \]
  Finally, if \(x \in K\), there exists \(x_i \leq x\) such that
  \(x-x_i < \delta\), hence
  \[
    \abs{F_n(x)} = \abs[\big]{F_n(x_i) + \ip{f_n}{\ind{[x_i,x]}}} %
    \leq \abs{F_n(x_i)} + \ip{\abs{f_n}}{\ind{[x_i,x]}} %
    < \varepsilon.
  \]
  That is, for every \(\varepsilon \in \erre_+^\times\) there exists
  \(n_0 \in \bN\) such that, for every \(n > n_0\) and every
  \(x \in \erre\), \(\abs{F_n(x)} < \varepsilon\), i.e.\
  \(\lim_{n \to \infty} \norm{F_n} = 0\).
\end{proof}

The converse implication to Lemma \ref{lm:mfL} is not true, as the
examples in Remark \ref{rmk:woDP} below show. The sharpness of the
extra assumptions in the following result is also proved in Remark
\ref{rmk:woDP} below.
\begin{lemma}
  \label{lm:DP}
  If \((If_n)\) converges to \(F\) in the \(\sigma(L^\infty,L^1)\)
  topology and \((f_n)\) is equiintegrable and bounded in \(L^1\),
  then there exists \(f \in L^1\) such that \(F = If\) a.e.\ and
  \((f_n)\) converges to \(f\) in the \(\sigma(L^1,L^\infty)\)
  topology. Moreover, \((If_n)\) converges to \(If\) in \(\cC^b\).
\end{lemma}
\begin{proof}
  Let \((n') \subseteq (n)\). Since \((f_{n'})\) is equiintegrable and
  bounded in \(L^1\), the Dunford-Pettis theorem yields its relative
  sequential compactness in the \(\sigma(L^1,L^\infty)\)
  topology. That is, there exists \(f \in L^1\) and
  \((n'') \subseteq (n')\) such that \((f_{n''})\) converges to \(f\)
  in the \(\sigma(L^1,L^\infty)\) topology. By Lemma \ref{lm:mfL},
  \((F_{n''})\) converges to \(If\) pointwise and in the
  \(\sigma(L^\infty,L^1)\) topology, therefore \(F = If\) almost
  everywhere. Since \(I\colon L^1 \to L^\infty\) is injective,
  \(f \in L^1\) is uniquely identified by the identity \(F=If\), hence
  it does not depend on \((n')\). As \((n')\) was arbitrary, it
  follows that \((f_n)\) converges to \(f\) in the
  \(\sigma(L^1,L^\infty)\) topology, hence also, by Proposition
  \ref{prop:Isb}, \((If_n)\) converges to \(If\) in \(\cC^b\).
\end{proof}

The connection between weak convergence in \(L^1\) and convergence of
primitives discussed so far is summarized in the next claim (in a
slightly simplified form).
\begin{prop}
  Let \((f_n) \subseteq L^1\) and \(f \in L^1\). The following claims
  are equivalent:
  \begin{itemize}
  \item[(a)] \((f_n)\) converges to \(f\) in the
    \(\sigma(L^1,L^\infty)\) topology;
  \item[(b)] \((If_n)\) converges to \(If\) in the
    \(\sigma(L^\infty,L^1)\) topology and \((f_n)\) is equiintegrable
    and bounded in \(L^1\);
  \item[(c)] \(If_n \to If\) in \(\cC^b\) and \((f_n)\) is equiintegrable
    and bounded in \(L^1\).
  \item[(d)] \(If_n \to If\) in \(\cC^0 \oplus \erre\) and \((f_n)\)
    is equiintegrable and bounded in \(L^1\).
  \end{itemize}
\end{prop}

\begin{rmk}
  \label{rmk:woDP}
  The extra condition of equiintegrability imposed in Lemma
  \ref{lm:DP} to obtain the converse implication of Lemma \ref{lm:mfL}
  is sharp. In fact, consider the sequence \((f_n) \subset L^1\)
  defined by \(f_n = \ind{[n,n+1]}\) for every \(n \in \bN\), and note
  that \((f_n)\) is bounded in \(L^1\) and satisfies condition (a),
  but not (b), in the definition of equiintegrability. Moreover,
  setting \(F_n(x) := \ip{f_n}{\ind{\mathopen]-\infty,x\mathclose]}}\)
  for every \(x \in \erre\) and every \(n \in \bN\), it is immediate
  that \((F_n)\) is contained in the unit ball of \(L^\infty\) and
  converges to zero pointwise, hence also in the
  \(\sigma(L^\infty,L^1)\) topology by the dominated convergence
  theorem. However, \((f_n)\) does \emph{not} converge to zero in the
  \(\sigma(L^1,L^\infty)\) topology, as \(\ip{f_n}{1} = 1\) for every
  \(n \in \bN\).

  Furthermore, consider the sequence \((f_n) \subset L^1\) defined by
  \(f_n = n \ind{[0,1/n]}\) for every \(n \in \bN\), and note that
  \((f_n)\) is bounded in \(L^1\) and satisfies condition (b), but not
  (a), in the definition of equiintegrability. One has
  \(F_n(x) := \ip{f_n}{\ind{\mathopen]-\infty,x\mathclose]}} = (nx
  \wedge 1)^+\) for every \(x \in \erre\) and every \(n \in \bN\),
  hence \((F_n)\) converges pointwise to \(\ind{\erre_+^\times}\),
  which implies that \((F_n)\) converges to \(F := \ind{\erre_+}\) in
  the \(\sigma(L^\infty,L^1)\) topology (note that we have defined
  \(F\) as the right-continuous modification of the pointwise limit of
  \((F_n)\) so that \(F\) is a distribution function). On the other
  hand, \((f_n)\) cannot have a limit in the \(\sigma(L^1,L^\infty)\)
  topology. In fact, for every \(\varphi \in \cK(\erre)\),
  \[
    \lim_{n \to \infty} \abs[\big]{\ip{f_n}{\varphi} - \varphi(0)} %
    \leq \lim_{n \to \infty} n \int_0^{1/n} \abs{\varphi(x) - \varphi(0)}\,dx
    = 0,
  \]
  therefore
  \(\lim_{n \to \infty} \ip{f_n}{\varphi} = \varphi(0) =
  \ip{\varepsilon_0}{\varphi}\). As is well known, Dirac measures are
  not absolutely continuous, hence there exists no \(f \in L^1\) such
  that \(\lim_{n \to \infty} \ip{f_n}{\cdot} = \ip{f}{\cdot}\) on
  \(\cK\), thus also on \(L^\infty\). Note, however, that \((f_n)\)
  does converge to \(F'=\varepsilon_0\) in the sense of distributions.
\end{rmk}


\section{Approximations of European option prices}
\label{sec:aop}
Let \((\Omega,\cF,(\cF_t),\bP)\) be a filtered probability space on
which a martingale
\(S\colon \Omega \times \erre_+ \to \erre_+^\times\) is defined that
models the discounted price process of a risky asset.
Let \(t \in \erre_+^\times\) and \(X_t := \log S_t/S_0\) be the
logarithmic return at time \(t\).
Let \(g\colon \erre_+^\times \to \erre\) be a measurable function such
that \(g(S_t) \in L^1(\bP)\) (which holds if, e.g., there exists
\(N \in \erre_+\) such that \(g(x) \leq N(1 + \abs{x})\) for every
\(x \in \erre_+^\times\)). The law \(\nu := \bP \circ S_t^\leftarrow\)
is a measure on \(\erre_+^\times\) and one has
\(\varpi := \P g(S_t) = \nu(g)\). Neglecting interest rates and treating
\(\bP\) as a pricing measure, \(\varpi\) can be interpreted as the price
at time zero of a European option with payoff function \(g\) expiring
at time \(t\) written on the asset with price process \(S\).

We are interested in the convergence of sequences of approximating
prices \((\varpi_n)\) defined by \(\varpi_n := \nu_n(g)\), where
\((\nu_n)\) is a sequence of measures converging to \(\nu\) in a
suitable sense. If \(g\) is bounded, the simplest situation in which
\(\nu\) and \((\nu_n)\) are absolutely continuous with densities \(h\)
and \((h_n)\), respectively, and \(h_n \to h\) in \(L^1\), clearly
implies, by the dominated convergence theorem, that
\(\varpi_n \to \varpi\). This remains true if \(h_n \to h\) weakly in
\(L^1\), by definition.
If \(g\) is bounded and continuous, then the convergence of
\((\varpi_n)\) to \(\varpi\) is guaranteed by the narrow convergence of
\((\nu_n)\) to \(\nu\), by definition, without any absolute continuity
assumption on \((\nu_n)\) or \(\nu\).

In view of the applications discussed in the next sections, we shall
also consider the following closely related situation: let the measure
\(\mu := \bP \circ X_t^\leftarrow\) on \(\erre\) be the law of the
logarithmic return, \((g_k\colon \erre \to \erre_+)_{k \in \erre_+}\)
the collection of functions defined by
\(g_k\colon x \mapsto (k-e^x)^+\), and define the function
\(\pi\colon \erre_+ \to \erre_+\) by
\(\pi(k) := \P g_k(X_t) = \mu(g_k)\). Similarly as before, \(\pi(k)\)
can be interpreted as the price at time zero of a European put option
with strike price \(S_0 k\) expiring at time \(t\) written on the
asset with price process \(S\). We shall assume, for simplicity, the
normalization \(S_0=1\). Note that \(g_k(x) \in [0,k\mathclose[\) for
every \(k \in \erre_+\) and every \(x \in \erre\).
Recall that, denoting the distribution function of \(\mu\) by
\(F_\mu\), the connection between \(\mu\) and \(\pi\) is
\([D^+\pi](e^x) = F_\mu(x)\) for every \(x \in \erre\), where \(D^+\)
stands for the right derivative (this is essentially the
Breeden-Litzenberger formula \cite{BreeLitz}, cf.\
\cite{cm:repr}). This is equivalent to saying that, denoting the
distribution function of \(\nu\) by \(F_\nu\), \(D^+\pi = F_\nu\).

Let \((\mu_n)\) be a sequence of finite measures on \(\erre\) and
\((\pi_n\colon \erre_+ \to \erre_+)\) be the sequence of functions
defined by \(\pi_n\colon k \mapsto \mu_n(g_k)\).

\subsection{Convergence of measures and approximations of prices}
\begin{prop}
  \label{prop:pico}
  The following statements are equivalent:
  \begin{itemize}
  \item[(a)] \((\pi_n)\) converges pointwise to \(\pi\) and
    \((\mu_n)\) satisfies the Prokhorov condition;
  \item[(b)] \((\pi_n)\) converges pointwise to \(\pi\) and
    \((\nu_n)\) satisfies the Prokhorov condition;
  \item[(c)] \((\mu_n)\) converges narrowly to \(\mu\).
  \end{itemize}
\end{prop}

For the proof of Proposition \ref{prop:pico} we shall use a couple
of facts collected in the next two lemmas.
Let us recall that if \(X\) and \(Y\) are locally compact spaces,
\(\eta \in \cM(X)\), and \(f\colon X \to Y\) is measurable, the
pushforward of \(\eta\) by \(f\) is \(f_\ast\eta \in \cM(Y)\) defined
by \(f_\ast\eta\colon A \mapsto \eta(f^\leftarrow(A))\) for every Borel
measurable subset \(A\) of \(Y\). The pullback of a measurable
function \(\varphi\) on \(Y\) by \(f\) is the measurable function on
\(X\) defined by \(f^\ast\varphi := \varphi \circ f\). Moreover, one
has \(f_\ast\eta(\varphi) = \eta(f^\ast\varphi)\) whenever both
integrals exist.
\begin{lemma}
  \label{lm:niso}  
  Let \(f\colon X \to Y\) be a homeomorphism of locally compact
  spaces. If \(\eta \in \cM^1(X)\), then \(f_\ast \eta \in \cM^1(Y)\)
  and \(\norm{f_\ast\eta} = \norm{\eta}\).
\end{lemma}
\begin{proof}
  Let us denote, for simplicity of notation, the set of continuous
  functions with compact support and norm bounded by one by
  \(\cK_1\). One has
  \[
    \norm{f_\ast\eta} %
    = \sup_{\varphi \in \cK_1(Y)} \abs[\big]{f_\ast\eta(\varphi)} %
    = \sup_{\varphi \in \cK_1(Y)} \abs[\big]{\eta(f^\ast\varphi)} %
    = \sup_{\varphi \in f^\ast\cK_1(Y)} \abs[\big]{\eta(\varphi)},
  \]
  hence it suffices to show that \(f^\ast \cK_1(Y) = \cK_1(X)\). If
  \(\varphi \in \cK_1(Y)\), then \(f^\ast\varphi = \varphi \circ f\)
  clearly has norm bounded by one and
  \(\operatorname{Supp} f^\ast\varphi =
  f^\leftarrow(\operatorname{Supp} \varphi)\) is compact, as
  \(f^\leftarrow \in \cC(Y;X)\), hence \(f^\ast\varphi \in \cK_1(X)\),
  which shows that \(f^\ast \cK_1(Y) \subseteq \cK_1(X)\). The same
  reasoning shows that
  \((f^\leftarrow)^\ast \cK_1(X) \subseteq \cK_1(Y)\), hence also
  \[
    f^\ast \cK_1(Y) \supseteq f^\ast (f^\leftarrow)^\ast \cK_1(X)
    = \cK_1(X),
  \]
  with in turn implies \(f^\ast \cK_1(Y) = \cK_1(X)\), thus finishing
  the proof.
\end{proof}

\begin{lemma}
  \label{lm:Piso}
  Let \(f\colon X \to Y\) be a homeomorphism of locally compact
  spaces. If \(M \subseteq \cM^1(X)\) is tight, then
  \(f_\ast M \subseteq \cM^1(Y)\) is tight. Therefore, if \(M\)
  satisfies the Prokhorov condition, then so does \(f_\ast M\).
\end{lemma}
\begin{proof}
  Let \(\varepsilon \in \erre_+^\times\) be arbitrary but fixed. By
  hypothesis there exists a compact set \(K \subseteq X\) such that
  \(\abs{\mu}(X \setminus K) < \varepsilon\) for every \(\mu \in
  M\). The set \(C := f(K)\) is compact in \(Y\), as it is the
  continuous image of a compact set. Since \(Y \setminus C\) is open,
  hence its indicator function is lower semicontinuous, one has, for
  every \(\nu = f_\ast\mu\) with \(\mu \in M\),
  \[
    \abs{\nu}(Y \setminus C) = \abs{f_\ast \mu}(Y \setminus C) %
    = \sup_{\varphi \in \cK_1(Y \setminus C)}
      \abs[\big]{f_\ast\mu(\varphi)} %
    = \sup_{\varphi \in \cK_1(Y \setminus C)}
      \abs[\big]{\mu(\varphi \circ f)}
  \]
  (cf.\ \cite[INT, III, p.~55, (12) and IV, p.~107, def.~1]{Bbk}).  If
  \(\varphi \in \cK_1(Y \setminus C)\), then
  \(\varphi \circ f \in \cK_1(f^\leftarrow(Y \setminus C)) = \cK_1(X
  \setminus K)\), hence
  \[
    \abs{\nu}(Y \setminus C) %
    \leq \sup_{\psi \in \cK_1(X \setminus K)} \abs[\big]{\mu(\psi)} %
    = \abs{\mu}(X \setminus K) < \varepsilon,
  \]
  which shows that \(f_\ast M\) is tight. The statement about the
  preservation of Prokhorov's condition is an immediate consequence of
  Lemma \ref{lm:niso}.
\end{proof}

\begin{proof}[Proof of Proposition \ref{prop:pico}]
  Recalling that a narrowly convergent sequence of measures on
  \(\erre\) necessarily satisfies the Prokhorov condition, it is clear
  that (c) implies (a).
  Thanks to Lemma \ref{lm:Piso}, it follows from the identity
  \(\nu_n = \exp_\ast \mu_n\) for every \(n \in \bN\) that (a) implies
  (b).
  Let us show that (b) implies (c): if \((\pi_n)\) converges pointwise
  to \(\pi\), then, for every \(a,b \in \erre_+^\times\),
  \[
    \lim_{n \to \infty} \int_a^b F_{\nu_n} = \int_a^b F_\nu,
  \]
  hence, by Lemma \ref{lm:Fnw*}, \((F_{\nu_n})\) converges to
  \(F_\nu\) in the
  \(\sigma(L^\infty(\erre_+^\times),L^1(\erre_+^\times))\)
  topology. As \((\nu_n)\) satisfies the Prokhorov condition by
  assumption, Proposition \ref{prop:nw*Pro} implies that \((\nu_n)\)
  converges narrowly to \(\nu\). The identities
  \(\mu = \log_\ast \nu\) and \(\mu_n = \log_\ast \nu_n\) for every
  \(n \in \bN\) imply that, for every
  \(\varphi \in \cC^b(\erre)\),
  \[
    \mu_n(\varphi) = [\log_\ast\nu_n](\varphi) = \nu_n(\varphi \circ \log)
  \]
  and
  \[
    \lim_{n \to \infty} \nu_n(\varphi \circ \log) %
    = \nu(\varphi \circ \log) = [\log_\ast \nu](\varphi) = \mu(\varphi),
  \]
  that is \((\mu_n)\) converges to \(\mu\) narrowly.
\end{proof}

\begin{coroll}
  \label{cor:pico}
  Assume that
  \(\lim_{n \to \infty} \norm{\mu_n} = \lim_{n \to \infty}
  \abs{\mu_n}(\erre) = \mu(\erre)\). The sequence \((\pi_n)\)
  converges pointwise to \(\pi\) if and only if \((\mu_n)\) converges
  narrowly to \(\mu\).
\end{coroll}
\begin{proof}
  Only necessity needs a proof. If \((\pi_n)\) converges pointwise to
  \(\pi\), then, as in the proof of Proposition \ref{prop:pico},
  \((F_{\nu_n})\) converges to \(F_\nu\) in the
  \(\sigma(L^\infty(\erre_+^\times),L^1(\erre_+^\times))\) topology.
  Since \(\nu_n = \exp_\ast \mu_n\), Lemma \ref{lm:niso} yields
  \(\norm{\nu_n} = \abs{\nu_n}(\erre_+^\times) = \abs{\mu_n}(\erre) =
  \norm{\mu_n}\) for every \(n \in \bN\), and analogously for \(\nu\)
  and \(\mu\), hence
  \(\lim_{n \to \infty} \norm{\nu_n} = \norm{\nu}\), which implies, by
  Proposition \ref{prop:nals}, that \((\nu_n)\) converges narrowly to
  \(\nu\). This implies, as in the proof of Proposition
  \ref{prop:pico}, that \((\mu_n)\) converges to \(\mu\) narrowly.
\end{proof}

\begin{rmk}
  In the statement of Corollary \ref{cor:pico}, the assumption that
  \(\lim_{n \to \infty} \norm{\mu_n} = \norm{\mu} = \mu(\erre)\) can
  be replaced by
  \(\limsup_{n \to \infty} \norm{\mu_n} = \limsup_{n \to \infty}
  \abs{\mu_n}(\erre^n) \leq \norm{\mu} = \mu(\erre)\), because the
  norm is lower semicontinuous with respect to the vague topology.
  Moreover, if \((\mu_n) \subset \cM^1_+(\erre)\), the statement of
  the proposition could be split into two more precise
  statements. Namely, it is clear that if \((\mu_n)\) converges
  narrowly to \(\mu\), then \((\pi_n)\) converges pointwise to \(\pi\)
  and \(\lim_{n \to \infty} \mu_n(\erre) = \mu(\erre)\). On the other
  hand, the sole assumption that \((\pi_n)\) converges pointwise to
  \(\pi\) only implies that \((\nu_n)\) converges vaguely to
  \(\nu\). Therefore, if \((\mu_n) \subset \cM^1_+(\erre)\),
  \((\mu_n)\) converges narrowly to \(\mu\) if and only if \((\pi_n)\)
  converges pointwise to \(\pi\) and
  \(\lim_{n \to \infty} \mu_n(\erre) = \mu(\erre)\).
\end{rmk}

\begin{lemma}
  \label{lm:pinuli}
  If \((\mu_n)\) is norm bounded, then \((\pi_n)\) is uniformly
  Lipschitz continuous. In particular, \((\pi_n)\) is uniformly
  equicontinuous.
\end{lemma}
\begin{proof}
  Let \(N := \sup_{n \in \bN} \norm{\mu_n}\).  For every
  \(h,k \in \erre_+\) and \(x \in \erre_+\), it is easy to see that
  \(\abs{g_h(x) - g_k(x)} \leq \abs{h-k}\). Therefore, for every
  \(n \in \bN\),
  \[
    \abs[\big]{\pi_n(h) - \pi_n(k)}
    = \abs[\big]{\mu_n(g_h) - \mu_n(g_k)}
    \leq \abs{\mu_n}(\abs{g_h - g_k})
    \leq \abs{h-k} \, \norm{\mu_n}
    \leq N \abs{h-k},
  \]
  that is \((\pi_n)\) is uniformly Lipschitz continuous.
\end{proof}

\begin{rmk}
  If \((\abs{\mu_n})\) is bounded on every ray
  \(\mathopen]-\infty,R\mathclose]\), \(R \in \erre_+\), then
  \((\pi_n)\) is locally uniformly Lipschitz continuous, in particular
  it is equicontinuous. In fact, let \(I \subseteq \erre_+\) be a
  compact set and \(h,k \in I\). Since the support of \(g_h\) and
  \(g_k\) is contained in
  \(S := \mathopen]-\infty, \log \sup I\mathclose]\), setting
  \(N := \sup_{n \in \bN} \abs{\mu_n}(S)\), one has
  \[
    \abs[\big]{\pi_n(h) - \pi_n(k)}
    = \abs[\big]{\mu_n(g_h) - \mu_n(g_k)}
    \leq \abs{\mu_n}(\abs{g_h - g_k})
    \leq \abs{h-k} \, \abs{\mu_n}(S)
    \leq N \abs{h-k},
  \]
  that is, \((\pi_n)\) is uniformly Lipschitz continuous on \(I\).
\end{rmk}

\begin{prop}
  \label{prop:pinuco}
  If \((\mu_n) \subset \cM^1(\erre)\) converges narrowly to \(\mu\),
  then \((\pi_n)\) converges to \(\pi\) uniformly on compact sets.
\end{prop}
\begin{proof}
  Let \(K \subset \erre_+\) be a compact set. By Lemma \ref{lm:pinuli},
  \((\pi_n)\) is equicontinuous, and, for every \(k \in K\),
  \[
    \sup_{n \in \bN} \abs{\pi_n}(k)
    \leq (\sup K) \sup_n \norm{\mu_n} < \infty,
  \]
  hence \((\pi_n)\) is pointwise relatively compact. The
  Ascoli-Arzel\`a criterion then implies that the restriction to \(K\)
  of \((\pi_n)\) is relatively compact in \(\cC(K)\). In particular,
  for every \(n' \subseteq n\) there exists \(n'' \subseteq n'\) such
  that \((\pi_{n''})\) converges uniformly to \(p \in
  \cC(K)\). However, since \((\pi_{n''})\) converges pointwise to
  \(\pi\), it follows that \(p = \pi\) on \(K\). As \(K\) is
  arbitrary, this proves that \((\pi_n)\) converges to \(\pi\)
  uniformly on compact sets.
\end{proof}

If \((\mu_n)\) converges to \(\mu\) in a stronger sense, more
quantitative estimates on the convergence of \((\pi_n)\) to \(\pi\)
can be obtained.
Let \(\eta \in \cM^1(\erre)\) and \(p\colon \erre_+ \to \erre\) be
defined by \(p(k) := \eta(g_k)\). For every \(k_1,k_2 \in \erre_+\),
\(\abs{g_{k_1}(x) - g_{k_2}(x)} \leq \abs{k_1-k_2}\) for every
\(x \in \erre\), therefore
\begin{equation}
  \label{eq:plip}
  \abs{p(k_1) - p(k_2)} = \abs{\eta(g_{k_1}-g_{k_2})}
  \leq \abs{\eta}\bigl( \abs{g_{k_1}-g_{k_2}} \bigr)
  \leq \abs{k_1-k_2} \, \norm{\eta},
\end{equation}
hence \(p\) is Lipschitz continuous with Lipschitz constant bounded by
\(\norm{\eta}\).
Let \(\lip_0(\erre_+)\) denote the vector space of Lipschitz
continuous functions \(\phi\colon \erre_+ \to \erre\) such that
\(\phi(0)=0\). Endowed with the norm
\[
  \norm{\phi}_{\lip_0} := \sup_{\substack{x,y \in \erre_+ \\ x \neq y}}
  \frac{\abs{\phi(x)-\phi(y)}}{\abs{x-y}},
\]
\(\lip_0(\erre_+)\) is a Banach space, and the linear map
\begin{align*}
  G\colon
  \cM^1(\erre) &\longrightarrow \lip_0(\erre_+)\\
  \eta &\longmapsto \bigl[ k \mapsto \eta(g_k) \bigr]
\end{align*}
is clearly well defined and continuous with operator norm bounded by
one, thanks to \eqref{eq:plip}.

Given a function \(\phi\colon \erre_+ \to \erre\), let its maximal
function \(\phi^\ast\colon \erre_+ \to [0,+\infty]\) be defined by
\(\phi^\ast(x) := \sup_{y \in [0,x]} \abs{\phi(y)}\).
\begin{lemma}
  \label{lm:mflip}
  If \(\phi\colon \erre_+ \to \erre\) is a Lipschitz continuous
  function, then its maximal function \(\phi^\ast\) is Lipschitz
  continuous with the same Lipschitz constant.
\end{lemma}
\begin{proof}
  Let \(x_1\), \(x_2 \in \erre_+\) with \(x_1 < x_2\). Clearly
  \(\phi^\ast(x_2) \geq \phi^\ast(x_1)\). The function \(\abs{\phi}\)
  is continuous, hence it attains its supremum on every compact
  set. If the maximum of \(\abs{\phi}\) on \([0,x_2]\) is attained at
  a point in \([0,x_1]\), then
  \(\phi^\ast(x_2) - \phi^\ast(x_1) = 0\), in particular
  \(\phi^\ast(x_2) - \phi^\ast(x_1) \leq x_2-x_1\). Therefore it is
  enough to consider the case where \(\abs{\phi}\) attains its maximum
  at a point \(h \in [x_1,x_2]\). Since
  \(\phi^\ast(x_1) \geq \abs{\phi(x_1)}\),
  \[
    \phi^\ast(x_2) - \phi^\ast(x_1) \leq \abs{\phi(h)} - \abs{\phi(x_1)}
    \leq \abs{\phi(h) - \phi(x_1)} \lesssim h-x_1 \leq x_2-x_1,
  \]
  where the implicit constant is the Lipschitz constant of \(\phi\).
\end{proof}

In view of \eqref{eq:plip}, the maximal function \(p^\ast\) is thus
Lipschitz continuous with Lipschitz constant bounded by
\(\norm{\eta}\), and the map
\begin{align*}
  G^\ast\colon
  \cM^1(\erre) &\longrightarrow \lip_0(\erre_+)\\
  \eta &\longmapsto \bigl[ k \mapsto \sup_{h \in [0,k]} \abs{\eta(g_k)} \bigr]
\end{align*}
is well defined. In contrast to \(G\), the map \(G^\ast\) is not
linear, but just positive homogeneous and subadditive. Moreover, it is
bounded and continuous at zero: for every \(\eta \in \cM^1(\erre)\)
and every \(k_1\), \(k_2 \in \erre_+\), \eqref{eq:plip} and Lemma
\ref{lm:mflip} imply
\(\abs{p^\ast(k_1) - p^\ast(k_2)} \leq \abs{k_1 - k_2} \,
\norm{\eta}\), hence \(\norm{G^\ast \eta}_{\lip_0} \leq \norm{\eta}\),
in particular, if \((\eta_n)\) converges to zero in norm, then
\(\lim_{n \to \infty} \norm{G^\ast \eta_n}_{\lip_0} \leq \lim_{n \to
  \infty} \norm{\eta_n} = 0\).

\medskip

These simple considerations provide the formulation in quantitative
terms of the uniform convergence on compact sets of approximations to
option prices alluded to before. Note that in the next statements
\(\mu\) needs just be a finite measure.
\begin{prop}
  If \((\mu_n) \subset \cM^1(\erre)\) converges to \(\mu\) in norm,
  then \((\pi_n-\pi)^*\) converges to zero in \(\lip_0(\erre_+)\). In
  particular,
  \[
    \sup_{h \in [0,k]} \abs{\pi_n(h) - \pi(h)} \leq k \norm{\mu_n-\mu}.
  \]
\end{prop}
\begin{proof}
  For every \(k \in \erre_+^\times\) and \(n \in \bN\),
  \[
    \frac{(\pi_n - \pi)^\ast(k)}{k} %
    \leq \norm[\big]{G^\ast(\mu_n - \mu)}_{\lip_0(\erre_+)}
    \leq \norm{\mu_n - \mu}.
    \qedhere
  \]
\end{proof}

Recalling that if \(g \in L^1\) and \(m = g \cdot \operatorname{Leb}\)
then \(m \in \cM^1(\erre)\) and \(\norm{m} = \norm{g}_{L^1}\)
(cf.\ \cite[INT, V, p.~44, prop.~2]{Bbk}), the following claim is
evident.
\begin{coroll}
  Assume that, for every \(n \in \bN\), \(\mu_n \in \cM^1(\erre)\) is
  absolutely continuous with density \(f_n\), and that
  \(\mu \in \cM^1(\erre)\) is absolutely continuous with density
  \(f\). If \((f_n)\) converges to \(f\) in \(L^1\), then
  \((\pi_n-\pi)^\ast\) converges to zero in \(\lip_0(\erre_+)\), in
  particular
  \[
    \sup_{h \in [0,k]} \abs{\pi_n(h) - \pi(h)} \leq k \norm{f_n - f}_{L^1}.
  \]
\end{coroll}
\begin{rmk}
  For the proof of the corollary it actually suffices to know that for
  \(g \in L^1\) and \(m := g \cdot \operatorname{Leb}\) one has
  \(\norm{m} \leq \norm{g}_{L^1}\), which is simpler than the more
  precise identity \(\norm{m} = \norm{g}_{L^1}\).
  Alternatively, recalling that
  \(\norm{\mu_n-\mu} = \abs{\mu_n - \mu}(\erre)\) and
  \(\abs{\mu_n - \mu} = (\mu_n - \mu)^+ + (\mu_n - \mu)^-\), since
  \[
    (\mu_n - \mu)^+(\erre) = \biggl( \int_\erre (f_n - f) \biggr)^+
    \leq \int_\erre (f_n - f)^+ \leq \norm{f_n - f}_{L^1}
  \]
  and, entirely analogously,
  \((\mu_n - \mu)^-(\erre) \leq \norm{f_n - f}_{L^1}\),
  the claim follows.
  Of course one could also argue directly that the identity
  \(\pi_n(k) - \pi(k) = \ip{g_k}{f_n-f}\) and the fact that
  \(k \mapsto g_k\) is increasing imply, for every
  \(k \in \erre_+\) and \(n \in \bN\),
  \(
    \sup_{h \in [0,k]} \abs{\pi_n(h) - \pi(h)} \leq
    \ip[\big]{g_k}{\abs{f_n-f}}
  \),
  where the right-hand side tends to zero as \(n \to \infty\).
\end{rmk}

Convergence of densities in the weaker \(\sigma(L^1,L^\infty)\)
topology already give analogous estimates, even though it does not
imply convergence of \((\mu_n)\) to \(\mu\) in norm.
\begin{prop}
  Assume that, for every \(n \in \bN\), \(\mu_n \in \cM^1(\erre)\) is
  absolutely continuous with density \(f_n\) and that
  \(\mu \in \cM^1(\erre)\) is absolutely continuous with density
  \(f\). If \((f_n)\) converges to \(f\) in the
  \(\sigma(L^1,L^\infty)\) topology, then \((\pi_n)\) converges to
  \(\pi\) uniformly and, for every \(k \in \erre_+\),
  \[
    \sup_{h \in [0,k]} \abs{\pi_n(h) - \pi(h)}
    \leq k \norm{F_{\mu_n} - F_\mu}.
  \]
\end{prop}
\begin{proof}
  One has, for every \(k \in \erre_+\),
  \[
    \abs{\pi_n(k) - \pi(k)} %
    = \abs[\bigg]{\int_0^k F_{\nu_n} - \int_0^k F_\nu}
    \leq \int_0^k \abs[\big]{F_{\nu_n} - F_\nu},
  \]
  thus also
  \[
    \sup_{h \in [0,k]} \abs{\pi_n(k) - \pi(k)} %
    \leq k \norm{F_{\nu_n} - F_\nu},
  \]
  where \(F_{\nu_n} = F_{\mu_n} \circ \log\) and
  \(F_\nu = F_\mu \circ \log\). Note that for any two continuous
  functions \(G\colon \erre_+^\times \to \erre\) and
  \(H\colon \erre \to \erre\) such that \(G = H \circ \log\) it
  obviously holds
  \[
    \norm{G} = \sup_{x \in \erre_+^\times} G(x)
    = \sup_{x \in \erre_+^\times} H(\log x) = \sup_{y \in \erre} H(y)
    = \norm{H},
  \]
  in particular
  \(\norm{F_{\nu_n} - F_\nu} = \norm{F_{\mu_n} - F_\mu}\).  As
  \((f_n)\) converges to \(f\) in the \(\sigma(L^1,L^\infty)\)
  topology, Proposition \ref{prop:Isb} implies
  \(\lim_{n \to \infty} \norm{F_{\mu_n} - F_\mu} = 0\), which proves
  the claim.
\end{proof}

\subsection{Constrained approximations}
\label{ssec:coa}
If \(\mu\) is a probability measure, as in the case described at the
beginning of this section, and \((\mu_n) \subset \cM^1(\erre)\) is a
sequence converging to \(\mu\), in applications one often uses
\(\mu_n\), for suitably large \(n\), as a proxy for \(\mu\). In
particular, it may be advantageous for the approximation \(\mu_n\) to
be itself a probability measure. This leads to considering the
sequence \((\hat{\mu}_n)\) defined by
\(\hat{\mu}_n := \mu_n^+/\norm{\mu_n^+}\) for every \(n \in \bN\), and
to the question whether convergence of \((\mu_n)\) to \(\mu\) in a
certain topology implies convergence of \((\hat{\mu}_n)\) to \(\mu\)
in the same topology. To address this question, we shall discuss the
continuity of the map \(\eta \to \eta^+\) with respect to various
topologies on \(\cM^1(\erre)\) and, denoting the sphere of radius one
of \(\cM^1(\erre)\) by \(S_1\), i.e.\
\(S_1 := \{ \eta \in \cM^1(\erre) :\, \norm{\eta}=1 \}\), of the
projection map
\begin{align*}
  P_1\colon \cM^1(\erre) \setminus \{0\} &\longrightarrow S_1\\
  \mu &\longmapsto \frac{\mu}{\norm{\mu}}.
\end{align*}
Note that, for every \(\eta \in \cM^1(\erre)\), while
\(P_1(\eta^+) = \eta^+ / \norm{\eta^+}\) is a probability measure,
\((P_1\eta)^+ = \eta^+ / \norm{\eta}\) is in general just a positive
measure. In fact, recalling that
\(\norm{\eta} = \norm{\eta^+} + \norm{\eta^-}\), it is immediately
seen that \(P_1(\eta^+) \geq (P_1\eta)^+\), where equality holds if
and only if \(\norm{\eta^-}=0\), i.e.\ if and only if \(\eta^-=0\),
that is if and only if \(\eta\) is a positive measure. In particular,
the (operation of taking the) positive part and the projection on the
unit sphere commute only on \(\cM^1_+(\erre)\).
Considering first the vague and narrow topologies, the only positive
result is the following elementary one.
\begin{prop}
  The projection map \(P_1\) is sequentially continuous with respect
  to the narrow topology on both the source and the target space.
\end{prop}
\begin{proof}
  If \((\eta_n) \subset \cM^1_+(\erre)\) converges narrowly to
  \(\mu \neq 0\), then \(\norm{\mu_n} = \mu_n(1)\) converges to
  \(\mu(1) = \norm{\mu}\) as \(n \to \infty\). By continuity of the
  composition of continuous functions, \(P_1(\mu_n)\) converges
  narrowly to \(P_1(\mu)\) as \(n \to \infty\).
\end{proof}

The proposition is no longer true if
\(\cM^1_+(\erre) \setminus \{0\}\) and \(S_1\) are endowed with the
vague topology. In fact, the sequence
\((\eta_n) := (\varepsilon_0 + \varepsilon_n)\) converges vaguely to
\(\eta := \varepsilon_0\), but
\[
  P_1(\eta_n) = \frac{\mu_n}{\norm{\mu_n}} = \frac{1}{2} \varepsilon_0
  + \frac{1}{2} \varepsilon_n \qquad \forall n \in \bN,
\]
hence \((P_1(\eta_n))\) converges vaguely to
\(\varepsilon_0/2\), while \(P_1(\eta) = \varepsilon_0\).

\begin{rmk}
  If one considers the extension of \(P_1\) to \(\cM^1(\erre)\),
  denoted by the same symbol just for the purposes of this remark,
  defined by \(P_1(0) := 0\), such an extension is not narrowly
  continuous: the sequence \((\eta_n) := (\varepsilon_0/n)\) converges
  narrowly to zero, but \(P_1(\eta_n) = \varepsilon_0\) for every
  \(n \in \bN\).
\end{rmk}

The projection \(P_1\) is not narrowly continuous on
\(\cM^1(\erre) \setminus \{0\}\), i.e.\ the proposition does not hold
if \(\cM^1_+\) is replaced by \(\cM^1\). In fact, the sequence
\((\eta_n)\) defined by
\(\eta_n = 2\varepsilon_{1/n} - \varepsilon_{-1/n}\) converges
narrowly to \(\eta := \varepsilon_0\), but
\[
  P_1(\eta_n) = \frac{\eta_n}{\norm{\eta_n}}
  = \frac23 \varepsilon_{1/n} - \frac13 \varepsilon_{-1/n}
  \qquad \forall n \in \bN,
\]
that is, \((P_1(\eta_n))\) converges narrowly to \(\varepsilon_0/3\),
although \(P_1(\eta) = \varepsilon_0\).

In a similar fashion, the map \(\eta \mapsto \eta^+\) is narrowly
continuous only on \(\cM^1_+\), where the statement is obvious. On the
other hand, the sequence \((\eta_n)\) defined by
\(\eta_n = \varepsilon_{1/n} - \varepsilon_{-1/n}\) converges to zero
narrowly, but \((\eta_n^+) = (\varepsilon_{1/n})\) converges to
\(\varepsilon_0\) narrowly, thus \(\eta \mapsto \eta^+\) is not
narrowly continuous on \(\cM^1\).

A much better picture emerges if \(\cM^1(\erre)\) and \(S_1\) are
endowed with the norm topology. The continuity of the projection map
\(P_1\) as composition of continuous maps is immediate, and actually
clearly holds on every Banach space in place of \(\cM^1(\erre)\).

To prove the continuity of \(\mu \mapsto \mu^+\) in the norm topology,
we shall use the following identity.
\begin{lemma}
  \label{lm:amami}
  Let \(E\) be a vector lattice. For every \(x\), \(y \in E\) one has
  \[
    \abs{x-y} = \abs{x^+ - y^+} + \abs{x^- - y^-}.
  \]
\end{lemma}
\begin{proof}
  For every \(a,b \in E\) one has
  \(\abs{a - b} = (a - b)^+ + (a - b)^-\) and
  \[
    (a - b)^+ = (a-b) \vee 0 = a \vee b - b, \qquad
    (a - b)^- = - (a-b) \wedge 0 = - a \wedge b + b,
  \]
  hence
  \begin{equation}
    \label{eq:amami}
    \abs{a - b} = a \vee b - a \wedge b.
  \end{equation}
  Using the identity \(a = a^+ - a^- = a \vee 0 + a \wedge 0\) and the
  distributive property,
  \begin{align*}
    x \vee y &= (x \vee y) \vee 0 + (x \vee y) \wedge 0\\
             &= (x \vee 0) \vee (y \vee 0)
               + (x \wedge 0) \vee (y \wedge 0)\\
             &= x^+ \vee y^+ + (-x^-) \vee (-y^-),\\
    x \wedge y &= (x \wedge y) \vee 0 + (x \wedge y) \wedge 0\\
               &= (x \vee 0) \wedge (y \vee 0)
                 + (x \wedge 0) \wedge (y \wedge 0)\\
    &= x^+ \wedge y^+ + (-x^-) \wedge (-y^-),
  \end{align*}
  hence it follows from \eqref{eq:amami} that
  \begin{align*}
    \abs{x - y}
    &= x \vee y - x \wedge y \\
    &= x^+ \vee y^+ - x^+ \wedge y^+
    + (-x^-) \vee (-y^-) - (-x^-) \wedge (-y^-),
  \end{align*}
  where, again by \eqref{eq:amami},
  \(x^+ \vee y^+ - x^+ \wedge y^+ = \abs{x^+ - y^+}\) and
  \[
    (-x^-) \vee (-y^-) - (-x^-) \wedge (-y^-) = \abs{(-x^-) - (-y^-)}
    = \abs{x^- - y^-},
  \]
  so that \(\abs{x-y} = \abs{x^+-y^+} + \abs{x^--y^-}\).
\end{proof}

\begin{prop}
  The map \(\eta \mapsto \eta^+\) is continuous from \(\cM^1(\erre)\)
  to \(S_1\) with respect to the norm topology on both
  spaces. Therefore the map
  \(\eta \mapsto P_1(\eta^+) = \eta^+ / \norm{\eta^+}\) is also norm
  continuous.
\end{prop}
\begin{proof}
  Let \((\eta_n) \subset \cM^1(\erre)\) be a sequence converging to
  \(\eta\) in norm.  Since \(\cM^1(\erre)\) is a vector lattice, Lemma
  \ref{lm:amami} yields
  \(\abs{\eta_n^+ - \eta^+} \leq \abs{\eta_n - \eta}\) for every
  \(n \in \bN\), hence, recalling that the norm of a measure is equal
  to the norm of its absolute value, and that the norm is isotone on
  positive measure, one has
  \(\norm{\eta_n^+ - \eta^+} \leq \norm{\eta_n - \eta}\) for every \(n\),
  hence \((\eta_n^+)\) converges to \(\eta^+\) in the norm topology.
  Continuity of the map \(\eta \mapsto P_1(\eta^+)\) follows by
  composition.
\end{proof}

\medskip

In applications to option pricing, in the setting described at the
beginning of this section, the probability measure \(\mu\) is
typically assumed to satisfy a further normalization condition implied
by no-arbitrage considerations. In fact, writing
\(S_t = \exp(\alpha X_t + \beta)\), thus slightly generalizing the
above-mentioned setting (cf.\ \S\ref{sec:Herma}), if \(S\) is a
martingale with respect to \(\P\), then it is natural to impose a
condition of the type
\[
  \int e^{\alpha x + \beta} \,d\mu(x) = 1, %
  \qquad \alpha \in \erre_+^\times, \; \beta \in \erre,
\]
which is not preserved if \(\mu\) is replaced by \(\mu_n\). Actually
\(x \mapsto e^{\alpha x + \beta}\) is not bounded, and its
integrability with respect to \(\mu\) does not imply, without further
assumptions, integrability with respect to \(\mu_n\).
Nonetheless, a kind of asymptotic normalization is satisfied.

If \(f\) is a continuous increasing function and \(a \in \erre_+\),
let us set
\[
  f_a := f\ind{\mathopen]-\infty,a\mathclose]}, \qquad
  f^a := f \wedge f(a), \qquad h_a := a\ind{\mathopen]a,+\infty\mathclose[},
\]
so that \(f^a = f_a + h_a\). Furthermore, note that \(f^a\) is
continuous and bounded.
\begin{prop}
  Let \((\mu_n) \subset \cM^1(\erre)\) converge narrowly to
  \(\mu \in \cM^1_+(\erre)\). If \(f\colon \erre \to \erre_+\) is a
  continuous increasing function such that \(\mu(f)=1\), then
  \[
    \lim_{a \to +\infty} \lim_{n \to \infty} \abs[\big]{\mu_{n}(f_a) - 1}
    = \lim_{a \to +\infty} \lim_{n \to \infty}
      \abs[\bigg]{1 - \int_{\mathopen]-\infty,a\mathclose]} f\,d\mu_{n}}
    = 0.
  \]
\end{prop}
\begin{proof}
  Let us set, for simplicity of notation, \((F_n) := (F_{\mu_n})\) and
  \(F := F_\mu\).  The narrow convergence of \((\mu_n)\) to \(\mu\)
  implies that for every subsequence \((n') \subseteq (n)\) there
  exists a further subsequence \((n'') \subseteq (n')\) such that
  \((F_{n''})\) converges to \(F\) almost everywhere.  With
  a harmless abuse of notation, let us relabel \((n'')\) by \((n)\).
  The triangular inequality yields, for every \(a \in \erre_+\),
  \[
    \abs{\mu_n(f_a) - 1} \leq \abs{\mu_n(f_a) - \mu(f_a)}
    + \abs{\mu(f_a) - 1},
  \]
  where \(\mu_n(f_a) = \mu_n(f \wedge a) - \mu_n(h_a)\) and
  \(\mu(f_a) = \mu(f \wedge a) - \mu(h_a)\), hence
  \[
    \abs{\mu_n(f_a) - 1} \leq %
    \abs{\mu_n(f \wedge a) - \mu(f \wedge a)} %
    + \abs{\mu_n(h_a) - \mu(h_a)} + \abs{\mu(f_a) - 1}.
  \]
  The identities \(\mu_n(h_a) = a(1 - F_{\mu_n}(x(a)))\) and
  \(\mu(h_a) = a(1 - F_\mu(x(a)))\) imply
  \[
    \abs{\mu_n(h_a) - \mu(h_a)} = a \abs{F_{\mu_n}(x(a)) - F_\mu(x(a))}
  \]
  as well as
  \[
    \abs{\mu_n(f_a) - 1} \leq %
    \abs{\mu_n(f \wedge a) - \mu(f \wedge a)} %
    + a \abs{F_{\mu_n}(x(a)) - F_\mu(x(a))} %
    + \abs{\mu(f_a) - 1}.
  \]
  For every \(a \in \erre_+\), one has
  \(\lim_{n \to \infty} \mu_n(f \wedge a) = \mu(f \wedge a)\) because
  \(f \wedge a\) is continuous and bounded. Let
  \((x_k) \subset \erre_+\) be a sequence of points such that
  \(\lim_{n \to \infty} F_{\mu_n}(x_k) = F_\mu(x_k)\) for every
  \(k \in \bN\), and define the sequence \((a_k) := ((f(x_k))\), so
  that \(x(a_k) = x_k\) and \(\lim_{k \to \infty} a_k =
  +\infty\). In particular
  \[
    \lim_{n \to \infty} a_k \abs{F_{\mu_n}(x(a_k)) - F_\mu(x(a_k))}
    = 0 \qquad \forall k \in \bN,
  \]
  hence
  \[
    \lim_{a \to +\infty} \lim_{n \to \infty} \abs[\big]{\mu_n(f_a) - 1}
    = \lim_{k \to \infty} \lim_{n \to \infty} \abs[\big]{\mu_n(f_{a_k}) - 1}
    = \lim_{k \to \infty} \abs{\mu(f_{a_k}) - 1} = 0.
    \qedhere
  \]
\end{proof}

\subsection{Approximations of sensitivities}
Once approximations of option prices are obtained, it may be desirable
to obtain corresponding approximations of price sensitivities (often
called ``greeks''). Under regularity assumptions on the density of
\(\mu\), this is indeed possible. We are going to consider the
so-called delta of an option with payoff function \(g\), i.e.\ the
derivative of the option price with respect to the price of the
underlying at time zero. To fix notation, let \(f \in L^1\),
\(g \in L^\infty\), and \(p\colon \erre_+^\times \to \erre\) be
defined by
\[
  p\colon s \longmapsto \int_{\erre} g(se^{\alpha x + \beta}) f(x)\,dx.
\]
The delta of the option is the derivative of \(p\), if it exists. Even
though \(f\), being a density of a random variable, is positive with
\(L^1\) norm equal to one, this assumption is not yet needed.

We start proving continuity of \(p\), that is not clear a priori, as
no smoothness on \(g\) is assumed.
\begin{lemma}
  \label{lm:picb}
  The function \(p\colon \erre_+^\times \to \erre\) is continuous and
  bounded.
\end{lemma}
\begin{proof}
  For every \(s \in \erre_+^\times\), setting
  \(r := -(\log s) / \alpha\) and defining the function
  \(\widetilde{g}\colon \erre \to \erre\) by
  \( \widetilde{g}\colon z \mapsto g\bigl( e^\beta e^{-\alpha z}
  \bigr) \), one has
  \[
    p(s) = \int_\erre g\bigl( e^\beta e^{-\alpha(r-x)} \bigr) f(x)\,dx
    = \widetilde{g} \ast f(r) = \widetilde{g} \ast f \biggl(%
    - \frac{\log s}{\alpha} \biggr).
  \]
  Since \(\widetilde{g} \in L^\infty\) and \(f \in L^1\), their
  convolution belongs to \(\cC^b(\erre)\) (see, e.g., \cite[INT, VII,
  p.~167, prop.~14]{Bbk}), therefore \(p \in \cC^b(\erre_+^\times)\)
  by continuity of the composition of continuous functions.
\end{proof}

\begin{rmk}
  By \cite[loc.~cit.]{Bbk} it actually follows that
  \(\widetilde{g} \ast f\) is uniformly continuous, so \(p\) is
  uniformly continuous on every interval
  \(\mathopen[a,+\infty\mathclose[\), \(a \in \erre_+^\times\), even
  though not on the whole \(\erre_+^\times\).
\end{rmk}

Let us now address the differentiability of the function \(p\).
\begin{lemma}
  \label{lm:pidi}
  If \(f\) belongs to \(\cK^1(\erre)\), then
  \(p\colon \erre_+^\times \to \erre\) is differentiable and
  \[
    p'(s) = - \frac{1}{\alpha} \frac{1}{s}
    \int_\erre g(se^{\alpha x + \beta}) f'(x)\,dx
  \]
  for every \(s \in \erre_+^\times\).
\end{lemma}
\begin{proof}
  Recalling that, in the notation of Lemma \ref{lm:picb},
  \(p(s) = \widetilde{g} \ast f (-(\log s) / \alpha)\), it suffices to
  show that \(\widetilde{g} \ast f\) is differentiable. This is
  immediate by differentiating under the integral sign, which is
  possible by the dominated convergence theorem, obtaining
  \((\widetilde{g} \ast f)' = \widetilde{g} \ast f'\). Therefore
  \begin{equation}
    \label{eq:sens}
    p'(s) = - \frac{1}{\alpha} \frac{1}{s}
    \widetilde{g} \ast f'\biggl( -\frac{\log s}{\alpha} \biggr)
    = - \frac{1}{\alpha} \frac{1}{s}
    \int_\erre g(se^{\alpha x + \beta}) f'(x)\,dx
  \end{equation}
  as claimed.
\end{proof}

\begin{prop}
  \label{prop:pC1}
  If \(f \in W^{1,1}\), then \(p\) is of class \(\cC^1\) and
  \eqref{eq:sens} holds.
\end{prop}
\begin{proof}
  Defining the function \(q\colon \erre_+^\times \to \erre\) by
  \[
    q\colon s \longmapsto - \frac{1}{\alpha} \frac{1}{s} \int_\erre
    g(se^{\alpha x + \beta}) f'(x)\,dx,
  \]
  let us first show that \(p' = q\) in the sense of distributions,
  i.e.\ that for every \(\varphi \in \cK^1(\erre_+^\times)\) one has
  \(\ip{p}{\varphi'} = -\ip{q}{\varphi}\).
  Let \((f_n) \subset \cK^1(\erre)\) converge to \(f\) in \(W^{1,1}\)
  and, for every \(n \in \bN\), define the functions \(p_n\) and
  \(q_n\) by the same definition of \(p\) and \(q\), respectively,
  with \(f_n\) replacing \(f\). By Lemma \ref{lm:pidi}, \(q_n = p_n'\)
  in the classical sense, in particular, integrating by parts,
  \(\ip{p_n}{\varphi'} = -\ip{q_n}{\varphi}\) for every
  \(\varphi \in \cK^1(\erre_+^\times)\). Moreover, by Tonelli's theorem,
  \[
    \abs[\big]{\ip{q_n}{\varphi} - \ip{q}{\varphi}}
    \leq \frac{1}{\alpha} \int_{\operatorname{Supp}(\varphi) \times \erre} %
    \frac{\abs{\varphi(s)}}{s} \, \abs{g(se^{\alpha x + \beta})} \,
    \abs{f_n'(x) - f'(x)} \,dx \,ds,
  \]
  where \((f_n')\) converges to \(f'\) (strongly) in
  \(L^1(\operatorname{Supp}(\varphi) \times \erre)\) and, as the
  support of \(\varphi\) is contained in \(\erre_+^\times\), the other
  terms are bounded, hence
  \(\lim_{n \to \infty} \ip{q_n}{\varphi} = \ip{q}{\varphi}\). An
  entirely analogous reasoning shows that
  \(\lim_{n \to \infty} \ip{p_n}{\varphi'} = \ip{p}{\varphi'}\), thus
  also that \(\ip{p}{\varphi'} = -\ip{q}{\varphi}\), i.e.\ \(p'=q\) in
  the sense of distributions.
  The same argument used in the proof of Lemma \ref{lm:picb} implies
  that \(q\) is continuous. Therefore, letting
  \(s_0 \in \erre_+^\times\) be arbitrary but fixed, the function
  \(v\colon \erre_+^\times \to \erre\) defined by
  \[
    v(s) = \int^s_{s_0} q(u)\,du
  \]
  is of class \(\cC^1\) and \(v'=q\) in the classical sense, hence
  also \(\ip{v}{\varphi'} = \ip{q}{\varphi}\) for every
  \(\varphi \in \cK^1(\erre_+^\times)\). Therefore
  \(\ip{p-v}{\varphi'} = 0\), hence \(p=v \operatorname{mod} \erre\),
  which in turn implies that \(p\) is of class \(\cC^1\) and \(p'=q\)
  in the classical sense.
\end{proof}

Let us now consider the case where \(f \in L^1_+\) and
\((f_n) \subset L^1_+\) converges to \(f\) in \(L^1\).  As before, we
set \(\phi_n^2 = f_n\) for every \(n \in \bN\), so that
\((\phi_n) \subset L^2\) converges to \(\phi := f^{1/2}\) in \(L^2\).
Defining the sequence of functions \((p_n)\) by
\[
  p_n\colon s \longmapsto \int_{\erre} g(se^{\alpha x + \beta}) f_n(x)\,dx
  \qquad \forall n \in \bN,
\]
we look for conditions ensuring that \(p\) as well as \(p_n\) are
differentiable for every \(n \in \bN\) and that \((p_n')\) converges
to \(p'\) pointwise. In financial terms, this is equivalent to
approximating option deltas in an asymptotically correct way.
\begin{lemma}
  \label{lm:pnC1}
  If \((\phi_n) \subset W^{1,2}\), then, for every \(n \in \bN\),
  \(p_n\) is of class \(\cC^1\) and
  \[
    p_n'(s) = - \frac{1}{\alpha} \frac{1}{s} \int_\erre g(s%
    e^{\alpha x + \beta}) f_n'(x)\,dx.
  \]
\end{lemma}
\begin{proof}
  The rule for the differentiation of products in \(W^{1,2}\) yields
  \(f'_n = 2\phi'_n \phi_n\) for every \(n \in \bN\), which implies,
  by the Cauchy-Schwartz inequality, that \(f'_n \in L^1\), in
  particular that \(f_n \in W^{1,1}\). The conclusion follows by
  Proposition \ref{prop:pC1}.
\end{proof}

\begin{prop}
  \label{prop:W12}
  If \((\phi'_n)\) is bounded in \(L^2\), then \(\phi \in W^{1,2}\) and
  \((\phi_n')\) converges to \(\phi'\) weakly in \(L^2\). Moreover,
  \(f \in W^{1,1}\) and \((f'_n) = (2\phi_n\phi'_n)\) converges to
  \(f' = 2\phi\phi'\) in the \(\sigma(L^1,L^\infty)\) topology.
\end{prop}
\begin{proof}
  For every \((n') \subseteq (n)\) there exists
  \((n'') \subseteq (n')\) such that \((\phi'_{n''})\) converges
  weakly to \(\psi \in L^2\). For every \(g\) of class \(\cC^1\) with
  compact support, one has \(\ip{\phi'_n}{g} = -\ip{\phi_n}{g'}\) for
  every \(n \in \bN\), hence
  \[
    \ip{\psi}{g} = \lim_{n'' \to \infty} \ip{\phi'_{n''}}{g}
    = - \ip{\phi}{g'},
  \]
  therefore \(\phi\) is differentiable in the weak sense and
  \(\phi' = \psi\). This also implies that the whole sequence
  \((\phi'_n)\) converges to \(\phi'\) weakly in \(L^2\). 
  As in the proof of Lemma \ref{lm:pnC1}, \(f'_n = 2\phi'_n \phi_n\)
  for every \(n \in \bN\) and \(f' = 2\phi' \phi\), hence
  \((f_n) \subset W^{1,1}\) and \(f \in W^{1,1}\).
  If \(g \in L^\infty\),
  \(\ip{f'_n}{g} = 2\ip{\phi_n \phi'_n}{g} = 2\ip{\phi'_n}{g\phi_n}\),
  where \((g\phi_n)\) converges to \(g\phi\) in \(L^2\) and
  \((\phi'_n)\) converges to \(\phi'\) weakly in \(L^2\), hence
  \(\lim_{n \to \infty} 2\ip{\phi'_n}{g\phi_n} = 2\ip{\phi'}{g\phi} =
  \ip{2\phi\phi'}{g}\), that is \((f'_n)\) converges to
  \(f=2\phi\phi'\) in the \(\sigma(L^1,L^\infty)\) topology.
\end{proof}

\begin{rmk}
  Recalling that \(W^{1,2}\) is a Banach algebra, \(f=2\phi'\phi\)
  belongs also to \(W^{1,2}\). The same applies to \(f_n\) for every
  \(n \in \bN\).
\end{rmk}

\begin{coroll}
  If \((\phi'_n)\) is bounded in \(L^2\), then \(p\) and \(p_n\) are
  continuously differentiable for every \(n \in \bN\), and \((p_n)\)
  and \((p'_n)\) converge pointwise to \(p\) and \(p'\),
  respectively.
\end{coroll}
\begin{proof}
  The continuous differentiability of \(p_n\) for every \(n \in \bN\)
  is guaranteed by Lemma \ref{lm:pnC1}, and Proposition \ref{prop:W12}
  implies that \(\phi \in W^{1,2}\), hence that \(f \in W^{1,1}\) (by
  the same argument in the proof of Lemma \ref{lm:pnC1}), and in turn
  that \(p\) is continuously differentiable by Proposition
  \ref{prop:pC1}. Since \(g\) is bounded and \((f_n)\) converges to
  \(f\) in \(L^1\), it immediately follows that \((p_n)\) converges
  pointwise to \(p\). Similarly, as \(g\) is bounded and \((f'_n)\)
  converges to \(f'\) in the \(\sigma(L^1,L^\infty)\) topology by
  Proposition \ref{prop:W12}, it follows that \((p_n')\) converges
  pointwise to \(p'\).
\end{proof}


\section{On the reconstruction of measures}
\label{sec:reco}

\subsection{General setting}
\label{ssec:recoge}
Let \(X\) be a locally compact space and \(\mu\) a measure on
\(X\). Since a measure is a continuous linear functional on
\(\cK(X)\), \(\mu\) is uniquely determined by its action on
\(\cK(X)\), i.e.\ by the set \(\{\mu(g):\, g \in \cK(X)\}\). Recalling
that \(\cM(X)\) is separated, \(\mu\) is already uniquely determined
by its action on any dense subset of \(\cK(X)\).
Assume that there exists a countable dense subset \(D\) of
\(\cK(X)\). This is the case if \(X\) is \(\sigma\)-compact, i.e.\ if
\(X\) is the union of countably many compact subsets. Let us also
recall that a locally compact space that has a countable base for its
topology is \(\sigma\)-compact.

Motivated by the problem of calibration of risk-neutral measures on
the basis of observed option prices, we consider the problem of
reconstructing \(\mu\) on the basis of evolving sets of values
\(\{\mu_n(g)\}\), where \((\mu_n)\) are sequences of measures on \(X\)
that approximate \(\mu\) in the limit as \(n \to \infty\), and \(g\)
are functions belonging to finite subsets of \(\cK(X)\).
Using imprecise but hopefully evocative language, one should think of
\(\mu\) as an unknown measure that reveals itself through a sequence
of richer and richer ``approximate measurements'', i.e.\ integrals of
measures approximating \(\mu\) of ``test'' functions belonging to sets
that become larger and larger.

The precise setting is as follows. 
Assume that there exist a sequence \((\mu_n) \subseteq \cM(X)\) that
converges to \(\mu\) vaguely and a sequence \((M_n)\) of subsets of
\(\cM(X)\) such that \(\mu_n \in M_n\) for every \(n \in \bN\).
Let \((D_m)\) be a sequence of finite subsets of \(D\) such that
\(\bigcup_{m=1}^\infty D_m = D\).
Assume that for every \(m \in \bN\) and every \(n \in \bN\) one can solve
the problem
\begin{equation}
  \label{eq:stiMa}
  \inf_{\nu \in M_n} \norm[\big]{\nu(g) - \mu(g))}_{\ell^2(D_m)}
  := \inf_{\nu \in M_n} \biggl( \sum_{g \in D_m}
  \abs[\big]{\nu(g) - \mu(g)}^2 \biggr)^{1/2},
\end{equation}
that is, a minimizing sequence can be be obtained.
These minimization problems provide a sequence of measures converging
pointwise to \(\mu\) on the dense set \(D\).
\begin{prop}
  \label{prop:copo}  
  There exists a sequence \((\widetilde{\mu}_k)\) that converges to
  \(\mu\) pointwise on \(D\) such that, for every \(k \in \bN\),
  \(\widetilde{\mu}_k\) belongs to a minimizing sequence of a problem
  of type \eqref{eq:stiMa}.
\end{prop}
\begin{proof}
  We shall use the following basic inequalities: for every integer
  \(n \geq 1\), if \(a = (a_1,\ldots,a_n) \in \erre^n\) then
  \begin{equation}
    \label{eq:ell2inf}
    \norm{a}_{\ell^\infty_n} \leq \norm{a}_{\ell^2_n}
    \leq \sqrt{n} \norm{a}_{\ell^\infty_n}.
  \end{equation}
  By assumption \((\mu_n)\) converges vaguely to \(\mu\), hence
  uniformly on finite sets of \(\cK(X)\). That is, for every
  \(\varepsilon \in \erre_+^\times\) there exists an integer \(n_1\)
  such that, for every \(n > n_1\),
  \[
    \abs{\mu_n(g) - \mu(g)} \leq \frac{\varepsilon}{\sqrt{{\#}D_1}}
    \qquad \forall g \in D_1,
  \]
  hence also
  \(
    \norm{\mu_n(g) - \mu(g)}_{\ell^2(D_1)} < \varepsilon
  \).
  For every \(n > n_1\) there exists \(\hat{\mu}_n \in M_n\) in a
  minimizing sequence of problem \eqref{eq:stiMa} (with \(m=1\)) such
  that
  \[
    \norm[\big]{\hat{\mu}_n(g) - \mu(g)}_{\ell^\infty(D_1)}
    \leq \norm[\big]{\hat{\mu}_n(g) - \mu(g)}_{\ell^2(D_1)}
    \leq \norm[\big]{\mu_n(g) - \mu(g)}_{\ell^2(D_1)} < \varepsilon.
  \]
  That is, \((\hat{\mu}_n)_{n>n_1}\) converges to \(\mu\) uniformly on
  \(D_1\). We proceed by induction and then by a diagonal extraction
  procedure. For convenience of notation, let us relabel the sequence
  \((n_1+k)_{k \in \bN}\) by \((n_{1,k})\). Assume, for \(m \in \bN\),
  that there exists a sequence of integers \((n_{m,k})\) and a
  sequence \((\hat{\mu}_{n_{m,k}})\) that converges to \(\mu\)
  uniformly on \(D_m\). The same argument used for \(D_1\),
  \emph{mutatis mutandis}, implies that there exists a subsequence
  \((\hat{\mu}_{n_{m+1,k}})\) of \((\hat{\mu}_{n_{m,k}})\) that
  converges to \(\mu\) uniformly on \(D_{m+1}\). This in turn implies
  that for every \(m \in \bN\) there exists a sequence
  \((\hat{\mu}_{n_{m,k}})\) that converges to \(\mu\) uniformly on
  \(D_m\), and \((\hat{\mu}_{n_{m+1,k}})\) is a subsequence of
  \((\hat{\mu}_{n_{m,k}})\). The sequence
  \((\widetilde{\mu}_k) := (\hat{\mu}_{n_{k,k}})\) then converges to
  \(\mu\) pointwise on every set \(D_m\), \(m \in \bN\), hence on
  \(D\).
\end{proof}

\begin{rmks}
  (a) To determine \(\mu\) it is sufficient to identify its action on
  the dense subset \(D\), hence observing \(\mu(g)\) for \(g \in D_m\)
  with \(m \to \infty\) is enough, so that the detour through the
  sequence \((\widetilde{\mu}_k)\) appears at least not natural. The
  reason for this approach is that the measures
  \((\widetilde{\mu}_k)\) are more ``manageable'', in the sense that
  they are typically explicit, so that, if \(h \in \cK(X)\),
  \(\widetilde{\mu}_k(h)\) can serve as a reasonable approximation of
  \(\mu(h)\), at least for large \(k\). On the other hand, it may be
  more difficult to estimate \(\mu(h)\) in terms of the values
  \(\mu(g)\) for \(g\) belonging to a finite union of sets \(D_m\). An
  example of such a situation is provided by the Hermite
  approximations considered in \S\ref{sec:Herma}.
  \smallskip\par\noindent
  (b) The proof of the proposition actually shows that, grosso modo,
  to determine \(\mu\) it is enough to observe the pointwise error
  \(\nu(g) - \mu(g)\), with \(g\) test function and \(\nu\) in the
  optimization set, rather than to observe \(\mu(g)\) itself.
  \smallskip\par\noindent
  (c) The assumption of the existence of a sequence \((\mu_n)\)
  converging vaguely to \(\mu\) with \(\mu_n \in M_n\) for every
  \(n \in \bN\) is tantamount to assuming that the union of the sets
  \((M_n)\) is vaguely dense in \(\cM(X)\).
  \smallskip\par\noindent
  (d) The choice of the \(\ell^2\) norm in the approximating
  minimization problems \eqref{eq:stiMa} is simply made to replicate a
  common procedure in empirical problems, i.e.\ calibration by least
  squares. However, it is evident from the proof that any norm on
  \(\erre^n\) would do, as all norms on \(\erre^n\) are equivalent.
  Only some constants depending on the cardinality of \(D_m\) would
  change.
\end{rmks}

Under a mild boundedness assumption, the sequence
\((\widetilde{\mu}_k)\) converges uniformly on compact subsets of
\(\cK(X)\), hence, a fortiori, in the vague topology.
\begin{prop}
  \label{prop:muti}
  The following claims are equivalent:
  \begin{itemize}
  \item[(a)] the sequence \((\widetilde{\mu}_k)\) is vaguely bounded;
  \item[(b)] the sequence \((\widetilde{\mu}_k)\) converges vaguely to
    \(\mu\);
  \item[(c)] the sequence \((\widetilde{\mu}_k)\) converges to \(\mu\)
    uniformly on compact subsets of \(\cK(X)\).
\end{itemize}
\end{prop}
\begin{proof}
  Since vague boundedness and equicontinuity of a subset of \(\cM(X)\)
  are equivalent, recalling that equicontinuity and pointwise
  convergence on a dense set imply pointwise convergence on the whole
  set, as well as uniform convergence on compact sets (see, e.g.,
  \cite[TG, IX, p.~16, th.~1]{Bbk}), it follows that (a) implies both
  (b) and (c).
  On the other hand, it is clear that (c) implies (b), and (b) implies
  (a) as every vaguely convergent sequence is vaguely bounded.
\end{proof}

\begin{rmk}
  If the sequence \((\widetilde{\mu}_k)\) is made of probability
  measures, as is the case in many applications
  (cf.\ \S\ref{sec:Herma}), then it is obviously vaguely bounded, hence
  all claims of Propositions \ref{prop:muti} are verified.
\end{rmk}

\subsection{Measures on the real line and option prices}
\label{ssec:recore}
We consider a special case of the setting described in
\S\ref{ssec:recoge} that arises in the problem of reconstructing the
distribution of an underlying asset at a fixed time on the basis of
prices of European options on the asset.  In the notation of
\S\ref{ssec:recoge}, each measure \(\widetilde{\mu}_n\) represents a
so-called calibration (to a set of available option prices) of the
unknown distribution \(\mu\) of the underlying. Convergence properties
of the sequence \((\widetilde{\mu}_n)\) are hence essential to obtain
qualitative informations on the asymptotic behavior of the calibrated
measures in the large sample limit.

Let \(\mu \in \cM(\erre_+)\), \(Q\) a countable dense subset of
\(\erre_+\), and \((Q_m)\) a sequence of finite subsets of \(Q\) such
that \(\bigcup_m Q_m = Q\). For every \(k \in Q\), let
\(g_k := x \mapsto (k - x)^+\).
Note that we do not assume that the measures involved are neither
finite nor positive, even though in the financial setting just
mentioned the target measure, and often also the approximating
measures, are probability measures.

\begin{lemma}
  \label{lm:puto}
  The set of functions \((g_k)_{k \in Q}\) is total in
  \(\cK(\erre_+)\).
\end{lemma}
\begin{proof}
  Let \(f \in \cK(\erre_+)\) and \(\varepsilon \in
  \erre_+^\times\). We shall assume, without loss of generality, that
  the support of \(f\) is \([a,b]\). Since \(f\) is necessarily
  uniformly continuous, there exist
  \(\{a_0,a_1,\ldots,a_n\} \subset Q\) with \(a_n=b\) and a continuous
  function \(h\) with \(h(b)=0\), affine on \([a_i,a_{i+1}]\) for
  every \(i \in \{0,1,\ldots,n-1\}\), such that
  \(\norm{f-h} < \varepsilon\).  To conclude the proof it suffices to
  show that \(h\) is a finite linear combination of functions in
  \((g_k)_{k \in Q}\). For every integer \(j \in [1,n]\), let
  \[
    \alpha_j := - \frac{h(a_j) - h(a_{j-1})}{a_j - a_{j-1}}.
  \]
  The function \(\alpha_n g_{a_n} = x \mapsto \alpha_n (a_n - x)^+\)
  clearly coincides with \(h\) on \([a_{n-1},a_n]\). Moreover, it is
  readily seen (especially with the help of a drawing) that
  \[
    (\alpha_{n-1} - \alpha_n) g_{a_{n-1}}(x) + g_{a_n}(x)
    = (\alpha_{n-1} - \alpha_n) (a_{n-1} - x)^+ + \alpha_n (a_n - x)^+
    = h(x)
  \]
  for every \(x \in [a_{n-2},a_{n-1}]\), hence for every
  \(x \in [a_{n-2},a_n]\). Iterating this procedure, setting
  \(\alpha_{n+1}:=0\), one obtains the identity
  \[
    h = \sum_{j=1}^n (\alpha_j - \alpha_{j+1}) g_{a_{j}},
  \]
  thus completing the proof.
\end{proof}

\begin{rmk}
  Lemma \ref{lm:puto} implies that a measure on \(\erre_+\) is
  uniquely identified by its values on \((g_k)_{k \in Q}\). In
  particular, there is a bijective correspondence between the
  distribution (with respect to a fixed pricing measure) of an asset
  price at a fixed time \(t\) and the set of prices at time zero of
  put options expiring at time \(t\) and with strike prices covering a
  dense subset of \(\erre_+\).
\end{rmk}

Setting \(D := (g_k)_{k \in Q}\) and \(D_m := (g_k)_{k \in Q}\) for
every \(m \in \bN\), and assuming that there exist sequences
\((\mu_n)\) and \((M_n)\) as in \S\ref{ssec:recoge}, it follows by
Proposition \ref{prop:copo} that the sequence of measures
\((\widetilde{\mu}_n)\) converges pointwise to \(\mu\) on
\(D = (g_k)_{k \in Q}\).  That is, setting \(\pi(k) := \mu(g_k)\) and
\(\widetilde{\pi}_n(k) := \widetilde{\mu}_n(g_k)\),
\(\widetilde{\pi}_n(k)\) tends to \(\pi(k)\) as \(n \to \infty\) for
every \(k \in Q\).
In practical terms, one constructs each \(\widetilde{\mu}_n\) by a
calibration procedure, i.e.\ selects it from a set of measures that
are easy to work with, such as the those defined in terms of Hermite
functions and studied in the next section, and the approximated prices
\(\widetilde{\pi}_n(\cdot)\) implied by \(\widetilde{\mu}_n\) converge
to the true prices \(\pi(\cdot)\) as the sample size \(m\) grows to
infinity.
Moreover, by virtue of Proposition \ref{prop:muti}, if
\((\widetilde{\mu}_n)\) is vaguely bounded, which is indeed the case
if its elements are probability measures, then \((\widetilde{\mu}_n)\)
converges vaguely to \(\mu\), hence
\(\lim_{n \to \infty} \widetilde{\pi}_n(k) = \pi(k)\) for every
\(k \in \erre\). In fact, in this case the approximating prices
converge to the true prices in a better sense, in analogy to Lemma
\ref{lm:pinuli} and Proposition \ref{prop:pinuco}.
\begin{prop}
  \label{prop:pituco}
  If \((\widetilde{\mu}_n)\) is vaguely bounded then
  \((\widetilde{\pi}_n)\) is locally uniformly Lipschitz continuous,
  in particular equicontinuous, and converges to \(\pi\) uniformly on
  compact subsets of \(\erre_+\).
\end{prop}
\begin{proof}
  The reasoning follows the proofs of Lemma \ref{lm:pinuli} and
  Proposition \ref{prop:pinuco}. Removing the tildes for convenience
  of notation, let \(I_0 \subset \erre_+\) be compact. Noting that for
  every \(h,\,k \in I_0\) the support of \(g_h-g_k\) is contained in
  the compact interval \([0,h \vee k] \subseteq I:=[0,\sup I_0]\), let
  \(\varphi \in \cK_+(\erre_+)\) be equal to one on \(I\), and
  \(N := \sup_{n \in \bN} \abs{\mu_n}(\varphi)\). Since
  \(\abs{g_h(x) - g_k(x)} \leq \abs{h-k}\) for every \(h,k \in I\) and
  \(x \in \erre_+\),
  \[
    \abs[\big]{\pi_n(h) - \pi_n(k)}
    \leq \abs{h-k} \, \abs{\mu_n}(I)
    \leq N \abs{h-k},
  \]
  hence \((\pi_n)\) is uniformly Lipschitz continuous on \(I\), in
  particular it is equicontinuous. Moreover,
  \(\abs{\pi_n(k)} \leq k \abs{\mu_n}(I) \leq kN\) for
  every \(n \in \bN\) and \(k \in I\), hence the restriction of
  \((\pi_n)\) to \(I\) satisfies the hypotheses of the Ascoli-Arzel\`a
  theorem. By uniqueness of adherent points, \((\pi_n)\) converges
  uniformly to \(\pi\) on \(I\).
\end{proof}

\begin{rmk}
  The vague boundedness of \((\tilde{\mu}_n)\) is essential to
  guarantee that it converges vaguely to \(\mu\), as the following
  example shows. Let \((\eta_n)\) be defined by
  \(\eta_n := n(\varepsilon_{1+1/n^2} - \varepsilon_1)\) for every
  \(n \in \bN\). If \(k \leq 1\) then \(\eta_n(g_k) = 0\) for every
  \(n \in \bN\), and if \(k>1\) then \(\eta_n(g_k) = 1/n\) for all
  sufficiently large \(n\), therefore \((\eta_n)\) converges to zero
  pointwise on the dense subset \(D\) of \(\cK(\erre_+)\). However, if
  \(\varphi_1\colon x \mapsto \ind{\mathopen[1,+\infty\mathclose[}
  \sqrt{x-1}\), \(\chi \in \cK(\erre_+)\) takes values in \([0,1]\)
  and is equal to one on \([0,2]\), and \(\varphi := \chi \varphi_1\),
  then
  \[
    \eta_n(\varphi) = n \bigl( \varphi(1+1/n^2) - \varphi(1) \bigr)
    = 1 \qquad \forall n \in \bN,
  \]
  hence \((\eta_n)\) does not converge to zero vaguely.
\end{rmk}

Let us now consider the case of measures on \(\erre_+^\times\). It is
immediate that to avoid trivialities it is necessary to assume
\(\mu \in \cM^1(\erre_+^\times)\). In fact, if
\(\eta \in \cM(\erre_+^\times)\) has density \(x \mapsto 1/x\) with
respect to the Lebesgue measure, then \(\eta(g_k) = +\infty\) for
every \(k \in \erre_+^\times\).
Moreover, the functions \((g_k)\) do not belong to
\(\cK(\erre_+^\times)\), but they are integrable with respect to every
finite measure on \(\erre_+^\times\), and the proof of Lemma
\ref{lm:puto} shows that piecewise linear continuous functions with
compact support are dense in \(\cK(\erre_+^\times)\) and are finite
linear combinations of functions in \((g_k)\).  Therefore a finite
measure on \(\erre_+^\times\) is uniquely identified by its values on
\((g_k)_{k \in Q}\), and one can take \(D\) as the corresponding set
of piecewise linear continuous functions with compact support
contained in \(\erre_+^\times\).
Proposition \ref{prop:copo} yields a sequence
\((\widetilde{\mu}_n) \subset \cM^1(\erre_+^\times)\) that converges
to \(\mu\) pointwise on \(D\). If \((\widetilde{\mu}_n)\) is vaguely
bounded, then it converges vaguely to \(\mu\), but while
\((\widetilde{\pi}_n)\) is still uniformly Lipschitz continuous on
every compact interval of \(\erre_+^\times\) (in particular it is
equicontinuous), with the same proof, it is no longer true that
\((\widetilde{\pi}_n)\) converges to \(\pi\), not even pointwise. In
fact, the sequence \((\eta_n) := (\varepsilon_{1/n})\) is bounded in
norm, in particularly vaguely, and converges to zero vaguely in
\(\cM(\erre_+^\times)\), but \(\lim_{n \to \infty} \eta_n(g_k) = k\)
for every \(k \in \erre_+^\times\). One needs narrow
convergence to reach the same conclusions of Proposition
\ref{prop:pituco}.
\begin{prop}
  \label{prop:pitucona}
  Let \(\mu \in \cM^1(\erre_+^\times)\) and
  \(D \subset \cK(\erre_+^\times)\) be a countable dense set of piecewise
  linear functions.  If
  \((\widetilde{\mu}_n) \subset \cM^1(\erre_+^\times)\) satisfies the
  Prokhorov condition, then \((\widetilde{\pi}_n)\) converges to
  \(\pi\) uniformly on compact subsets of \(\erre_+^\times\).
\end{prop}
In fact, \((\widetilde{\mu}_n)\) converges to \(\mu\) vaguely in
\(\cM^1(\erre_+^\times)\), and, by Proposition \ref{prop:vatina}, also
narrowly, thus the conclusion follows by Proposition \ref{prop:pinuco}.
Recall that one may as well assume that
\(\lim_{n \to \infty} \norm{\widetilde{\mu}_n} = \norm{\mu}\), instead
of the Prokhorov condition. In fact, this obviously implies that
\((\widetilde{\mu}_n)\) is vaguely bounded, hence that it converges
vaguely to \(\mu\), as well as narrowly, thanks to Corollary
\ref{cor:vatina}. If \(\mu\) and \(\widetilde{\mu}_n\) are probability
measures for all \(n\), this condition is automatically verified.


\section{Hermite approximations of measures and option prices}
\label{sec:Herma}

\subsection{Approximations of finite measures on \(\erre\)}
We shall use the following simple facts. For every
\(p \in \erre_+^\times\), the signed power function
\[
  x \mapsto x^{\langle p \rangle} := \abs{x}^{p} \operatorname{sgn}(x)
  = \abs{x}^{p-1} x
\]
is a homeomorphism of \(\erre\) to itself, the inverse of which is the
function \(x \mapsto x^{\langle 1/p \rangle}\).
\begin{prop}
  \label{prop:spc}
  Let \(p \in \erre_+^\times\). The map
  \(f \mapsto f^{\langle 2 \rangle}\colon L^{2p} \to L^p\) is an
  homeomorphism, the inverse of which is the map
  \(f \mapsto f^{\langle 1/2 \rangle}\colon L^p \to L^{2p}\).
\end{prop}
\begin{proof}
  Bijectivity is an easy consequence of the same property of signed
  powers on \(\erre\).
  If \((f_n) \in L^{2p}\) and \(f \in L^{2p}\), the identity
  \[
    f_n^{\langle 2 \rangle} - f^{\langle 2 \rangle} %
    = \abs{f_n}f_n - \abs{f}f %
    = \abs{f_n}f_n - \abs{f_n}f + \abs{f_n}f - \abs{f}f %
  \]
  implies
  \[
    \norm[\big]{f_n^{\langle 2 \rangle} - f^{\langle 2 \rangle}}_{L^p}
    \leq \norm[\big]{\abs{f_n}(f_n-f)}_{L^p} %
    + \norm[\big]{f(\abs{f_n} - \abs{f})}_{L^p},
  \]
  where, by the Cauchy-Schwarz inequality and the elementary
  inequality \(\abs[\big]{\abs{a} - \abs{b}} \leq \abs{a - b}\) for
  every \(a,\,b \in \erre\),
  \begin{align*}
    \norm[\big]{\abs{f_n}(f_n-f)}_{L^p}
    &\leq \norm[\big]{f_n}_{L^{2p}}
    \norm[\big]{f_n - f}_{L^{2p}},\\
    \norm[\big]{f(\abs{f_n} - \abs{f})}_{L^p}
    &\leq \norm[\big]{f}_{L^{2p}}
    \norm[\big]{f_n - f}_{L^{2p}}.
  \end{align*}
  If \((f_n)\) converges to \(f\) in \(L^{2p}\), then \((f_n)\) is
  bounded in \(L^{2p}\), hence both right-hand sides in these
  inequalities tend to zero as \(n \to \infty\), which implies that
  \((f_n^{\langle 2 \rangle})\) converges to \(f^{\langle 2 \rangle}\)
  in \(L^p\). The continuity of \(f \mapsto f^{\langle 2 \rangle}\) is
  thus proved.
  To prove the continuity of \(f \mapsto f^{\langle 1/2 \rangle}\), we first 
  prove the inequality
  \begin{equation}
    \label{eq:sp12}
    \abs[\big]{a^{\langle 1/2 \rangle} - b^{\langle 1/2 \rangle}}
    \leq \sqrt{2} \abs[\big]{a-b}^{1/2}
    \qquad \forall a,b \in \erre.
  \end{equation}
  If \(a,b \geq 0\), then
  \(
    \abs[\big]{a^{\langle 1/2 \rangle} - b^{\langle 1/2 \rangle}} %
    = \abs[\big]{\sqrt{a} - \sqrt{b}} \leq \sqrt{\abs{a-b}}
  \).
  Similarly, if \(a,b \leq 0\), then
  \(
    \abs[\big]{a^{\langle 1/2 \rangle} - b^{\langle 1/2 \rangle}} %
    = \abs[\big]{-\sqrt{\abs{a}} + \sqrt{\abs{b}}}
    \leq \sqrt{\abs{\abs{a} - \abs{b}}}
    \leq \sqrt{\abs{a-b}}
  \).
  If \(a \geq 0 \geq b\), using the concavity of \(\sqrt{\cdot}\),
  \[
    \abs[\big]{a^{\langle 1/2 \rangle} - b^{\langle 1/2 \rangle}} %
    = \sqrt{a} + \sqrt{\abs{b}} \leq \sqrt{2} \sqrt{a+\abs{b}} %
    = \sqrt{2} \abs[\big]{a-b}^{1/2}.
  \]
  By symmetry considerations, the same inequality is satisfied also if
  \(b \geq 0 \geq a\), hence \eqref{eq:sp12} is proved.
  For every \((f_n) \subset L^p\) and \(f \in L^p\), \eqref{eq:sp12}
  implies
  \[
    \norm[\big]{f_n^{\langle 1/2 \rangle} - f^{\langle 1/2 \rangle}}_{L^{2p}}
    \leq \sqrt{2} \norm[\big]{\abs{f_n-f}^{1/2}}_{L^{2p}}
    = \sqrt{2} \norm[\big]{f_n-f}_{L^p}^{1/2},
  \]
  from which it follows immediately that
  \(f \mapsto f^{\langle 1/2 \rangle}\) is continuous.
\end{proof}

Let \(\mu \in \cM^1(\erre)\) be absolutely continuous with respect to
the Lebesgue measure with density function \(f\). Since \(f \in L^1\),
the signed square root \(f^{\langle 1/2 \rangle}\) belongs to \(L^2\),
hence there exists a sequence \((\phi_n)\), with
\(\phi_n = \sum_{k=0}^n a_k h_k\) for every \(n \in \bN\), that
converges to \(f^{\langle 1/2 \rangle}\) in \(L^2\). Therefore the
identity \(f = (f^{\langle 1/2 \rangle})^{\langle 2 \rangle}\) and
Proposition \ref{prop:spc} imply that
\((f_n) := (\phi_n^{\langle 2 \rangle})\) converges to \(f\) in
\(L^1\). Even though this procedure provides a scheme to approximate
the density of any absolutely continuous finite measure \(\mu\),
integrals of the type \(\ip{g}{\phi_n^{\langle 2 \rangle}}\), with
\(g\) a piecewise linear or polynomial function, cannot in general be
computed in closed form. For absolutely continuous positive finite
measures, as in the next subsection, such integrals admit instead
explicit expressions, as signed powers are replaced by ordinary
powers.

Approximations of the type described above can also be useful when
only an approximation \((f_n) \subset L^1\) of a function
\(f \in L^1\) is available, but \(f\) itself is not known a priori.
The construction of an Hermite approximation to \(f\) is still
possible, which may be advantageous, e.g., for computational purposes,
especially if \((f_n)\) is a sequence of positive functions, or just
if \(f\) is known to be positive.  To substantiate this claim, let us
start with a simple observation. For every \(n \in \bN\), we shall
denote by \(\uH_n\) the vector space generated by \(h_0,\ldots,h_n\).
\begin{lemma}
  If \((\phi_n) \subset L^2\) converges to \(\phi\) in \(L^2\), then
  \((\proj_{\uH_n}(\phi_n))\) converges to \(\phi\) in \(L^2\).
\end{lemma}
\begin{proof}
  Writing
  \[
    \proj_{\uH_n}(\phi_n) - \phi = \proj_{\uH_n}(\phi_n) - \proj_{\uH_n}(\phi)
    + \proj_{\uH_n}(\phi) - \phi,
  \]
  \(\proj_{\uH_n} \phi\) converges to \(\phi\) in \(L^2\) as
  \(n \to \infty\), and recalling that the projection operator on a
  closed convex set of a Hilbert space is contracting (see, e.g.,
  \cite[EVT, V, p.~11, cor.~2]{Bbk}),
  \[
    \lim_{n \to \infty} \norm[\big]{\proj_{\uH_n}(\phi_n) %
      - \proj_{\uH_n}(\phi)}_{L^2}
    \leq \lim_{n \to \infty} \norm[\big]{\phi_n - \phi}_{L^2} = 0,
  \]
  hence proving the claim.
\end{proof}

The sequence \((\phi_n) := (f_n^{\langle 1/2 \rangle}) \subset L^2\)
converges to \(\phi := f^{\langle 1/2 \rangle}\) in \(L^2\), hence
\((\proj_{\uH_n}(\phi_n)) \subset L^2\) converges to \(\phi\) in
\(L^2\), therefore, by Proposition \ref{prop:spc},
\[
  \lim_{n \to \infty} \norm[\Big]{\bigl(
      \proj_{H_n}(f_n^{\langle 1/2 \rangle})
      \bigr)^{\langle 2 \rangle} - f}_{L^1} = 0.
\]
As already observed, if \((f_n) \subset L^1_+\) the signed powers are
replaced by ordinary powers, which often results in explicit
computations. Actually it would already be enough to know that
\(f \in L^1_+\), as in this case \((f_n^+) \subset L^1_+\) converges
to \(f\) in \(L^1\), hence
\(
  \bigl( \proj_{\uH_n}\bigl( (f_n^+)^{1/2} \bigr) \bigr)^2 \subset L^1
\)
converges to \(f\) in \(L^1\).

\subsection{Approximations of option prices}
\label{ssec:appo}
Let \((\Omega,\cF,(\cF_t),\bP)\) be a filtered probability space on
which a martingale
\(S\colon \Omega \times \erre_+ \to \erre_+^\times\) is defined that
models the discounted price process of a risky asset.
Let \(t \in \erre_+^\times\) and \(X_t := \log S_t/S_0\) be the
logarithmic return at time \(t\).
Assuming that the law of the random variable \(X_t\) is absolutely
continuous, we shall approximate its density as follows: for
\(\alpha \in \erre_+^\times\) and
\(\beta \in \erre\), we represent the density \(f_t\) of
\((X_t - \beta)/\alpha\) as
\[
  \biggl( \sum_{n=0}^\infty a_n h_n \biggr)^2, \qquad
  a_n := \ip[\big]{f^{1/2}}{h_n}_{L^2}
  = \int_\erre f^{1/2}(x) h_n(x)\,dx.
\]
Then the sequence of functions \((\phi_n) \subset L^2\) defined by
\[
  \phi_n := \sum_{k=0}^n a_k h_k
\]
converges to \(\sqrt{f_t}\) in \(L^2\), from which it follows, by
Lemma \ref{lm:21}, that \((\phi_n^2) \subset L^1\) converges to
\(f_t\) in \(L^1\).  Since \(t\) is fixed throughout this section, we
shall drop it in the notation of all quantities depending on it
(except from \(S\)).

For every bounded measurable function \(g\) one has
\[
  \P g(S_t) = \int g\bigl( S_0 e^{\alpha x + \beta} \bigr) f(x)\,dx.
\]
Since \(g\) is bounded, setting
\[
  \pi_n := \int g\bigl( S_0 e^{\alpha x + \beta} \bigr) \phi_n^2(x)\,dx,
\]
one has
\[
  \lim_{n \to \infty} \pi_n = \P g(S_t).
\]
This holds, in particular, if \(K \in \erre_+^\times\) and
\(g\colon x \mapsto (K-x)^+\), i.e.\ for put options (the case where
the interest rate is nonzero but deterministic can be reduced to this
case). Moreover, in this case the computation of \(\pi_n\) is
explicit. Setting \(k := K/S_0\) and \(\zeta := (\log k - \beta)/\alpha\),
\begin{align*}
  \pi_n
  &= S_0 \int_{-\infty}^\zeta
    \bigl( k - e^{\alpha x + \beta} \bigr) \phi_n^2(x)\,dx\\
  &= S_0 \biggl( k \int_{-\infty}^\zeta \phi_n^2(x)\,dx
    - e^{\beta} \int_{-\infty}^\zeta e^{\alpha x} \phi_n^2(x)\,dx
    \biggr),
\end{align*}
where, denoting the density of the standard Gaussian measure
\(\gamma\) on \(\erre\) by \(\varphi\),
\[
  \phi_n^2(x) = \biggl( \sum_{k=0}^n a_k h_k(x) \biggr)^2
  = \sum_{j,k=0}^n a_ja_k c_jc_k H_j(x) H_k(x) \, \varphi(x).
\]
The computation of \(\pi_n\) is thus reduced to the Gaussian integrals
of \S\ref{ssec:Gint}, i.e.\ \(\pi_n\) admits a closed-form expression.

\begin{rmk}
  \label{rmk:alt}
  Alternatively, note that, for every \(a \in \erre\),
  \[
    \int_{-\infty}^\zeta e^{ax} H_j(x) H_k(x)\,d\gamma(x)
    = e^{a^2/2} \int_{-\infty}^{\zeta-a} H_j(x+a) H_k(x+a)\,d\gamma(x),
  \]
  where, by elementary computations using the generating function of
  Hermite polynomials, for every \(k \in \bN\),
  \[
    H_k(x+a) = \sum_{\ell=0}^k \binom{k}{\ell} a^{k-\ell} H_\ell(x).
  \]
  The problem of determining \(\pi_n\) thus reduces again to computing
  integrals of the type
  \[
    \int_{-\infty}^\zeta H_j H_k \,d\gamma,
  \]
  for every \(j,k \in \{0,\ldots,n\}\), for which closed-form
  expressions are provided in \S\ref{ssec:Gint}.
  Another equivalent way to compute \(\pi_n\) is to write
  \[
    \phi_n^2(x) = \Bigl( \sum_{k=0}^n a_k c_k H_k(x) \Bigr)^2 \varphi(x)
    =: P_n(x) \varphi(x),
  \]
  where \(P_n\) is a polynomial of degree \(2n\). Therefore
  \[
    \pi_n = \int_{-\infty}^\zeta \bigl( K - S_0 e^{\alpha x +
      \beta} \bigr) P_n(x) \,d\gamma(x),
  \]
  hence the computation reduces to evaluating integrals of the type
  \[
    \int_{-\infty}^\zeta x^k e^{-x^2/2}\,dx, \qquad
    \int_{-\infty}^\zeta x^k e^{ax - x^2/2}\,dx,
  \]
  with \(k \in \bN\) and \(a \in \erre\).  The latter is reduced to
  the former by a change of variable, and for the former type of
  integrals explicit formulas in terms of the standard normal
  distribution functions are available (see, e.g.,
  \cite[\S2.3]{cm:Herm}).
  This also implies that prices of digital options as well as power
  options admit explicit Hermite approximations. In other words,
  integrals of the type \(\ip{g}{\phi_n^2}\) admit explicit
  expressions at least for \(g\) piecewise polynomial (in particular
  piecewise linear), not necessarily continuous.
\end{rmk}

\subsection{Approximation of option price sensitivities}
Let us consider the approximation of the delta of an option with
payoff function \(g\) that is measurable and bounded.  In view of
\eqref{eq:sens}, noting that \(\phi_n \in W^{1,2}\) for every
\(n \in \bN\), the approximation of delta is given by
\[
  \frac{\partial\pi_n}{\partial S_0}
  = - \frac{1}{S_0} \frac{2}{\alpha} %
  \int_\erre g(S_0 e^{\alpha x + \beta}) \phi_n(x)\phi'_n(x)\,dx.
\]
Since \(x \mapsto g(S_0 e^{\alpha x + \beta}) \in L^\infty\), a
sufficient condition for the convergence of
\(\partial\pi_n/\partial S_0\) as \(n \to \infty\) is the convergence
in the \(\sigma(L^1,L^\infty)\) topology of \((\phi_n\phi'_n)\), which
in turn is implied by the boundedness of \((\phi'_n)\) in \(L^2\) by
Proposition \ref{prop:W12}.
If \(\phi_n = \sum_{k=0}^n a_k h_k\), then
\(\phi'_n = \sum_{k=0}^n a_k h'_k\), where
\[
  h_k'(x) = c_k \Bigl( H'_k(x) - \frac{x}{2} H_k(x) \Bigr) e^{-x^2/4},
\]
hence, using the identities \(H_{k+1} = D^\ast H_k = -H'_k + xH_k\)
and \(H'_k = kH_{k-1}\) (see \eqref{eq:Hder}), and recalling that
\(c_k := \bigl( \sqrt{2\pi} k! \bigr)^{-1/2}\),
\[
  h'_k(x) = \frac{kc_k}{2} H_{k-1}(x) e^{-x^2/4}
  - \frac{c_k}{2} H_{k+1}(x) e^{-x^2/4}.
\]
Noting that
\(\displaystyle%
  \frac{k c_k}{2} = \frac{k}{2} \frac{c_k}{c_{k-1}} c_{k-1}
  = \frac{\sqrt{k}}{2} c_{k-1}
\)
and
\(\displaystyle
  \frac{c_k}{2} = \frac{1}{2} \frac{c_k}{c_{k+1}} c_{k+1}
  = \frac{\sqrt{k+1}}{2} c_{k+1},
\)
one has
\[
  h'_k = \frac{\sqrt{k}}{2} h_{k-1} - \frac{\sqrt{k+1}}{2} h_{k+1},
\]
hence
\[
  \phi'_n = \sum_{k=0}^{n-1} \frac{\sqrt{k+1}}{2} a_{k+1} h_k
  - \sum_{k=0}^{n+1} \frac{\sqrt{k}}{2} a_{k-1} h_k,
\]
therefore, setting 
\(\displaystyle
  b_k := \frac{\sqrt{k+1}}{2} a_{k+1} - \frac{\sqrt{k}}{2} a_{k-1},
\)
\[
  \phi_n' = \sum_{k=0}^{n-1} b_k h_k - \frac{\sqrt{n}}{2} a_{n-1} h_n -
  \frac{\sqrt{n+1}}{2} a_n h_{n+1},
\]
which yields
\[
  \norm[\big]{\phi'_n}_{L^2}^2 = \sum_{k=0}^{n-1} b_k^2 + \frac{n}{4} a_{n-1}^2
  + \frac{n+1}{4} a_n^2.
\]
This identity implies that \((\phi'_n)\) is bounded in \(L^2\) if and
only if \((b_k) \in \ell^2\) and \((k^{1/2} a_k) \in
\ell^\infty\). From the definition of \((b_k)\) it is immediate that a
sufficient condition for this to be the case is that
\((k^{1/2} a_k) \in \ell^2\). The next claim is then clear.
\begin{prop}
  The sequence \((\phi'_n)\) is bounded in \(L^2\) if and only if
  \((b_k) \in \ell^2\) and \((k^{1/2} a_k) \in \ell^\infty\). If this
  is the case, then \(\phi \in W^{1,2}\), \((\phi'_n)\) converges to
  \(\phi'\) weakly in \(L^2\), and
  \[
    \lim_{n \to \infty} \frac{\partial \pi_n}{\partial S_0} =
    \frac{\partial \pi}{\partial S_0}.
  \]
\end{prop}

Note that if \(\phi\) is known a priori to belong to \(W^{1,2}\),
then, defining the sequence \((d_k)\) by \(d_k := \ip{\phi'}{h_k}\),
one has \(\phi' = \sum_{k=0}^\infty d_k h_k\) in \(L^2\), in
particular \((d_k) \in \ell^2\) and
\(\norm{\phi'}_{L^2} = \norm{(d_k)}_{\ell^2}\). Moreover, by
definition of weak derivative,
\begin{align*}
  d_k = \ip{\phi'}{h_k} = -\ip{\phi}{h'_k} %
  &= -\frac12 \ip[\Big]{\sum a_jh_j}{k^{1/2} h_{k-1} - (k+1)^{1/2}h_{k+1}}\\
  &= - \frac12 \bigl(  k^{1/2} a_{k-1} - (k+1)^{1/2} a_{k+1} \bigr)
    = b_k.
\end{align*}
One thus obtains the following stronger approximation result for the
delta of the option.
\begin{prop}
  Let \(\phi \in W^{1,2}\) and \((\psi_n) \subset L^2\) be defined by
  \(\psi_n := \sum_{k=0}^n b_k h_k\) for every \(n \in \bN\). Then
  \(f \in W^{1,1}\), \((2\phi_n\psi_n)\) converges to \(f'\) in
  \(L^1\), and
  \[
    \frac{\partial\pi}{\partial S_0} = - \frac{1}{S_0} \frac{1}{\alpha}
    \lim_{n \to \infty} \int g(S_0e^{\alpha x + \beta}) \phi_n(x)\psi_n(x)\,dx
  \]
\end{prop}
\begin{proof}
  In fact, as \((\phi_n)\) and \((\psi_n)\) converge in \(L^2\) to
  \(\phi\) and \(\phi'\), respectively, it follows by Lemma
  \ref{lm:21} that \((2\phi_n\psi_n)\) converges to \(2\phi\phi'\) in
  \(L^1\). As in the proof of of Proposition \ref{prop:W12}, \(f\)
  belongs to \(W^{1,1}\) with \(f'=2\phi\phi'\), which implies the
  expression for \(\partial\pi/\partial S_0\) in view of
  \eqref{eq:sens}.
\end{proof}

\subsection{Constrained approximations}
The constrained approximations discussed in \S\ref{ssec:coa} can be
expressed in explicit terms in the Hermite framework. Given
\(f \in L^1_+\), to be thought of as the density of a probability
measure, the goal is to obtain an approximating sequence
\((f_n) \subset L^1\) where each \(f_n\) is itself the density of a
probability measure, i.e.\ such that \(f_n \in L^1_+\) and
\(\norm{f_n}_{L^1}=1\).  Moreover, \(f_n\) should satisfy a
normalization property of the type
\begin{equation}
  \label{eq:no}
  \int e^{\alpha x + \beta} f_n(x)\,dx = 1,
\end{equation}
assuming that the same holds with \(f_n\) replaced by \(f\).  In the
setting of \S\ref{ssec:appo}, where
\(\phi_n := f_n^{1/2} = \sum_{k=0}^n a_kh_k\), the positivity condition is
obviously satisfied, and the norm of \(f_n\) is equal to one if and
only if the Euclidean norm of \(a_0^n:=(a_0,\ldots,a_n)\) is equal to one.

Denoting the measure on \(\erre\) with density
\(x \mapsto e^{\alpha x + \beta}\) by \(m\), the normalization
condition \eqref{eq:no} is equivalent to asking that \(\phi_n\)
belongs to the unit sphere of \(L^2(m) := L^2(\erre,m)\). We are going
to obtain an explicit expression for the \(L^2(m)\) norm of
\(\phi_n\).  In analogy to Remark \ref{rmk:alt}, a simple change of
variable yields, setting \(\tilde{a}_k := (k!)^{-1/2} a_k\),
\[
  \int e^{\alpha x} \phi_n^2(x)\,dx
  = \int e^{\alpha x} \Bigl( \sum_{k=0}^n \tilde{a}_k H_k(x) \Bigr)^2\,d\gamma(x)
  = e^{\alpha^2/2} \int \Bigl( \sum_{k=0}^n \tilde{a}_k H_k(x+\alpha) \Bigr)^2
    \,d\gamma(x),
\]
where
\[
  H_k(x+\alpha) = \sum_{j=0}^k \binom{k}{j} \alpha^{k-j} H_j(x),
\]
hence, changing the order of summation,
\[
  \sum_{k=0}^n \tilde{a}_k H_k(x+\alpha)
  = \sum_{k=0}^n \tilde{a}_k \sum_{j=0}^k \binom{k}{j} \alpha^{k-j} H_j(x)
  = \sum_{j=0}^n H_j(x) \sum_{k=j}^n \binom{k}{j} \alpha^{k-j} \tilde{a}_k.
\]
Therefore, defining the vector \(b_0^n=(b_0,\ldots,b_n)\) by
\[
  b_j := \sqrt{j!} \sum_{k=j}^n \binom{k}{j} \alpha^{k-j} \tilde{a}_k,
\]
one has
\[
  \int e^{\alpha x} \phi^2_n(x)\,dx = e^{\alpha^2/2}
  \int \Bigl( \sum_{k=0}^n b_k h_k(x) \Bigr)^2\,dx
  = e^{\alpha^2/2} \norm{b_0^n}^2,
\]
where \(\norm{\cdot}\) is the Euclidean norm. The relation between the
vectors \(a_0^n\) and \(b_0^n\) can be written as
\[
  b_j := \frac{1}{\sqrt{j!}}
  \sum_{k=j}^n \binom{k}{j} \frac{1}{\sqrt{k!}} \alpha^{k-j} a_k
  = \sum_{k=j}^n \binom{k}{j}^{1/2} \frac{1}{\sqrt{(k-j)!}}
    \alpha^{k-j} a_k
\]
or \(b_0^n = U_n a_0^n\), where the square matrix
\(U_n \in \erre^{(1+n) \times (1+n)}\) is defined by
\[
  (U_n)_{jk} = \indp{k \geq j} \binom{k}{j}^{1/2} \frac{1}{\sqrt{(k-j)!}}
    \alpha^{k-j}, \qquad j,k \in \{0,\ldots,n\}.
\]
We have thus shown that
\(\displaystyle
  \norm{\phi_n}_{L^2(m)} = e^{\alpha^2/4 + \beta/2} \norm{U_n a_0^n}
\).
\begin{rmk}
  For every \(n \in \bN\), the matrix \(U_n\) is upper triangular and
  \((U_n)_{jj}=1\) for every \(j\), hence \(U_n\) has determinant
  equal to one, in particular \(U_n\) belongs to the special linear
  group \(\mathup{SL}(n+1,\erre)\).
\end{rmk}

Denoting the unit spheres of \(L^2\) and of \(L^2(m)\) by \(S_1\) and
\(S_{1,m}\), respectively, \(\uH_n \cap S_1 \cap S_{1,m}\) is
isomorphic to the subset \(B_n\) of \(\erre^{1+n}\) defined by
\[
B_n := \bigl\{ b \in \erre^{1+n} :\, \norm{b} = 1, \quad
  \norm{U_n b} = e^{-\alpha^2/4 - \beta/2} \bigr\}.
\]
The set \(B_n\) is the intersection of closed sets, hence it is
closed, and it is bounded, in particular it is compact. Therefore the
distance in \(L^2\) of \(\phi_n = \sum_{k=0}^n a_k h_k\) from
\(\uH_n \cap S_1 \cap S_{1,m}\) is equal to the distance in
\(\erre^{1+n}\) of \(a_0^n\) from \(B_n\), which is given by
\[
  \inf_{b \in B_n} \norm{a_0^n - b} = \min_{b \in B_n} \norm{a_0^n - b}.
\]
Even though a point of minimum exists, one cannot expect uniqueness,
as \(B_n\) is not convex in general. On the other hand, the
computation of a point of minimum reduces to a quadratic programming
problem in \(\erre^{1+n}\). Numerical and empirical issues concerning
Hermite approximations will be treated elsewhere.

For every \(n \in \bN\), let
\(\hat{\phi}_n \in \uH_n \cap S_1 \cap S_{1,m}\) be a point attaining
the minimum distance of \(\phi_n\) from
\(\uH_n \cap S_1 \cap S_{1,m}\).

\begin{prop}
  The sequence of constrained approximations \((\hat{\phi}_n)\)
  converges to \(\phi\) in \(L^2\).
\end{prop}
\begin{proof}
  Let \(S := S_1 \cap S_{1,m}\). For every \(n \in \bN\) and every
  point \(s \in \uH_n \cap S\), the distance \(\norm{\phi - s}\)
  satisfies, by orthogonality considerations,
  \(
    \norm{\phi - s}^2 = \norm{\phi - \phi_n}^2
    + \norm{\phi_n - s}^2
  \),
  where, as before, \(\phi_n := \proj_{\uH_n}(\phi)\).
  This implies that \(\norm{\phi - \hat{\phi}_n} = d(\phi,\uH_n \cap S)\).
  Since \(d(\phi,S)=0\) by assumption and the sequence \((S_n)\)
  defined by \(S_n := S \cap \uH_n\) for every \(n \in \bN\) is
  increasing, and \(S = \bigcup_{n=0}^\infty (S \cap \uH_n)\), it
  follows that
  \[
    0 = d(\phi,S) = \inf_{s \in S} d(\phi,s) = \inf_{n \in \bN} %
    \inf_{s \in S_n} d(\phi,s) = \inf_{n \in \bN} d(\phi,S_n) %
    = \lim_{n \to \infty} d(\phi,S_n),
  \]
  hence also that
  \(\lim_{n \to \infty} \norm{\phi - \hat{\phi}_n} = 0\).
\end{proof}

\subsection{Calibration}
Let \(\mu\) be the probability measure on \(\erre\) with density \(f\)
and \(\nu\) the pushforward of \(\mu\) on \(\erre_+^\times\) by the
homeomorphism \(e\colon x \mapsto e^{\alpha x + \beta}\). If
\((f_n) := (\phi_n^2) \subset L^1\) is a Hermite approximation of
\(f\) as in \S\ref{ssec:appo}, then the sequence of measures
\((\mu_n) \subset \cM^1_+(\erre)\), where \(\mu_n\) has density
\(f_n\) for every \(n \in \bN\), converges to \(\mu\) in
norm. Therefore the sequence of measures
\((\nu_n) := (e_\ast \mu_n) \subset \cM^1_+(\erre_+^\times)\)
converges to \(\nu\) in norm.
As in \S\ref{ssec:recore}, finite linear combinations of a countable
set of put payoffs \((g_k)_{k \in Q}\) produce a countable dense
subset \(D\) of \(\cK(\erre_+^\times)\) composed of piecewise linear
functions. Defining, for every \(n \in \bN\),
\(M_n \subset \cM^1_+(\erre)\) as the set of absolutely continuous
measures with density equal to the square of an element of \(\uH_n\), i.e.\
\begin{equation}
  \label{eq:Mn}
  M_n := \left\{ \eta = \Bigl( \sum_{k=0}^n b_k h_k \Bigr)^2 \cdot
    \operatorname{Leb} :\, b_0,\ldots,b_n \in \erre \right\},
\end{equation}
the procedure of \S\ref{ssec:recore} yields a sequence of measures
\((\widetilde{\nu}_n) \subset \cM^1_+(\erre_+^\times)\) that converges
pointwise to \(\nu\) on \(D\). This implies that
\((\widetilde{\pi}_n)\) converges to \(\pi\) on a dense subset of
\(\erre_+^\times\). Since \(\pi\) is continuous and uniquely
determined on a dense subset, it is uniquely determined on the whole
\(\erre_+\). This in turn uniquely determines the cumulative
distribution function \(F_\mu\) associated to \(f\), hence \(f\)
itself, thanks to the identity \(F_\mu = (D^+\pi) \circ
\exp\). Moreover, as the norm of the generic element \(\eta \in M_n\)
is equal to the square of the Euclidean norm of the vector
\(b_0^n := (b_0,\ldots,b_n)\), the sequence \((\widetilde{\nu}_n)\) is
bounded in norm if and only if
\(\sup_{n \in \bN} \norm{b_0^n}^2 = \sum_{k=0}^\infty
b_k^2<\infty\). Under this condition, Proposition \ref{prop:pitucona}
implies that \((\widetilde{\pi}_n)\) converges to \(\pi\) uniformly on
compact sets of \(\erre_+^\times\).
Analogously, the construction of constrained approximations as well as
the criteria for the convergence of approximate sensitivities of the
previous subsections are directly applicable.


\bibliographystyle{plainurl}
\bibliography{ref,finanza}

\end{document}